\pdfoutput=1
\documentclass[11pt,a4paper]{article}
\usepackage[T1]{fontenc}
\usepackage{lmodern}
\usepackage[margin=29mm]{geometry}
\usepackage{amsmath,amssymb,mathtools,bm}
\usepackage{booktabs,array}
\usepackage{microtype,xcolor}
\usepackage{cite}
\usepackage{tikz}
\usetikzlibrary{decorations.markings,positioning}

\definecolor{dccink}{HTML}{25323D}
\definecolor{dccblue}{HTML}{1764A5}
\definecolor{dccred}{HTML}{B6422A}
\definecolor{dccpurple}{HTML}{744D8D}

\usepackage[unicode,colorlinks=true,linkcolor=blue!45!black,citecolor=blue!45!black,urlcolor=blue!45!black]{hyperref}
\hypersetup{
 pdftitle={General Dual Conformal Solutions of Scalar Four-Point Ward Identities in Momentum Space},
 pdfauthor={Claudio Corian\`o}
}

\numberwithin{equation}{section}
\allowdisplaybreaks[3]
\AtBeginDocument{
 \addtolength{\abovedisplayskip}{3pt}
 \addtolength{\belowdisplayskip}{3pt}
 \addtolength{\abovedisplayshortskip}{2pt}
 \addtolength{\belowdisplayshortskip}{2pt}
}

\newcommand{\dd}{\mathrm{d}}
\newcommand{\pp}{\bm{p}}
\newcommand{\xx}{\bm{x}}
\newcommand{\yy}{\bm{y}}
\newcommand{\Krad}{\mathrm{K}}
\newcommand{\E}{\mathcal{E}}

\begin{document}

\thispagestyle{empty}
\vspace*{0.2cm}
\begin{center}
{\Large\bfseries General Dual Conformal Solutions of Scalar Four-Point\\[0.3em]
Ward Identities in Momentum Space\par}

\vspace{1.2em}
{\large Claudio Corian\`o\textsuperscript{a,b}\par}

\vspace{0.7em}
{\small
\textsuperscript{a}Dipartimento di Matematica e Fisica \textquotedblleft Ennio De Giorgi\textquotedblright, Universit\`a del Salento\\
and INFN--Lecce, Via Arnesano, 73100 Lecce, Italy\\[0.25em]
\textsuperscript{b}CNR--Nanotec, Via Monteroni, 73100 Lecce, Italy\\[0.45em]
\href{mailto:claudio.coriano@unisalento.it}{\texttt{claudio.coriano@unisalento.it}}\par}
\end{center}

\vspace{1.2em}
\begin{abstract}
We extend the dual-coordinate formulation of momentum-space conformal Ward identities introduced in previous works to determine the general local solution for parity-even scalar four-point functions that are simultaneously conformal and dual conformal in $d > 2$ Euclidean dimensions. Imposing first-order dilatation and special conformal Ward identities in dual region coordinates $y_i$ with arbitrary dual weights $(w_1,w_2,w_3,w_4)$ jointly with the second-order momentum-space Ward identities for primaries of dimensions $(\Delta_1,\Delta_2,\Delta_3,\Delta_4)$, we classify all solutions into two sectors. When $\partial_s\partial_t\Phi \not\equiv 0$, the system reduces to Appell $F_4$ equations in which opposite external dimensions either coincide or sum to $d$ via momentum-space shadow reflections, while $s^2$ and $t^2$ carry unequal powers controlled by $\nu = n_s - n_t$. We express all four families as generalized triple-$K$ integrals of index $\nu$ and as four-branch Appell $F_4$ expansions, prove uniqueness from Euclidean folded-face regularity, and establish conformal Yangian symmetry at fixed cyclic ordering. When $\partial_s\partial_t\Phi = 0$, exact power and logarithmic solutions emerge with up to three independent dimensions. We further derive Lorentzian discontinuities and dispersion positivity, map the position-space shadow ladder from the conformal box to a dressed four-point star realized in the Checkerboard fishnet, establish crossing obstructions to a standalone discrete unitary operator product expansion, and present explicit closed-form conical-Legendre, complete-elliptic, and total-energy logarithmic solutions in $d = 3$.
\end{abstract}

\vspace{0.9em}
\noindent\textbf{Keywords:} Conformal Field Theory, Momentum Space, Dual Conformal Ward Identities, Appell Functions, Triple-$K$ Integrals

\newpage

\section{Introduction}
\label{sec:intro}

Conformal symmetry places stringent differential constraints on correlation functions of primary operators. For scalar two- and three-point functions, ordinary conformal invariance fixes the spacetime dependence completely up to multiplicative constants. For a scalar four-point function, however, ordinary conformal Ward identities (CWIs) in position space $\xx_i$ determine only a kinematic prefactor carrying the external scaling dimensions $\Delta_i$, leaving an arbitrary function of two conformal cross ratios that is constrained dynamically through the operator product expansion (OPE) and crossing symmetry~\cite{DolanOsbornOPE}.

Reformulating these same constraints in momentum space brings conformal field theory (CFT) correlators into direct contact with perturbative Feynman integrals and scattering-amplitude techniques~\cite{BMSthree,CM,BMSshort,BMS,Gillioz}. Under Fourier transformation, the first-order special conformal generator in position space becomes a second-order differential operator in the external momenta $\pp_i$, while the six pairwise squared distances of position space are mirrored by the six scalar kinematic invariants formed from the four squared external momenta $p_i^2$ and the two channel invariants $s^2$ and $t^2$. This kinematic correspondence allows exact solutions of the momentum-space CWIs to be compared directly against explicit loop integrals, the prototypical example being the massless scalar box integral in four dimensions~\cite{MagicIdentities,CM,Gillioz}, and continued analytically to Lorentzian kinematics to examine their discontinuities and spectral representations.

A direct geometric mechanism for isolating exact, closed-form four-point solutions in momentum space was developed in Ref.~\cite{CM}. For a chosen cyclic ordering $(1,2,3,4)$ of the incoming momenta, one introduces dual (region) coordinates $\yy_i$ through the difference relations $\pp_i = \yy_i - \yy_{i+1}$, automatically encoding momentum conservation as the closure of a dual quadrilateral. The key idea of Ref.~\cite{CM} is that one can formulate a second set of conformal Ward identities directly in the dual coordinates $\yy_i$ in exact structural parallel with the ordinary first-order CWIs in $\xx_i$. Requiring a single momentum-space correlator $\Phi$ to satisfy both the first-order dual CWIs in $\yy_i$ and the second-order ordinary CWIs in $\pp_i$ defines the class of dual conformal and conformal (DCC) correlators.

In Ref.~\cite{CM}, this dual-coordinate program was carried out for an equal-weight dual conformal ansatz (DCA) whose prefactor took the symmetric diagonal form $(s^2 t^2)^{(\Delta_t-3d)/4}$. As we make explicit in the present work, that prefactor corresponds to restricting all four dual scaling weights in the $\yy_i$-coordinate Ward identities to be equal, $w_1 = w_2 = w_3 = w_4$. Under that restriction, the joint system yielded hypergeometric Appell $F_4$ and triple-$K$ solutions only when opposite external scaling dimensions were pairwise equal ($\Delta_1 = \Delta_3$ and $\Delta_2 = \Delta_4$) and when the two squared diagonals $s^2$ and $t^2$ carried identical powers, fixing the third Bessel index of the triple-$K$ integral to zero. The scalar Ward equations and their broader hypergeometric structure were explored further in Refs.~\cite{CMT,CMAxioms,CMreview}.

The purpose of this paper is to carry the $\yy_i$-coordinate Ward-identity approach of Ref.~\cite{CM} to its natural and complete conclusion for parity-even scalar four-point functions in general spacetime dimension $d > 2$. Throughout this work we restrict to $d > 2$ (so $d \ge 3$ for integer spacetime dimensions, as in Refs.~\cite{CM,CMAxioms}), where generic triples of independent external momenta span a three-dimensional subspace and the six scalar magnitudes $(p_1, p_2, p_3, p_4, s, t)$ form independent local coordinates on the parity-even kinematic manifold, avoiding the planar Gram constraint, Virasoro enhancement, and logarithmic massless-scalar degeneracies specific to two dimensions. By allowing four general definite dual scaling weights $(w_1,w_2,w_3,w_4)$ in the first-order dual Ward identities, in exact mirror image of the four arbitrary physical dimensions $(\Delta_1,\Delta_2,\Delta_3,\Delta_4)$ in ordinary coordinate space, we derive the most general dual conformal prefactor and substitute it directly into the ordinary momentum-space CWIs. This yields a complete local classification of all parity-even DCC four-point solutions carrying definite dual scaling weights at generic Euclidean momenta.

The resulting classification splits cleanly into two distinct sectors governed by the mixed channel derivative $\partial_s \partial_t \Phi$. Whenever this mixed derivative is nonvanishing, the joint Ward identities collapse to a rank-four Appell $F_4$ system that generalizes the solutions of Ref.~\cite{CM} along two independent axes. First, the constraint on the physical scaling dimensions relaxes from opposite-pair equality to opposite-pair Casimir equality: in each opposite pair, the dimensions may either agree ($\Delta_1 = \Delta_3$, $\Delta_2 = \Delta_4$) or sum to the spacetime dimension ($\Delta_1 + \Delta_3 = d$, $\Delta_2 + \Delta_4 = d$). In momentum space this enlargement has an elementary geometric origin: a scalar shadow transform acts by multiplying leg $i$ by $(p_i^2)^{d/2-\Delta_i}$, and because $p_i^2 = y_{i,i+1}^2$ is itself a squared dual distance, shadowing shifts two adjacent dual weights $w_i$ and $w_{i+1}$ while preserving dual conformal covariance. Second, even at fixed physical dimensions, the dual weights admit an alternating staggered shift around the quadrilateral that leaves the total dual weight unchanged and splits the powers of the two diagonals by an arbitrary continuous parameter $\nu = n_s - n_t$. This parameter lifts the third Bessel index of the triple-$K$ representation from zero to $\nu$, removes the logarithmic degeneracy encountered in alternative DCA pivots in Ref.~\cite{CM}, and directly governs both the Lorentzian threshold scaling and the leading OPE twist.

When the mixed channel derivative vanishes identically, the coupling between the $s$ and $t$ channels disappears and the opposite-Casimir constraint falls away altogether. This decoupled sector produces exact DCC power solutions with up to three independently variable scaling dimensions, including single-channel solutions with balanced adjacent sums ($\Delta_1 + \Delta_2 = \Delta_3 + \Delta_4$), extremal correlators ($\Delta_4 = \Delta_1 + \Delta_2 + \Delta_3$), asymmetric four-point conformal stars ($\Delta_t = d$), and multi-term fixed-weight combinations at special parameter loci, together with an exhaustive list of radial logarithmic solutions arising when external dimensions hit the repeated-root locus $d/2$.

To clarify the physical interpretation of these momentum-space solutions, we analyze them across three complementary frameworks. In momentum space, we establish the exact equivalence between the $\yy_i$/$\pp_i$ joint Ward system and conformal Yangian invariance at fixed cyclic ordering~\cite{YangianLectures,YangianMassivePRL,Massive,FeynStructure,PlanarYangian,LM,CMreview}, prove that Euclidean collinear regularity across the three folded faces uniquely selects the triple-$K$ combination~\cite{BMSthree,LMM}, and obtain a sharp necessary and sufficient condition for a positive unsubtracted Lorentzian dispersion measure~\cite{MeltzerDispersion}. In ordinary position space, we show that the entire hypergeometric sector organizes into a three-step shadow ladder: starting from the one-loop conformal box with arbitrary propagator powers (which Fourier-transforms to a simple cyclic product of four powers~\cite{BoosDavydychev,UsyukinaDavydychev,LMM}), one scalar shadow produces an elementary five-factor product via the star--triangle identity, and a second adjacent shadow yields a dressed four-point conformal star that provides the exact position-space form of the solution of Ref.~\cite{CM} and its $\nu \ne 0$ extension. This dressed star admits a concrete first-order realization both in perturbed generalized-free theories and as a single planar diagram in the nonunitary Checkerboard fishnet~\cite{Checkerboard}. Finally, by combining conformal block decompositions~\cite{DolanOsbornOPE,DolanOsbornPartialWaves,DolanOsborn,KKSMFT,FitzpatrickKaplan,HPPS}, Symanzik's Mellin representation~\cite{Symanzik,PenedonesMellin}, and unitarity twist bounds~\cite{OPEConvergence}, we show why these ordered DCC solutions, their Bose-symmetric single-action projections, and compactly supported superpositions of their permutation sums exhibit uncancelled cross-ratio logarithms or twist-bound violations, identifying their natural setting as perturbative, fishnet, or logarithmic CFT building blocks rather than standalone nonperturbative correlators of a discrete unitary CFT.

The paper is organized as follows. Section~\ref{sec:cwis} formulates the ordinary and general-weight dual conformal Ward identities side by side and reduces the joint system to six scalar equations in $d > 2$, with our kinematic notation summarized in Table~\ref{tab:notation}. Section~\ref{sec:appell} solves the coupled hypergeometric sector, deriving opposite-leg Casimir equality, the staggered dual-weight law, four-branch Appell $F_4$ solutions across pivots, and momentum-space scalar shadows, while Sec.~\ref{sec:powers} classifies the decoupled unequal-dimension power and radial-logarithmic families. Section~\ref{sec:tripleK} constructs the global Euclidean triple-$K$ continuation and proves its uniqueness from collinear folded-face regularity, and Sec.~\ref{sec:yangianLorentzian} establishes conformal Yangian unification alongside Lorentzian discontinuities and dispersion positivity. Section~\ref{sec:positionSpace} maps the hypergeometric sector back to ordinary position space along the shadow ladder, extracting its conformal block expansions, Mellin poles, and Checkerboard fishnet realization and summarizing all six solution families in Table~\ref{tab:classification}. Section~\ref{sec:crossing} establishes the three unitary crossing obstructions, and Sec.~\ref{sec:d3Explicit} works out the three-dimensional case $d = 3$ in explicit closed form, clarifying its tetrahedral parity kinematics, reducing all conformally coupled and integer-dimension hypergeometric families to conical Legendre functions, complete elliptic integrals, and renormalized total-energy logarithms, and detailing its Lorentzian discontinuities, Chebyshev partial waves, and unitary conformal stars. Section~\ref{sec:conclusions} presents our conclusions. Appendices~\ref{app:wardDerivatives}--\ref{app:ads} collect the Cartesian chain-rule reduction, Pfaffian resonance prescription, and holographic AdS contact limit, and Appendix~\ref{app:summary} summarizes all closed-form momentum-space solutions across both sectors.

\begin{table}[t]
\centering
\small
\caption{Summary of kinematic coordinates, invariants, and scaling parameters.}
\label{tab:notation}
\vspace{0.3em}
\begin{tabular}{@{}p{3.35cm}p{11.05cm}@{}}
\toprule
\textbf{Symbol} & \textbf{Meaning and Role} \\
\midrule
$\xx_i$, $x_{ij}^2$, $u_x$, $v_x$, $(\zeta,\bar\zeta)$ &
Ordinary position-space coordinates, squared distances, cross ratios, and conformal block variables ($u_x = \zeta\bar\zeta$, $v_x = (1-\zeta)(1-\bar\zeta)$). \\
$\yy_i$, $y_{ij}^2$, $x$, $y$ &
Dual region coordinates ($\pp_i = \yy_i - \yy_{i+1}$), squared dual distances, and dual cross ratios $x = u(\yy_i) = p_1^2 p_3^2/(s^2 t^2)$, $y = v(\yy_i) = p_2^2 p_4^2/(s^2 t^2)$. \\
$\pp_i$, $p_i$, $s,t,u_{\mathrm M}$ &
Incoming momenta ($\sum_i \pp_i = 0$), magnitudes $p_i = |\pp_i|$, and channel magnitudes ($S=s^2$, $T=t^2$, $U=u_{\mathrm M}^2$). \\
$\Delta_i$, $\Delta_t$; $w_i$, $w_t$ &
Physical scaling dimensions ($\Delta_t = \sum_i \Delta_i$) and dual scaling weights in $\yy_i$-CWIs ($w_t = \sum_i w_i = 3d - \Delta_t$). \\
$\lambda_1,\lambda_2,n_s,n_t,\nu$ &
Canonical dual prefactor exponents, with diagonal asymmetry $\nu = n_s - n_t = \tfrac{1}{2}(w_2+w_4-w_1-w_3)$. \\
$q_1,q_2,q_3$, $z$ &
Auxiliary triple-$K$ arguments $(p_1 p_3, p_2 p_4, st)$ and triple-$K$ Bessel integration variable $z\in(0,\infty)$. \\
$(r_1,r_2)$; $\mathfrak{s},\mathfrak{t}$ &
Mellin--Barnes contour variables (Sec.~\ref{sec:foldedFaces}) and Symanzik Mellin invariants (Sec.~\ref{sec:blocksAndMellin}). \\
$\xx_0,\xx_a,\xx_b$; $\yy_0$ &
Integrated vertices in ordinary position space (star/shadow integrals) and dual space (one-loop box integral). \\
$D(x_i),D(y_i),D(p_i)$ &
Dilatation Ward operators in position, dual, and momentum space. \\
\bottomrule
\end{tabular}
\end{table}

\section{Conformal Ward Identities in Ordinary and Dual Coordinates}
\label{sec:cwis}

We begin by setting up the two conformal Ward systems side by side, following directly the framework of Ref.~\cite{CM}. The key structural property is that the dual conformal constraints in region coordinates $\yy_i$ have the exact same first-order differential form as the ordinary conformal constraints in position space $\xx_i$, except that they carry four independent dual scaling weights $(w_1,w_2,w_3,w_4)$ rather than the physical dimensions $(\Delta_1,\Delta_2,\Delta_3,\Delta_4)$.

\subsection{Ordinary CWIs in position space and momentum space}
\label{sec:ordinaryCWIs}

Consider a correlation function of four scalar primary operators $O_i(\xx_i)$ of physical scaling dimensions $\Delta_i$ in $d$-dimensional Euclidean space ($d > 2$),
\begin{equation}
 \Phi(\xx_1,\xx_2,\xx_3,\xx_4)
 = \langle O_1(\xx_1) O_2(\xx_2) O_3(\xx_3) O_4(\xx_4) \rangle .
 \label{eq:posCorr}
\end{equation}
In addition to translation and rotation invariance, ordinary conformal covariance requires $\Phi(\xx_i)$ to satisfy the first-order dilatation and special conformal Ward identities,
\begin{equation}
 D(x_i)\,\Phi(\xx_i) = 0, \qquad K^\kappa(x_i)\,\Phi(\xx_i) = 0 ,
 \label{eq:posCWIs}
\end{equation}
where the differential generators acting on the four insertion points are
\begin{align}
 D(x_i)
 &= \sum_{j=1}^{4}\left(x_j^\alpha \frac{\partial}{\partial x_j^\alpha} + \Delta_j\right) ,
 \label{eq:Dx} \\
 K^\kappa(x_i)
 &= \sum_{j=1}^{4}\left(
    2\Delta_j x_j^\kappa
    - x_j^2 \frac{\partial}{\partial x_j^\kappa}
    + 2 x_j^\kappa x_j^\alpha \frac{\partial}{\partial x_j^\alpha}
    \right) .
 \label{eq:Kx}
\end{align}
As is standard in coordinate-space CFT, the general solution of Eqs.~\eqref{eq:posCWIs} consists of a power-law prefactor built from squared distances $x_{ij}^2 = (\xx_i - \xx_j)^2$ times an arbitrary function of the two invariant cross ratios
\begin{equation}
 u_x = \frac{x_{12}^2 x_{34}^2}{x_{13}^2 x_{24}^2},
 \qquad
 v_x = \frac{x_{14}^2 x_{23}^2}{x_{13}^2 x_{24}^2} .
 \label{eq:posCrossRatios}
\end{equation}
Explicitly, with four arbitrary physical dimensions $\Delta_i$, the prefactor may be written in the standard form
\begin{equation}
 \Phi(\xx_i) = \mathcal{P}_x(\xx_i)\,\mathcal{G}(u_x,v_x) ,
 \label{eq:posGeneralSol}
\end{equation}
where
\begin{equation}
 \mathcal{P}_x(\xx_i)
 = \frac{1}{(x_{12}^2)^{(\Delta_1+\Delta_2)/2} (x_{34}^2)^{(\Delta_3+\Delta_4)/2}}
   \left(\frac{x_{24}^2}{x_{14}^2}\right)^{(\Delta_1-\Delta_2)/2}
   \left(\frac{x_{14}^2}{x_{13}^2}\right)^{(\Delta_3-\Delta_4)/2} .
 \label{eq:posPrefactor}
\end{equation}

Passing to momentum space removes the overall translation-invariance delta function by setting $\bar{\pp}_4 = -\pp_1 - \pp_2 - \pp_3$. Because the four-point function is a parity-even Euclidean scalar in $d > 2$, where generic triples $(\pp_1,\pp_2,\pp_3)$ are linearly independent with positive Gram determinant (with parity invariance automatic from $SO(d)$ invariance for $d \ge 4$, and imposed explicitly in $d = 3$ to exclude the volume pseudoscalar discussed in Sec.~\ref{sec:d3Explicit}), the reduced correlator depends on six independent scalar invariants, which we take to be the four external momentum magnitudes $p_i = |\pp_i|$ (with $\pp_4 = \bar{\pp}_4$) and the two channel magnitudes $s$ and $t$, defined by
\begin{equation}
 s^2 = (\pp_1 + \pp_2)^2 = (\pp_3 + \pp_4)^2 ,
 \qquad
 t^2 = (\pp_2 + \pp_3)^2 = (\pp_4 + \pp_1)^2 .
 \label{eq:stDef}
\end{equation}
We write the reduced momentum-space correlator as
\begin{equation}
 \langle O_1(\pp_1) O_2(\pp_2) O_3(\pp_3) O_4(\bar{\pp}_4) \rangle'
 = \Phi(p_1, p_2, p_3, p_4, s, t) .
 \label{eq:momCorr}
\end{equation}
Fourier transforming Eqs.~\eqref{eq:Dx}--\eqref{eq:Kx} converts the first-order dilatation identity into a homogeneity equation and turns the first-order special conformal identity into a second-order partial differential system~\cite{CM},
\begin{equation}
 D(p_i)\,\Phi = 0, \qquad K^\kappa(p_i)\,\Phi = 0 ,
 \label{eq:momCWIs}
\end{equation}
with the momentum-space Ward operators acting on the three independent momenta $\pp_1, \pp_2, \pp_3$,
\begin{align}
 D(p_i)
 &= \sum_{i=1}^{3} \pp_i \cdot \frac{\partial}{\partial \pp_i} + 3d - \Delta_t ,
 \qquad \Delta_t = \sum_{i=1}^{4} \Delta_i ,
 \label{eq:Dp} \\
 K^\kappa(p_i)
 &= \sum_{i=1}^{3}\left[
    2(\Delta_i - d)\frac{\partial}{\partial p_{i\kappa}}
    + p_i^\kappa \frac{\partial^2}{\partial p_i^\alpha \partial p_{i\alpha}}
    - 2 p_i^\alpha \frac{\partial^2}{\partial p_i^\alpha \partial p_{i\kappa}}
    \right] .
 \label{eq:Kp}
\end{align}
When these derivatives act on $\Phi(p_1,p_2,p_3,p_4,s,t)$, the origin of both shifts in Eqs.~\eqref{eq:Dp}--\eqref{eq:Kp} follows directly from the four-point Fourier relation
\begin{equation}
 \int_{\mathbb{R}^{4d}} \left(\prod_{j=1}^{4} \dd^d\xx_j\, e^{-\mathrm{i}\pp_j\cdot\xx_j}\right) \Phi(\xx_i)
 = (2\pi)^d\,\delta^{(d)}\!\left(\sum_{j=1}^{4} \pp_j\right) \Phi(p_1, p_2, p_3, p_4, s, t) .
 \label{eq:fourierStrip}
\end{equation}
Integrating $D(x_i)\Phi(\xx_i) = 0$ against the exponential kernel and separating the overall translation coordinate $\xx_4$ from the three relative displacements $\tilde{\xx}_i = \xx_i - \xx_4$ ($i = 1, 2, 3$) produces four integrations by parts contributing $-4d$, while stripping the momentum-conserving delta function (which itself carries dilatation weight $-d$) restores $+d$ and leaves $+3d - \Delta_t$ in Eq.~\eqref{eq:Dp}. In the same relative coordinates, the fourth displacement $\tilde{\xx}_4$ vanishes identically while the coefficients multiplying $\xx_4$ inside $K^\kappa(x_i)$ cancel by dilatation and rotational invariance; consequently, $K^\kappa(p_i)$ acts purely on the three independent vectors $(\pp_1, \pp_2, \pp_3)$ without generating derivatives of the delta function. Differentiating the dependent invariants $p_4$, $s$, and $t$ through the chain rule, the dilatation identity in the six scalar magnitudes becomes simply
\begin{equation}
 \left(\sum_{i=1}^{4} p_i \frac{\partial}{\partial p_i}
       + s \frac{\partial}{\partial s}
       + t \frac{\partial}{\partial t}
       + 3d - \Delta_t\right)\Phi = 0 .
 \label{eq:dilatationScalar}
\end{equation}
For the special conformal identity, using Eq.~\eqref{eq:dilatationScalar} to simplify mixed invariant derivatives and collecting the coefficients of the three independent momentum vectors in the sign convention of Ref.~\cite[Eqs.~(3.8)--(3.10)]{CM} yields the vector decomposition
\begin{equation}
 -\bm{K}(p_i)\,\Phi = \pp_1 C_1 + \pp_2 C_2 + \pp_3 C_3 .
 \label{eq:vectorDecomp}
\end{equation}
The explicit Cartesian chain-rule evaluation is carried out step by step in Appendix~\ref{app:wardDerivatives}. Introducing the four single-leg radial Bessel operators
\begin{equation}
 \Krad_i = \frac{\partial^2}{\partial p_i^2} + \frac{d - 2\Delta_i + 1}{p_i}\frac{\partial}{\partial p_i} ,
 \qquad i = 1, 2, 3, 4 ,
 \label{eq:KradDef}
\end{equation}
together with the two first-order channel combinations
\begin{align}
 \mathcal{J}_s
 &= \frac{1}{s}\frac{\partial}{\partial s}\Bigl[
    \bigl(p_1\partial_{p_1} + p_2\partial_{p_2} - p_3\partial_{p_3} - p_4\partial_{p_4}
          + \Delta_3 + \Delta_4 - \Delta_1 - \Delta_2\bigr)\Phi
    \Bigr] ,
 \label{eq:JsDef} \\
 \mathcal{J}_t
 &= \frac{1}{t}\frac{\partial}{\partial t}\Bigl[
    \bigl(p_2\partial_{p_2} + p_3\partial_{p_3} - p_1\partial_{p_1} - p_4\partial_{p_4}
          + \Delta_1 + \Delta_4 - \Delta_2 - \Delta_3\bigr)\Phi
    \Bigr] ,
 \label{eq:JtDef}
\end{align}
the three scalar coefficients in Eq.~\eqref{eq:vectorDecomp} take the compact form
\begin{align}
 C_1 &= (\Krad_1 - \Krad_4)\Phi + \mathcal{J}_s + \frac{p_2^2 - p_3^2}{st}\frac{\partial^2\Phi}{\partial s\,\partial t} ,
 \label{eq:C1explicit} \\
 C_2 &= (\Krad_2 - \Krad_4)\Phi + \mathcal{J}_s + \mathcal{J}_t + \frac{p_2^2 - p_4^2}{st}\frac{\partial^2\Phi}{\partial s\,\partial t} ,
 \label{eq:C2explicit} \\
 C_3 &= (\Krad_3 - \Krad_4)\Phi + \mathcal{J}_t + \frac{p_2^2 - p_1^2}{st}\frac{\partial^2\Phi}{\partial s\,\partial t} .
 \label{eq:C3explicit}
\end{align}
Up to this point, Eqs.~\eqref{eq:dilatationScalar} and \eqref{eq:C1explicit}--\eqref{eq:C3explicit} are completely general in $d > 2$ and hold for any dilatation-covariant parity-even scalar four-point function in momentum space prior to imposing dual conformal symmetry~\cite{CM,CMAxioms}.

\subsection{Dual CWIs in \texorpdfstring{$\yy_i$}{dual y} coordinates with general weights}
\label{sec:dualCWIs}

\begin{figure}[tbp]
 \centering
\begin{tikzpicture}[x=1.18cm,y=1.08cm,>=stealth,every node/.style={font=\small}]
 \coordinate (y1) at (0,1.95);
 \coordinate (y2) at (5.3,1.95);
 \coordinate (y3) at (4.85,0);
 \coordinate (y4) at (0.55,0);
 \draw[dccblue,line width=.75pt,dashed] (y1) --
  node[pos=.70,above,sloped,fill=white,inner sep=1.4pt] {$s^2=y_{13}^2$} (y3);
 \draw[dccred,line width=.75pt,densely dotted] (y2) --
  node[pos=.76,above,sloped,fill=white,inner sep=1.4pt] {$t^2=y_{24}^2$} (y4);
 \draw[dccink,line width=.85pt,postaction={decorate},decoration={
  markings,mark=at position .53 with {\arrow{stealth}}}]
  (y2) -- node[above=4pt] {$\bm p_1=\bm y_1-\bm y_2\ (\Delta_1)$} (y1);
 \draw[dccink,line width=.85pt,postaction={decorate},decoration={
  markings,mark=at position .54 with {\arrow{stealth}}}]
  (y3) -- node[right=6pt] {$\bm p_2\ (\Delta_2)$} (y2);
 \draw[dccink,line width=.85pt,postaction={decorate},decoration={
  markings,mark=at position .54 with {\arrow{stealth}}}]
  (y4) -- node[below=4pt] {$\bm p_3=\bm y_3-\bm y_4\ (\Delta_3)$} (y3);
 \draw[dccink,line width=.85pt,postaction={decorate},decoration={
  markings,mark=at position .54 with {\arrow{stealth}}}]
  (y1) -- node[left=6pt] {$\bm p_4\ (\Delta_4)$} (y4);
 \fill[dccink] (y1) circle (2.2pt) node[above left=2pt] {$\bm y_1\ (w_1)$};
 \fill[dccink] (y2) circle (2.2pt) node[above right=2pt] {$\bm y_2\ (w_2)$};
 \fill[dccink] (y3) circle (2.2pt) node[below right=2pt] {$\bm y_3\ (w_3)$};
 \fill[dccink] (y4) circle (2.2pt) node[below left=2pt] {$\bm y_4\ (w_4)$};
\end{tikzpicture}
 \caption{Dual region coordinates $\yy_i$ for the cyclic ordering $(1,2,3,4)$. The oriented sides represent the incoming momenta $\pp_i = \yy_i - \yy_{i+1}$ carrying physical dimensions $\Delta_i$, the two diagonals give the channel invariants $s^2 = y_{13}^2$ and $t^2 = y_{24}^2$, and each vertex $\yy_i$ carries an independent dual conformal weight $w_i$.}
 \label{fig:dualQuad}
\end{figure}
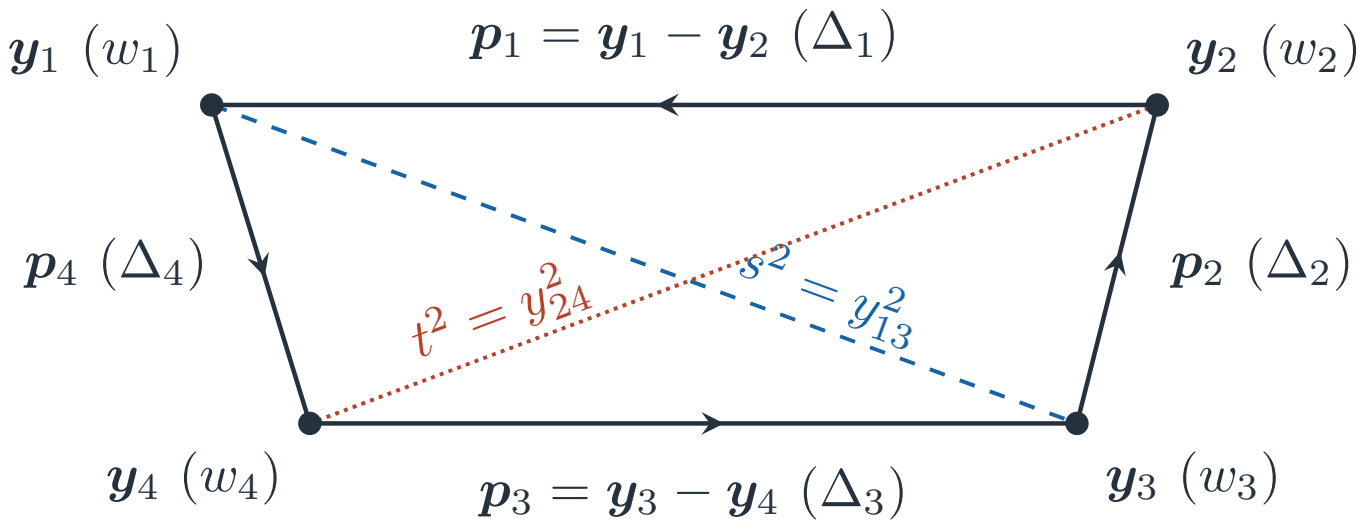

We now follow the geometric strategy of Ref.~\cite{CM} and introduce dual region coordinates $\yy_1,\yy_2,\yy_3,\yy_4$ associated with the cyclic ordering $(1,2,3,4)$ by setting
\begin{equation}
 \pp_1 = \yy_1 - \yy_2 , \qquad
 \pp_2 = \yy_2 - \yy_3 , \qquad
 \pp_3 = \yy_3 - \yy_4 , \qquad
 \pp_4 = \yy_4 - \yy_1 ,
 \label{eq:dualCoords}
\end{equation}
with $\yy_5 \equiv \yy_1$. Momentum conservation is now an identity, and the external momenta determine the dual vertices $\yy_i$ up to an overall translation. Writing $y_{ij}^2 = (\yy_i - \yy_j)^2$, the four sides and two diagonals of the dual quadrilateral coincide with the six kinematic invariants,
\begin{equation}
 y_{12}^2 = p_1^2, \quad
 y_{23}^2 = p_2^2, \quad
 y_{34}^2 = p_3^2, \quad
 y_{41}^2 = p_4^2, \quad
 y_{13}^2 = s^2, \quad
 y_{24}^2 = t^2 ,
 \label{eq:dualDistances}
\end{equation}
as illustrated in Fig.~\ref{fig:dualQuad}. Notice in contrast that the third Mandelstam invariant,
\begin{equation}
 u_{\mathrm{M}}^2 = (\pp_1 + \pp_3)^2
 = (\yy_{12} + \yy_{34})^2
 = p_1^2 + p_2^2 + p_3^2 + p_4^2 - s^2 - t^2 ,
 \label{eq:uMQuadIdentity}
\end{equation}
is an alternating linear combination of the six squared chords rather than a single squared distance $y_{ij}^2$ between two dual vertices. Under a finite dual inversion $\yy_i \mapsto \yy_i / y_i^2$, each individual chord $y_{ij}^2$ transforms multiplicatively, whereas the sum~\eqref{eq:uMQuadIdentity} mixes distinct vertex factors. This simple geometric fact explains why dual conformal covariance in $\yy_i$ belongs intrinsically to a fixed cyclic ordering $(1,2,3,4)$, and foreshadows the nontrivial crossing behavior encountered when summing over non-cyclic permutations in Sec.~\ref{sec:crossing}.

In exact structural analogy with the position-space equations~\eqref{eq:posCWIs}--\eqref{eq:Kx}, we impose a second conformal symmetry acting directly on the dual vertices $\yy_i$ with four \emph{arbitrary} dual scaling weights $(w_1, w_2, w_3, w_4)$:
\begin{equation}
 D(y_i)\,\Phi(\yy_i) = 0, \qquad K^\kappa(y_i)\,\Phi(\yy_i) = 0 ,
 \label{eq:dualCWIs}
\end{equation}
where the first-order dual dilatation and dual special conformal generators are exact mirrors of Eqs.~\eqref{eq:Dx}--\eqref{eq:Kx},
\begin{align}
 D(y_i)
 &= \sum_{j=1}^{4}\left(y_j^\alpha \frac{\partial}{\partial y_j^\alpha} + w_j\right) ,
 \label{eq:Dy} \\
 K^\kappa(y_i)
 &= \sum_{j=1}^{4}\left(
    2 w_j y_j^\kappa
    - y_j^2 \frac{\partial}{\partial y_j^\kappa}
    + 2 y_j^\kappa y_j^\alpha \frac{\partial}{\partial y_j^\alpha}
    \right) .
 \label{eq:Ky}
\end{align}
Under a finite dual inversion $\yy_i \mapsto \yy_i / y_i^2$, Eqs.~\eqref{eq:dualCWIs}--\eqref{eq:Ky} are equivalent to the finite covariance law
\begin{equation}
 \Phi\!\left(\frac{\yy_1}{y_1^2}, \frac{\yy_2}{y_2^2}, \frac{\yy_3}{y_3^2}, \frac{\yy_4}{y_4^2}\right)
 = \left[\prod_{i=1}^{4} (y_i^2)^{w_i}\right] \Phi(\yy_1,\yy_2,\yy_3,\yy_4) .
 \label{eq:dualInversion}
\end{equation}
Because Eqs.~\eqref{eq:dualCWIs}--\eqref{eq:Ky} are algebraically identical to the ordinary four-point coordinate CWIs with $\xx_i \to \yy_i$ and $\Delta_i \to w_i$, their general parity-even solution is written down immediately without any restriction on the weights $w_i$. Just as in Eq.~\eqref{eq:posCrossRatios}, there are two dual conformal cross ratios invariant under $D(y_i)$ and $K^\kappa(y_i)$:
\begin{equation}
 x \equiv u(\yy_i) = \frac{y_{12}^2 y_{34}^2}{y_{13}^2 y_{24}^2} = \frac{p_1^2 p_3^2}{s^2 t^2} ,
 \qquad
 y \equiv v(\yy_i) = \frac{y_{23}^2 y_{41}^2}{y_{13}^2 y_{24}^2} = \frac{p_2^2 p_4^2}{s^2 t^2} .
 \label{eq:dualCrossRatios}
\end{equation}
Pairing the opposite dual vertices $(1,3)$ and $(2,4)$, whose squared distances are the channel invariants $s^2 = y_{13}^2$ and $t^2 = y_{24}^2$, the general solution of Eqs.~\eqref{eq:dualCWIs} at definite dual weights $(w_1,w_2,w_3,w_4)$ takes the standard cross-ratio prefactor form~\cite{DolanOsbornOPE}
\begin{equation}
 \Phi(\yy_i)
 = \frac{1}{(y_{13}^2)^{(w_1+w_3)/2} (y_{24}^2)^{(w_2+w_4)/2}}
   \left(\frac{y_{23}^2}{y_{12}^2}\right)^{(w_1-w_3)/2}
   \left(\frac{y_{41}^2}{y_{12}^2}\right)^{(w_2-w_4)/2}
   \widehat{F}(x, y) .
 \label{eq:dualDOform}
\end{equation}
Under dual inversion, each squared chord rescales by $(y_i^2 y_j^2)^{-1}$, reproducing the exact inversion factor $(y_i^2)^{w_i}$ at every vertex $i = 1,\dots,4$.

Equation~\eqref{eq:dualDOform} clarifies the relation to Ref.~\cite{CM}. In Ref.~\cite{CM}, all four dual scaling weights were taken equal,
\begin{equation}
 w_1 = w_2 = w_3 = w_4 = -n_s ,
 \label{eq:equalDualWeights}
\end{equation}
which eliminated both ratio factors in Eq.~\eqref{eq:dualDOform} and forced the two diagonal powers $(w_1+w_3)/2$ and $(w_2+w_4)/2$ to coincide, collapsing the prefactor to $(s^2 t^2)^{n_s}$. Allowing four arbitrary dual weights $(w_1,w_2,w_3,w_4)$ restores the full freedom of the $\yy_i$-coordinate Ward identities.

For algebraic calculations in momentum space, it is convenient to eliminate $y_{41}^2 = p_4^2$ from the prefactor of Eq.~\eqref{eq:dualDOform} via
\begin{equation}
 p_4^2 = \frac{y\, s^2 t^2}{p_2^2} ,
 \qquad
 F(x, y) \equiv y^{(w_2 - w_4)/2}\,\widehat{F}(x, y) .
 \label{eq:canonicalAbsorb}
\end{equation}
Equivalently, any powers of $p_3^2$ and $p_4^2$ can be absorbed into $F(x,y)$ via Eq.~\eqref{eq:dualCrossRatios}, yielding the canonical general dual conformal ansatz (DCA):
\begin{equation}
 \Phi(p_1, p_2, p_3, p_4, s, t) = P\, F(x, y),
 \qquad
 P = (p_1^2)^{\lambda_1} (p_2^2)^{\lambda_2} (s^2)^{n_s} (t^2)^{n_t} .
 \label{eq:generalDCA}
\end{equation}
The four canonical prefactor exponents $(\lambda_1,\lambda_2,n_s,n_t)$ are in exact one-to-one linear correspondence with the four dual conformal weights $(w_1,w_2,w_3,w_4)$. Reading off the powers at each dual vertex gives
\begin{align}
 w_1 &= -\lambda_1 - n_s , &
 w_2 &= -\lambda_1 - \lambda_2 - n_t , \notag\\
 w_3 &= -\lambda_2 - n_s , &
 w_4 &= -n_t ,
 \label{eq:wFromExponents}
\end{align}
and inverting this linear system expresses the momentum-space prefactor directly in terms of the dual weights:
\begin{align}
 \lambda_1 &= \frac{w_3 + w_4 - w_1 - w_2}{2} , &
 \lambda_2 &= \frac{w_1 + w_4 - w_2 - w_3}{2} , \notag\\
 n_s &= \frac{w_2 - w_1 - w_3 - w_4}{2} , &
 n_t &= -w_4 .
 \label{eq:exponentsFromW}
\end{align}
Notice two particularly clean linear combinations. First, because $D(y_i)$ measures the negative of the momentum homogeneity degree, comparing $D(y_i)\Phi = 0$ with the ordinary dilatation identity $D(p_i)\Phi = 0$ links the total dual weight $w_t$ directly to the physical dimension sum $\Delta_t$:
\begin{equation}
 \lambda_1 + \lambda_2 + n_s + n_t = \frac{\Delta_t - 3d}{2} ,
 \qquad
 w_t = \sum_{i=1}^{4} w_i = 3d - \Delta_t .
 \label{eq:dilatationDictionary}
\end{equation}
Second, the difference between the two diagonal exponents $n_s$ and $n_t$ measures directly the imbalance between the two opposite pairs of dual weights,
\begin{equation}
 \nu \equiv n_s - n_t = \frac{(w_2 + w_4) - (w_1 + w_3)}{2} .
 \label{eq:nuDef}
\end{equation}
Thus, once ordinary dilatation fixes $w_t = 3d - \Delta_t$, extending the equal-weight ansatz of Ref.~\cite{CM} to general $\yy_i$-coordinate Ward identities introduces three additional dual-weight parameters: the two opposite-vertex differences $w_1 - w_3$ and $w_2 - w_4$, and the diagonal imbalance $\nu$ (the $4\times 4$ linear transformation~\eqref{eq:wFromExponents} has determinant $2$ and is globally invertible for every dimension assignment).

\subsection{Reduction of the joint Ward system in \texorpdfstring{$d > 2$}{d > 2}}
\label{sec:scalarReduction}

We now substitute the general dual conformal ansatz~\eqref{eq:generalDCA} into the ordinary momentum-space special conformal Ward identities~\eqref{eq:C1explicit}--\eqref{eq:C3explicit}. Define the logarithmic Euler operators in the dual cross ratios,
\begin{equation}
 \theta_x = x\frac{\partial}{\partial x} , \qquad
 \theta_y = y\frac{\partial}{\partial y} , \qquad
 \Theta = \theta_x + \theta_y .
 \label{eq:eulerOps}
\end{equation}
Treating the six magnitudes $(p_1,p_2,p_3,p_4,s,t)$ as independent arguments of $P\,F(x,y)$, the chain rule yields the six elementary logarithmic derivatives
\begin{align}
 \frac{1}{2P}\, p_1 \partial_{p_1} \Phi &= (\lambda_1 + \theta_x) F , &
 \frac{1}{2P}\, p_2 \partial_{p_2} \Phi &= (\lambda_2 + \theta_y) F , \notag\\
 \frac{1}{2P}\, p_3 \partial_{p_3} \Phi &= \theta_x F , &
 \frac{1}{2P}\, p_4 \partial_{p_4} \Phi &= \theta_y F , \notag\\
 \frac{1}{2P}\, s \partial_s \Phi &= (n_s - \Theta) F , &
 \frac{1}{2P}\, t \partial_t \Phi &= (n_t - \Theta) F .
 \label{eq:sixEuler}
\end{align}
Rewriting the radial operator~\eqref{eq:KradDef} in Euler form,
\begin{equation}
 \Krad_i = \frac{1}{p_i^2}\,(p_i\partial_{p_i})(p_i\partial_{p_i} + d - 2\Delta_i) ,
 \label{eq:KradEuler}
\end{equation}
we evaluate each radial derivative immediately from Eq.~\eqref{eq:sixEuler}:
\begin{align}
 \frac{\Krad_1\Phi}{4P} &= \frac{1}{p_1^2}(\theta_x + \lambda_1)(\theta_x + \lambda_1 + d/2 - \Delta_1)F , \notag\\
 \frac{\Krad_2\Phi}{4P} &= \frac{1}{p_2^2}(\theta_y + \lambda_2)(\theta_y + \lambda_2 + d/2 - \Delta_2)F , \notag\\
 \frac{\Krad_3\Phi}{4P} &= \frac{1}{p_3^2}\,\theta_x(\theta_x + d/2 - \Delta_3)F , \notag\\
 \frac{\Krad_4\Phi}{4P} &= \frac{1}{p_4^2}\,\theta_y(\theta_y + d/2 - \Delta_4)F .
 \label{eq:fourRadials}
\end{align}
In the two first-order channel terms~\eqref{eq:JsDef}--\eqref{eq:JtDef}, the derivatives $\theta_x$ and $\theta_y$ cancel identically between opposite legs:
\begin{align}
 \frac{\mathcal{J}_s}{4P} &= \frac{\ell_s}{s^2}(n_s - \Theta)F , &
 \ell_s &= \lambda_1 + \lambda_2 + \frac{\Delta_3 + \Delta_4 - \Delta_1 - \Delta_2}{2} ,
 \label{eq:lsDef} \\
 \frac{\mathcal{J}_t}{4P} &= \frac{\ell_t}{t^2}(n_t - \Theta)F , &
 \ell_t &= \lambda_2 - \lambda_1 + \frac{\Delta_1 + \Delta_4 - \Delta_2 - \Delta_3}{2} .
 \label{eq:ltDef}
\end{align}
Finally, applying the last two lines of Eq.~\eqref{eq:sixEuler} in succession yields the mixed channel derivative,
\begin{equation}
 \frac{1}{st}\frac{\partial^2 \Phi}{\partial s\,\partial t}
 = \frac{4P}{s^2 t^2}\, H F ,
 \qquad
 H = (\Theta - n_s)(\Theta - n_t) .
 \label{eq:mixedChannel}
\end{equation}
The prefactors of the mixed derivative in $C_1$, $C_2$, and $C_3$ can be split cleanly into single-leg denominators by using the definition~\eqref{eq:dualCrossRatios} of $x$ and $y$:
\begin{equation}
 \frac{p_2^2 - p_3^2}{s^2 t^2} = \frac{y}{p_4^2} - \frac{x}{p_1^2} , \qquad
 \frac{p_2^2 - p_4^2}{s^2 t^2} = \frac{y}{p_4^2} - \frac{y}{p_2^2} , \qquad
 \frac{p_2^2 - p_1^2}{s^2 t^2} = \frac{y}{p_4^2} - \frac{x}{p_3^2} .
 \label{eq:mixedSplit}
\end{equation}
Grouping each term with its matching denominator $1/p_i^2$, we define the four reduced cross-ratio operators
\begin{align}
 \E_1 &= (\theta_x + \lambda_1)(\theta_x + \lambda_1 + d/2 - \Delta_1) - x H , \notag\\
 \E_2 &= (\theta_y + \lambda_2)(\theta_y + \lambda_2 + d/2 - \Delta_2) - y H , \notag\\
 \E_3 &= \theta_x(\theta_x + d/2 - \Delta_3) - x H , \notag\\
 \E_4 &= \theta_y(\theta_y + d/2 - \Delta_4) - y H ,
 \label{eq:Eops}
\end{align}
where $x$ and $y$ multiply $H$ from the left. The three scalar coefficients~\eqref{eq:C1explicit}--\eqref{eq:C3explicit} then take the compact form
\begin{align}
 \frac{C_1}{4P}
 &= \frac{\E_1 F}{p_1^2} - \frac{\E_4 F}{p_4^2} + \frac{\ell_s}{s^2}(n_s - \Theta)F , \notag\\
 \frac{C_2}{4P}
 &= \frac{\E_2 F}{p_2^2} - \frac{\E_4 F}{p_4^2} + \frac{\ell_s}{s^2}(n_s - \Theta)F + \frac{\ell_t}{t^2}(n_t - \Theta)F , \notag\\
 \frac{C_3}{4P}
 &= \frac{\E_3 F}{p_3^2} - \frac{\E_4 F}{p_4^2} + \frac{\ell_t}{t^2}(n_t - \Theta)F .
 \label{eq:CiReduced}
\end{align}

For generic Euclidean kinematics in $d > 2$, the three vectors $\pp_1, \pp_2, \pp_3$ are linearly independent, so Eq.~\eqref{eq:vectorDecomp} forces $C_1 = C_2 = C_3 = 0$ separately. Moreover, the six invariants $(p_1^2, p_2^2, p_3^2, p_4^2, s^2, t^2)$ are independent coordinates on the open positive-definite Gram domain: holding $x$ and $y$ fixed, we may vary $(p_1^2, p_2^2, s^2, t^2)$ freely while adjusting $p_3^2$ and $p_4^2$ according to
\begin{equation}
 p_3^2 = \frac{x s^2 t^2}{p_1^2} , \qquad p_4^2 = \frac{y s^2 t^2}{p_2^2} .
 \label{eq:fixedXY}
\end{equation}
Substituting Eq.~\eqref{eq:fixedXY} into $C_1 = 0$ gives
\begin{equation}
 \frac{\E_1 F}{p_1^2}
 - \frac{p_2^2}{y s^2 t^2}\,\E_4 F
 + \frac{\ell_s}{s^2}(n_s - \Theta)F = 0 .
 \label{eq:C1sep}
\end{equation}
Because $\E_1 F$, $\E_4 F$, and $\ell_s(n_s - \Theta)F$ depend solely on $(x,y)$, varying $p_1^2$ and $p_2^2$ independently forces all three coefficients to vanish identically. Applying the same reasoning to $C_3 = 0$, where $1/p_3^2 = p_1^2/(x s^2 t^2)$ varies independently of $1/t^2$, sets $\E_3 F = 0$ and $\ell_t(n_t - \Theta)F = 0$, after which $C_2 = 0$ immediately gives $\E_2 F = 0$. The joint Ward system therefore decomposes into six independent scalar differential equations:
\begin{equation}
 \E_i F = 0 \quad (i = 1, 2, 3, 4),
 \qquad
 \ell_s(n_s - \Theta)F = 0 ,
 \qquad
 \ell_t(n_t - \Theta)F = 0 .
 \label{eq:jointSystem}
\end{equation}

Equation~\eqref{eq:jointSystem} exhibits a direct structural dichotomy controlled by the mixed channel operator $H = (\Theta - n_s)(\Theta - n_t)$ of Eq.~\eqref{eq:mixedChannel}. Whenever $HF \not\equiv 0$, the mixed $s,t$ derivative couples the equations for $x$ and $y$, forcing opposite-leg Casimir equality and leading to the generalized Appell $F_4$ family analyzed in Sec.~\ref{sec:appell}. Whenever $HF = 0$, the mixed derivative vanishes identically, decoupling the radial equations and producing exact power and logarithmic solutions for unequal dimensions, which we classify in Sec.~\ref{sec:powers}. A unified summary of both sectors and their position-space duals is given in Table~\ref{tab:classification} and Appendix~\ref{app:summary}.

\section{The Hypergeometric Sector (\texorpdfstring{$HF \not\equiv 0$}{HF != 0}): Appell \texorpdfstring{$F_4$}{F4} Solutions and Shadow Reflections}
\label{sec:appell}

We examine first the coupled sector in which the mixed channel derivative~\eqref{eq:mixedChannel} does not vanish identically, $HF \not\equiv 0$. Here the six scalar Ward equations~\eqref{eq:jointSystem} reduce directly to a pair of Appell $F_4$ equations while fixing the prefactor exponents and restricting the external scaling dimensions.

\subsection{Opposite-leg Casimir equality and universal dual weights}
\label{sec:casimirWeights}

Inspecting the four operators~\eqref{eq:Eops}, we observe that the two operators associated with opposite sides of the dual quadrilateral, namely legs $(1,3)$ and legs $(2,4)$, share the exact same mixed-channel term ($-xH$ and $-yH$, respectively). Taking their differences eliminates the $H$ term completely and isolates purely radial first-order constraints in $x$ and $y$:
\begin{align}
 (\E_1 - \E_3)F
 &= \left[(2\lambda_1 + \Delta_3 - \Delta_1)\,\theta_x
          + \lambda_1\!\left(\lambda_1 + \frac{d}{2} - \Delta_1\right)\right]F = 0 ,
 \label{eq:diff13} \\
 (\E_2 - \E_4)F
 &= \left[(2\lambda_2 + \Delta_4 - \Delta_2)\,\theta_y
          + \lambda_2\!\left(\lambda_2 + \frac{d}{2} - \Delta_2\right)\right]F = 0 .
 \label{eq:diff24}
\end{align}
Suppose for a moment that the coefficient of $\theta_x$ in Eq.~\eqref{eq:diff13} were nonzero. Then Eq.~\eqref{eq:diff13} would pin $F$ to a single eigenfunction of $\theta_x$ with fixed eigenvalue. However, the operator $\E_3$ in Eq.~\eqref{eq:Eops} does not commute with $\theta_x$:
\begin{equation}
 [\theta_x, \E_3] = -x H .
 \label{eq:commThetaE3}
\end{equation}
If $\theta_x F = \mu F$ for a constant eigenvalue $\mu$ while $\E_3 F = 0$, evaluating both sides of Eq.~\eqref{eq:commThetaE3} on $F$ immediately yields $x H F = 0$, and hence $HF = 0$. The same reasoning applies to $\theta_y$ and $\E_4$ in Eq.~\eqref{eq:diff24}. Likewise, in the last two equations of Eq.~\eqref{eq:jointSystem}, a nonzero $\ell_s$ or $\ell_t$ would enforce $\Theta F = n_s F$ or $\Theta F = n_t F$, either of which immediately annihilates $H = (\Theta - n_s)(\Theta - n_t)$ because its two factors commute.

Consequently, for any nontrivial solution in the coupled sector $HF \not\equiv 0$, both difference operators~\eqref{eq:diff13}--\eqref{eq:diff24} must vanish identically as operators, and we must also have $\ell_s = \ell_t = 0$. Setting the coefficients of $\theta_x$ and $\theta_y$ to zero fixes $\lambda_1$ and $\lambda_2$ uniquely:
\begin{equation}
 \lambda_1 = \frac{\Delta_1 - \Delta_3}{2} , \qquad
 \lambda_2 = \frac{\Delta_2 - \Delta_4}{2} .
 \label{eq:lambdaFixed}
\end{equation}
Substituting Eq.~\eqref{eq:lambdaFixed} into Eqs.~\eqref{eq:lsDef}--\eqref{eq:ltDef} sets $\ell_s = 0$ and $\ell_t = 0$ automatically, with no further constraint. The ordinary dilatation condition~\eqref{eq:dilatationDictionary} then fixes only the \emph{sum} of the two diagonal exponents,
\begin{equation}
 n_s + n_t = \Delta_3 + \Delta_4 - \frac{3d}{2} ,
 \label{eq:nsPlusNt}
\end{equation}
leaving their difference $\nu = n_s - n_t$ completely unconstrained:
\begin{equation}
 n_s = \frac{\Delta_3 + \Delta_4}{2} - \frac{3d}{4} + \frac{\nu}{2} ,
 \qquad
 n_t = \frac{\Delta_3 + \Delta_4}{2} - \frac{3d}{4} - \frac{\nu}{2} .
 \label{eq:nsNtNu}
\end{equation}
Meanwhile, substituting Eq.~\eqref{eq:lambdaFixed} into the constant terms of Eqs.~\eqref{eq:diff13}--\eqref{eq:diff24} produces two quadratic restrictions on the external scaling dimensions:
\begin{equation}
 (\Delta_1 - \Delta_3)(d - \Delta_1 - \Delta_3) = 0 ,
 \qquad
 (\Delta_2 - \Delta_4)(d - \Delta_2 - \Delta_4) = 0 .
 \label{eq:casimirConditions}
\end{equation}

These two conditions carry a clear representation-theoretic meaning. In embedding space, the quadratic conformal Casimir $\mathcal{C}_2$ acting on a primary operator of scaling dimension $\Delta$ and symmetric traceless spin $\ell$ has eigenvalue~\cite[Eqs.~(1.5)--(1.6)]{DolanOsbornPartialWaves}
\begin{equation}
 \mathcal{C}_2 = \frac{1}{2} M_{AB} M^{BA} ,
 \qquad
 c_2(\Delta, \ell) = \Delta(\Delta - d) + \ell(\ell + d - 2) .
 \label{eq:casimirEigenvalue}
\end{equation}
For external scalars ($\ell = 0$), the eigenvalue $\Delta(\Delta - d)$ is invariant under the scalar shadow reflection $\Delta \mapsto d - \Delta$. Equation~\eqref{eq:casimirConditions} simply equates the scalar Casimir eigenvalues of legs $1$ and $3$, and independently those of legs $2$ and $4$. Thus, in each opposite pair of legs, the physical scaling dimensions must either be equal or add up to $d$:
\begin{equation}
 \Delta_1 = \Delta_3 \ \ \text{or}\ \ \Delta_1 + \Delta_3 = d ,
 \qquad
 \Delta_2 = \Delta_4 \ \ \text{or}\ \ \Delta_2 + \Delta_4 = d .
 \label{eq:fourDimensionCases}
\end{equation}

Substituting Eqs.~\eqref{eq:lambdaFixed} and~\eqref{eq:nsNtNu} back into our dual-weight dictionary~\eqref{eq:wFromExponents} yields a simple universal formula for the four dual conformal weights $(w_1,w_2,w_3,w_4)$ of the $\yy_i$-coordinate Ward identities~\eqref{eq:dualCWIs}:
\begin{equation}
 w_i = \frac{3d}{4} - \frac{\Delta_{i-1} + \Delta_i}{2} + (-1)^i \frac{\nu}{2} ,
 \qquad i = 1, 2, 3, 4 \quad (\Delta_0 \equiv \Delta_4) .
 \label{eq:universalDualWeights}
\end{equation}
This relation makes the generalization beyond Ref.~\cite{CM} directly explicit. Every dual vertex $\yy_i$ lies at the junction of the two adjacent incoming momenta $\pp_{i-1}$ and $\pp_i$, and its dual weight equals $3d/4$ minus the average of their physical dimensions, shifted by an alternating staggered offset $(-1)^i \nu/2$ around the quadrilateral. Setting $\Delta_1 = \Delta_3 = \Delta_x$, $\Delta_2 = \Delta_4 = \Delta_y$, and $\nu = 0$ makes all four averages equal and reduces Eq.~\eqref{eq:universalDualWeights} to the equal-weight case $w_i = 3d/4 - (\Delta_x+\Delta_y)/2$ of Ref.~\cite{CM}. Turning on $\nu \neq 0$ at those same physical dimensions keeps $w_1 = w_3$ and $w_2 = w_4$ while staggering the two opposite pairs apart by $\nu$, redistributing the fixed total power between $s^2$ and $t^2$. Note also that in the sum of any two adjacent dual weights around a side of the quadrilateral,
\begin{equation}
 w_i + w_{i+1}
 = \frac{3d}{2} - \Delta_i - \frac{\Delta_{i-1} + \Delta_{i+1}}{2} ,
 \label{eq:adjacentWeightSum}
\end{equation}
the alternating shifts $\pm \nu/2$ cancel identically, a structural property that renders the conformal Yangian evaluation parameters completely independent of $\nu$ in Sec.~\ref{sec:yangian}.

\subsection{Four-branch Appell \texorpdfstring{$F_4$}{F4} solutions and alternative DCA pivots}
\label{sec:appellSeries}

With Eqs.~\eqref{eq:lambdaFixed}--\eqref{eq:casimirConditions} satisfied, $\E_1 = \E_3$ and $\E_2 = \E_4$, and the entire six-equation system~\eqref{eq:jointSystem} collapses to two coupled second-order differential equations for $F(x,y)$. We define the parameters
\begin{equation}
 \alpha_0 = -n_s , \qquad
 \beta_0 = -n_t , \qquad
 \alpha_0 + \beta_0 = \frac{3d}{2} - \Delta_3 - \Delta_4 , \qquad
 \beta_0 - \alpha_0 = \nu .
 \label{eq:alpha0beta0}
\end{equation}
With these definitions, the remaining two equations $\E_3 F = 0$ and $\E_4 F = 0$ take the canonical Appell $F_4$ form:
\begin{align}
 \theta_x\!\left(\theta_x + \frac{d}{2} - \Delta_3\right) F
 &= x(\Theta + \alpha_0)(\Theta + \beta_0) F , \notag\\
 \theta_y\!\left(\theta_y + \frac{d}{2} - \Delta_4\right) F
 &= y(\Theta + \alpha_0)(\Theta + \beta_0) F .
 \label{eq:appellSystem}
\end{align}

The four Frobenius branches around $x = y = 0$ are read off directly from the indicial equations. Substituting the double-series trial expansion
\begin{equation}
 F(x, y) = x^a y^b \sum_{m, n \ge 0} f_{mn}\, x^m y^n
 \label{eq:trialExpansion}
\end{equation}
into Eq.~\eqref{eq:appellSystem}, the right-hand sides start one degree higher in $x$ or $y$, so the lowest powers on the left require
\begin{equation}
 a\!\left(a + \frac{d}{2} - \Delta_3\right) = 0 , \qquad
 b\!\left(b + \frac{d}{2} - \Delta_4\right) = 0 .
 \label{eq:indicial}
\end{equation}
Each pair of roots $(a,b)$ shifts the Euler operators by $a$ and $b$, yielding an Appell $F_4$ series. For generic nonresonant parameters, the general local solution at fixed dual weights is the four-term linear combination
\begin{equation}
 \Phi = (p_1^2)^{\lambda_1} (p_2^2)^{\lambda_2} (s^2)^{-\alpha_0} (t^2)^{-\beta_0}
        \sum_{a,b} c(a,b)\, x^a y^b\,
        F_4\!\bigl(\alpha(a,b), \beta(a,b); \gamma(a), \gamma'(b); x, y\bigr) ,
 \label{eq:generalAppellSol}
\end{equation}
where the sum runs over the four pairs of Fuchsian indices
\begin{equation}
 a \in \left\{0,\ \Delta_3 - \frac{d}{2}\right\} , \qquad
 b \in \left\{0,\ \Delta_4 - \frac{d}{2}\right\} ,
 \label{eq:abRoots}
\end{equation}
and the branch parameters are
\begin{align}
 \alpha(a,b) &= \alpha_0 + a + b , &
 \beta(a,b)  &= \beta_0 + a + b , \notag\\
 \gamma(a)   &= 1 + \frac{d}{2} - \Delta_3 + 2a , &
 \gamma'(b)  &= 1 + \frac{d}{2} - \Delta_4 + 2b .
 \label{eq:branchParams}
\end{align}
Here $F_4$ denotes the double hypergeometric series
\begin{equation}
 F_4(\alpha, \beta; \gamma, \gamma'; x, y)
 = \sum_{m,n \ge 0}
   \frac{(\alpha)_{m+n}(\beta)_{m+n}}{(\gamma)_m (\gamma')_n\, m!\, n!}\, x^m y^n ,
 \qquad
 (\kappa)_j = \frac{\Gamma(\kappa + j)}{\Gamma(\kappa)} .
 \label{eq:F4def}
\end{equation}
Indeed, matching the coefficient of $x^{a+m}y^{b+n}$ in the first equation of Eq.~\eqref{eq:appellSystem} yields the recurrence
\begin{equation}
 m(m + \gamma - 1)\, f_{mn}
 = (\alpha + m + n - 1)(\beta + m + n - 1)\, f_{m-1,n}
 \qquad (m \ge 1) ,
 \label{eq:F4recurrence}
\end{equation}
while the second equation advances $n$ with denominator $n(n + \gamma' - 1)$ and the same numerator, fixing $f_{mn}$ uniquely from $f_{00} = 1$. Comparing with the equal-weight solution of Ref.~\cite{CM}, where $\alpha_0 = \beta_0$ ($\nu = 0$) made the numerator $(\alpha)_{m+n}^2$ a perfect square, allowing $\nu \neq 0$ splits the two numerator Pochhammer parameters by $\beta(a,b) - \alpha(a,b) = \nu$.

This splitting also illuminates a subtle phenomenon encountered in Sec.~6 of Ref.~\cite{CM}, where alternative dual conformal ans\"atze pivoted on $(p_1^2 p_3^2)$ or $(p_2^2 p_4^2)$ instead of $(s^2 t^2)$ were tested. Passing to the $(p_1^2 p_3^2)$ pivot amounts to introducing the inverted cross ratios
\begin{equation}
 \tilde{x} = \frac{1}{x} = \frac{s^2 t^2}{p_1^2 p_3^2} , \qquad
 \tilde{y} = \frac{y}{x} = \frac{p_2^2 p_4^2}{p_1^2 p_3^2} ,
 \label{eq:altPivotVars}
\end{equation}
and rescaling the reduced function according to
\begin{equation}
 F(x, y) = \tilde{x}^{\alpha_0}\,\widetilde{F}(\tilde{x}, \tilde{y}) ,
 \qquad
 \theta_x = -\theta_{\tilde{x}} - \theta_{\tilde{y}} , \qquad
 \theta_y = \theta_{\tilde{y}} , \qquad
 \Theta = -\theta_{\tilde{x}} .
 \label{eq:altPivotTransform}
\end{equation}
This change of variables maps the system~\eqref{eq:appellSystem} directly into a new Appell $F_4$ system in $(\tilde{x}, \tilde{y})$:
\begin{align}
 \theta_{\tilde{x}}(\theta_{\tilde{x}} - \nu)\widetilde{F}
 &= \tilde{x}(\theta_{\tilde{x}} + \theta_{\tilde{y}} + \alpha_0)
             (\theta_{\tilde{x}} + \theta_{\tilde{y}} + \alpha_0 + \Delta_3 - d/2)\widetilde{F} , \notag\\
 \theta_{\tilde{y}}(\theta_{\tilde{y}} + d/2 - \Delta_4)\widetilde{F}
 &= \tilde{y}(\theta_{\tilde{x}} + \theta_{\tilde{y}} + \alpha_0)
             (\theta_{\tilde{x}} + \theta_{\tilde{y}} + \alpha_0 + \Delta_3 - d/2)\widetilde{F} .
 \label{eq:altPivotSystem}
\end{align}
The leading denominator parameter in $\tilde{x}$ is therefore $\tilde{\gamma} = 1 - \nu$. In Ref.~\cite{CM}, where $\nu = 0$, this parameter collapsed to the resonant integer $\tilde{\gamma} = 1$, forcing two of the four Frobenius power series to degenerate into logarithmic solutions and leaving only two pure $F_4$ branches. For generic $\nu \neq 0$, the degeneracy is lifted completely ($\tilde{\gamma} = 1 - \nu \notin \mathbb{Z}$), and the alternative pivot possesses four nondegenerate $F_4$ branches connected to Eq.~\eqref{eq:generalAppellSol} by the standard Appell inversion identity~\cite[Eq.~(2.37)]{CM}. At any resonant parameter value where two Frobenius roots differ by an integer, a uniform initial-value prescription for all four local solutions is detailed in Appendix~\ref{app:resonance}.

Finally, note the convergence domain of the series~\eqref{eq:F4def}. Each $F_4$ series converges absolutely in the diamond $\sqrt{|x|} + \sqrt{|y|} < 1$. In real Euclidean momentum space, however, translating $\yy_4$ to the origin and performing a dual inversion $\tilde{\yy}_a = \yy_{a4} / y_{a4}^2$ ($a = 1, 2, 3$) maps the three inverted distances to
\begin{equation}
 |\tilde{\yy}_1 - \tilde{\yy}_2| = \frac{p_1 p_3}{L_4} , \qquad
 |\tilde{\yy}_2 - \tilde{\yy}_3| = \frac{p_2 p_4}{L_4} , \qquad
 |\tilde{\yy}_1 - \tilde{\yy}_3| = \frac{s t}{L_4} , \qquad
 L_4 \equiv |y_{14}||y_{24}||y_{34}| .
 \label{eq:invEdgeLengths}
\end{equation}
Applying the Euclidean triangle inequality to $(\tilde{\yy}_1, \tilde{\yy}_2, \tilde{\yy}_3)$ immediately yields Ptolemy's inequality,
\begin{equation}
 p_1 p_3 + p_2 p_4 \ge s t ,
 \qquad \text{or equivalently} \qquad
 \sqrt{x} + \sqrt{y} \ge 1 ,
 \label{eq:ptolemy}
\end{equation}
with equality $\sqrt{x} + \sqrt{y} = 1$ attained inside real Euclidean momentum space precisely when $\tilde{\yy}_2$ lies on the line segment joining $\tilde{\yy}_1$ and $\tilde{\yy}_3$, i.e.\ whenever $(\yy_1,\yy_2,\yy_3,\yy_4)$ form a convex concyclic Euclidean quadrilateral (or its collinear limit). The open convergence diamond of Eq.~\eqref{eq:F4def} around $x = y = 0$ therefore has no overlap with real Euclidean four-point configurations, although it is readily entered in Lorentzian kinematics outside the Euclidean Ptolemy cone: for instance, choosing a Lorentzian dual configuration in $\mathbb{R}^{1,d-1}$ with equal spacelike external virtualities $p_i^2 = \mu^2 > 0$ and opposite-sign channel invariants $s^2 > 0$, $t^2 < 0$ obeying $|s^2 t^2| > 4\mu^4$ gives
\begin{equation}
 \sqrt{|x|} + \sqrt{|y|} = \frac{2\mu^2}{\sqrt{|s^2 t^2|}} < 1
 \label{eq:lorentzianDiamond}
\end{equation}
and places $(x, y)$ strictly inside the convergence diamond (cf.\ Ref.~\cite{CM}). The four Appell branches thus provide a local Frobenius basis whose global analytic continuation across the Euclidean Ptolemy cone and unique relative branch coefficients $c(a,b)$ are furnished by the triple-$K$ integral in Sec.~\ref{sec:tripleK}.

\subsection{Momentum-space scalar shadow transforms}
\label{sec:shadowMechanism}

The four dimension assignments in Eq.~\eqref{eq:fourDimensionCases} admit an immediate, elementary interpretation in terms of scalar shadow transforms~\cite{SimmonsDuffinShadow}. In ordinary position space, the shadow $\widetilde{O}_{d-\Delta}$ of a scalar primary $O_\Delta$ of dimension $\Delta$ is defined by the convolution
\begin{equation}
 \widetilde{O}_{d-\Delta}(\xx)
 = \int_{\mathbb{R}^d} \frac{\dd^d \xx_0}{[(\xx - \xx_0)^2]^{d-\Delta}}\, O_\Delta(\xx_0) ,
 \label{eq:posShadowDef}
\end{equation}
which transforms as a scalar primary of dimension $d - \Delta$. Passing to momentum space converts this convolution into simple algebraic multiplication on leg $i$ (up to an overall constant):
\begin{equation}
 \widetilde{O}_{d-\Delta_i}(\pp_i) \propto (p_i^2)^{d/2 - \Delta_i}\, O_{\Delta_i}(\pp_i) .
 \label{eq:momShadowDef}
\end{equation}

Because each squared external momentum is simultaneously a squared side length of the dual quadrilateral, $p_i^2 = y_{i,i+1}^2$, multiplying any DCC correlator $\Phi$ by $(p_i^2)^{d/2-\Delta_i}$ preserves dual conformal covariance automatically while shifting the two dual weights $w_i$ and $w_{i+1}$ adjacent to side $i$ by $\Delta_i - d/2$. One checks immediately that this shift preserves the universal formula~\eqref{eq:universalDualWeights} at fixed $\nu$. Starting from a pairwise-equal solution $\Phi_0$ with physical dimensions $(\Delta_x, \Delta_y, \Delta_x, \Delta_y)$, applying the momentum-space shadow transform to leg $1$, leg $2$, or both generates all remaining assignments in Eq.~\eqref{eq:fourDimensionCases}; for example, shadowing legs $1$ and $2$ produces
\begin{equation}
 \Phi_{\mathrm{sh}} = (p_1^2)^{d/2 - \Delta_x} (p_2^2)^{d/2 - \Delta_y} \Phi_0 ,
 \qquad
 (\Delta_1, \Delta_2, \Delta_3, \Delta_4) = (d - \Delta_x, d - \Delta_y, \Delta_x, \Delta_y) .
 \label{eq:twoShadows}
\end{equation}
Conversely, the difference equations~\eqref{eq:diff13}--\eqref{eq:diff24} prove that these shadow reflections exhaust every dimension assignment compatible with $HF \not\equiv 0$. In Sec.~\ref{sec:positionSpace} we organize these four branches starting from the unshadowed conformal box~\eqref{eq:twoShadows} and applying one or two scalar shadow transforms toward $\Phi_0$.

\section{The Decoupled Sector (\texorpdfstring{$HF = 0$}{HF = 0}): Power and Logarithmic Solutions for Unequal Dimensions}
\label{sec:powers}

We turn next to the second branch of the classification~\eqref{eq:jointSystem}, in which the mixed channel derivative~\eqref{eq:mixedChannel} vanishes identically:
\begin{equation}
 H F = (\Theta - n_s)(\Theta - n_t) F = 0 .
 \label{eq:HFzero}
\end{equation}
Physically, Eq.~\eqref{eq:HFzero} means that $\partial_s \partial_t \Phi = 0$, so at fixed external virtualities $p_i^2$ the correlator separates into a sum of a function of $s$ and a function of $t$. Because the coupling terms $-xH$ and $-yH$ drop out of all four operators~\eqref{eq:Eops}, the opposite-leg Casimir constraint~\eqref{eq:casimirConditions} no longer applies. This opens a broad class of exact DCC four-point solutions admitting up to three independently variable scaling dimensions.

\subsection{General power solutions at generic dimensions}
\label{sec:powerClassification}

When $HF = 0$, the four operators~\eqref{eq:Eops} decouple into four independent second-order radial Euler equations:
\begin{align}
 (\theta_x + \lambda_1)\!\left(\theta_x + \lambda_1 + \frac{d}{2} - \Delta_1\right) F &= 0 , &
 \theta_x\!\left(\theta_x + \frac{d}{2} - \Delta_3\right) F &= 0 , \notag\\
 (\theta_y + \lambda_2)\!\left(\theta_y + \lambda_2 + \frac{d}{2} - \Delta_2\right) F &= 0 , &
 \theta_y\!\left(\theta_y + \frac{d}{2} - \Delta_4\right) F &= 0 .
 \label{eq:decoupledEuler}
\end{align}
Away from the repeated-root locus $\Delta_3 = d/2$ or $\Delta_4 = d/2$, the joint kernel of the right-hand pair in Eq.~\eqref{eq:decoupledEuler} is spanned by the four monomials $x^a y^b$ with $a \in \{0, \Delta_3 - d/2\}$ and $b \in \{0, \Delta_4 - d/2\}$. Every operator in Eq.~\eqref{eq:jointSystem} acts diagonally on each monomial. Writing a single monomial directly in terms of the six momentum invariants,
\begin{equation}
 \Phi_{\mathrm{pow}} = \left[\prod_{i=1}^{4} (p_i^2)^{\eta_i}\right] (s^2)^{m_s} (t^2)^{m_t} ,
 \label{eq:powerMonomial}
\end{equation}
the exponents are related to the dual prefactor data by
\begin{equation}
 (\eta_1, \eta_2, \eta_3, \eta_4) = (\lambda_1 + a, \lambda_2 + b, a, b) ,
 \qquad
 (m_s, m_t) = (n_s - a - b, n_t - a - b) .
 \label{eq:powerExponents}
\end{equation}
Every such monomial is manifestly dual conformal, since each factor is a power of a squared dual distance, with dual weights
\begin{align}
 w_1 &= -\eta_1 - \eta_4 - m_s , &
 w_2 &= -\eta_1 - \eta_2 - m_t , \notag\\
 w_3 &= -\eta_2 - \eta_3 - m_s , &
 w_4 &= -\eta_3 - \eta_4 - m_t .
 \label{eq:powerDualWeights}
\end{align}

The four radial equations~\eqref{eq:decoupledEuler} simply enforce that each external exponent takes one of two shadow-related values:
\begin{equation}
 \eta_i = 0 \qquad \text{or} \qquad \eta_i = \Delta_i - \frac{d}{2} \qquad (i = 1, 2, 3, 4) .
 \label{eq:etaChoices}
\end{equation}
To express the remaining conditions compactly, define the four effective dimensions
\begin{equation}
 \widehat{\Delta}_i \equiv \Delta_i - 2\eta_i \in \{\Delta_i,\ d - \Delta_i\} .
 \label{eq:hatDelta}
\end{equation}
Substituting Eq.~\eqref{eq:powerMonomial} into the dilatation identity~\eqref{eq:dilatationDictionary}, the condition $HF = 0$ (which gives $m_s m_t = 0$), and the two channel equations $\ell_s m_s = \ell_t m_t = 0$ produces the complete algebraic classification of power solutions:
\begin{align}
 m_s + m_t &= \frac{1}{2}\left(\sum_{i=1}^{4} \widehat{\Delta}_i - 3d\right) ,
 \qquad
 m_s m_t = 0 ,
 \label{eq:powerCond1} \\
 m_s(\widehat{\Delta}_3 + \widehat{\Delta}_4 - \widehat{\Delta}_1 - \widehat{\Delta}_2) &= 0 ,
 \qquad
 m_t(\widehat{\Delta}_1 + \widehat{\Delta}_4 - \widehat{\Delta}_2 - \widehat{\Delta}_3) = 0 .
 \label{eq:powerCond2}
\end{align}
The structure of Eqs.~\eqref{eq:powerCond1}--\eqref{eq:powerCond2} is immediate: at least one of $m_s$ and $m_t$ must vanish. Thus every power solution belongs to one of three geometric types: an $s$-channel solution ($m_s \neq 0, m_t = 0$) requiring balanced adjacent effective sums on pairs $(1,2)$ and $(3,4)$; a $t$-channel solution ($m_t \neq 0, m_s = 0$) requiring balanced adjacent effective sums on pairs $(2,3)$ and $(4,1)$; or a channel-independent solution ($m_s = m_t = 0$) whose four effective dimensions sum to $3d$ by Eq.~\eqref{eq:powerCond1}. For fixed dual conformal covariance, one retains all monomials sharing the same dual weights~\eqref{eq:powerDualWeights}.

\subsection{Single-channel partial waves, extremal correlators, and asymmetric stars}
\label{sec:powerFamilies}

Four explicit families illustrate the physical content of the power sector and demonstrate that unequal opposite dimensions arise naturally once $HF = 0$.

\paragraph{Single-channel solutions and scalar shadow partial waves.}
Choosing $\eta_i = \Delta_i - d/2$ for all four legs (so $\widehat{\Delta}_i = d - \Delta_i$) and setting $m_t = 0$ yields an exact $s$-channel DCC solution whenever the adjacent physical dimension sums balance:
\begin{equation}
 \Phi_s = \mathcal{C}_s \left[\prod_{i=1}^{4} (p_i^2)^{\Delta_i - d/2}\right] (s^2)^{d/2 - D_s} ,
 \qquad
 D_s \equiv \Delta_1 + \Delta_2 = \Delta_3 + \Delta_4 .
 \label{eq:sChannelPower}
\end{equation}
Here $\Delta_1$, $\Delta_2$, and $\Delta_3$ may be chosen completely freely, fixing $\Delta_4 = D_s - \Delta_3$. For instance, in $d = 4$ the dimension assignment $(13/10, 13/5, 17/10, 11/5)$ has $D_s = 39/10$ and produces
\begin{equation}
 \Phi_s = \mathcal{C}_s\, (p_1^2)^{-7/10} (p_2^2)^{3/5} (p_3^2)^{-3/10} (p_4^2)^{1/5} (s^2)^{-19/10} .
 \label{eq:sChannelExample}
\end{equation}
Its opposite pairs have sums $3$ and $24/5$ with unequal entries in each pair, placing it well outside the opposite-Casimir locus~\eqref{eq:fourDimensionCases} of the Appell sector. A cyclic relabeling gives the analogous $t$-channel family, and shadowing any subset of legs flips the corresponding $\eta_i$ between $0$ and $\Delta_i - d/2$.

In ordinary position space, Eq.~\eqref{eq:sChannelPower} has a direct conformal interpretation. Each external momentum factor $(p_i^2)^{\Delta_i - d/2}$ Fourier-transforms into a power-law kernel of exponent $\Delta_i$, while the $s$-channel factor $(s^2)^{d/2 - D_s}$ carrying momentum $\pp_1 + \pp_2$ transforms into a bridge of exponent $d - D_s$ joining two integrated vertices $\xx_a$ and $\xx_b$:
\begin{equation}
 \Phi_s(\xx_i) \propto
 \int \frac{\dd^d \xx_a\, \dd^d \xx_b}
      {(x_{1a}^2)^{\Delta_1} (x_{2a}^2)^{\Delta_2}
       (x_{ab}^2)^{d - D_s}
       (x_{3b}^2)^{\Delta_3} (x_{4b}^2)^{\Delta_4}} .
 \label{eq:powerTwoVertex}
\end{equation}
Because the three powers meeting at $\xx_a$ sum to $d$ by Eq.~\eqref{eq:sChannelPower}, and likewise at $\xx_b$, the inversion Jacobians cancel at both vertices, providing the position-space origin of the adjacent-balance condition in Eq.~\eqref{eq:sChannelPower}.

\begin{figure}[tbp]
\centering
\begin{tikzpicture}[x=.92cm,y=.92cm,font=\small,
 propagator/.style={draw=dccink,thick},
 replaced/.style={draw=dccblue,thick},
 point/.style={circle,fill=dccink,inner sep=1.5pt}]
 \node[point,label=left:$\xx_1$] (x1) at (-2.5,1.05) {};
 \node[point,label=left:$\xx_2$] (x2) at (-2.5,-1.05) {};
 \node[point,label=right:$\xx_3$] (x3) at (2.3,1.05) {};
 \node[point,label=right:$\xx_4$] (x4) at (2.3,-1.05) {};
 \node[point,label=below:$\xx_a$] (u) at (-.9,0) {};
 \node[point,label=below:$\xx_b$] (v) at (.7,0) {};
 \draw[replaced] (x1) -- node[above right,inner sep=1pt] {$\Delta_1$} (u);
 \draw[replaced] (x2) -- node[below right,inner sep=1pt] {$\Delta_2$} (u);
 \draw[replaced] (u) -- node[above] {$d-D_s$} (v);
 \draw[propagator] (v) -- node[above left,inner sep=1pt] {$\Delta_3$} (x3);
 \draw[propagator] (v) -- node[below left,inner sep=1pt] {$\Delta_4$} (x4);
 \draw[->,thick] (2.9,0) -- (4.25,0);
 \node[inner sep=0pt] at (3.575,.59) {$\int\dd^d\xx_a$};
 \node[point,label=above left:$\xx_1$] (z1) at (5.6,1.05) {};
 \node[point,label=below left:$\xx_2$] (z2) at (5.6,-1.05) {};
 \node[point,label=right:$\xx_3$] (z3) at (9.85,1.05) {};
 \node[point,label=right:$\xx_4$] (z4) at (9.85,-1.05) {};
 \node[point,label=below:$\xx_b$] (w) at (8.1,0) {};
 \draw[replaced] (z1) -- node[above right,inner sep=1pt] {$b_1$} (w);
 \draw[replaced] (z2) -- node[below right,inner sep=1pt] {$b_2$} (w);
 \draw[replaced] (z1) -- node[anchor=west,xshift=5pt,inner sep=0pt] {$D_s-d/2$} (z2);
 \draw[propagator] (w) -- node[above left,inner sep=1pt] {$\Delta_3$} (z3);
 \draw[propagator] (w) -- node[below left,inner sep=1pt] {$\Delta_4$} (z4);
\end{tikzpicture}
\caption{Position-space star--triangle reduction of the single-channel power solution~\eqref{eq:powerTwoVertex} to the scalar shadow partial wave~\eqref{eq:powerStarIntegral}. Each edge is labeled by the exponent of the squared distance in the denominator.}
\label{fig:powerTree}
\end{figure}
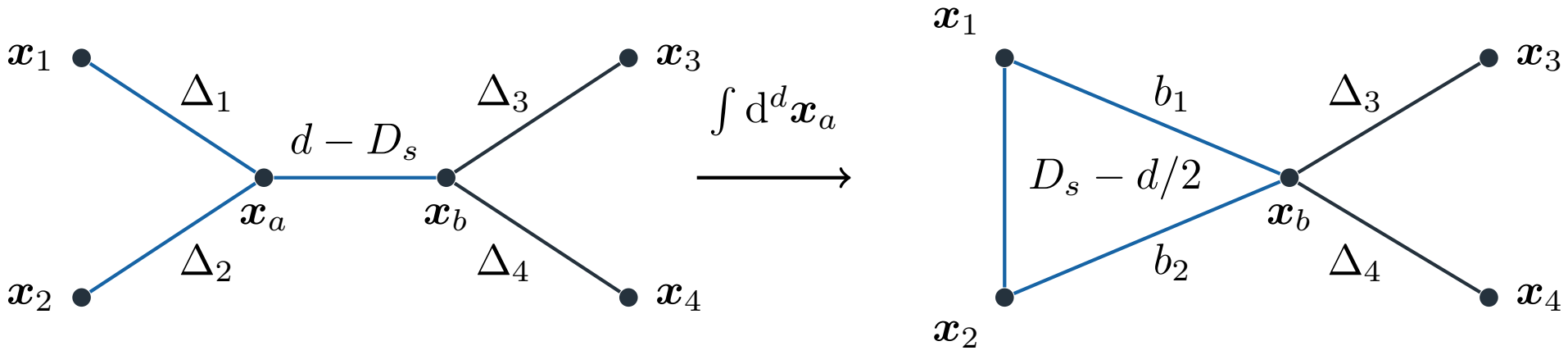

For distinct Euclidean points in the absolute convergence region $0 < \Delta_i < d/2$ and $d/2 < D_s < d$, integrating out $\xx_a$ via the star--triangle identity~\cite[Eqs.~(6) and~(29)]{LMM} collapses Eq.~\eqref{eq:powerTwoVertex} to a single four-leg star integral, as shown in Fig.~\ref{fig:powerTree}. Fixing the overall normalization to unity, we obtain
\begin{align}
 \mathcal{W}_s(\xx_i)
 &= (x_{12}^2)^{d/2 - D_s}
    \int_{\mathbb{R}^d}
    \frac{\dd^d \xx_b}
         {(x_{1b}^2)^{b_1} (x_{2b}^2)^{b_2} (x_{3b}^2)^{\Delta_3} (x_{4b}^2)^{\Delta_4}} , \notag\\
 b_1 &= \frac{d}{2} - \Delta_2 , \qquad
 b_2 = \frac{d}{2} - \Delta_1 .
 \label{eq:powerStarIntegral}
\end{align}
The integrand of Eq.~\eqref{eq:powerStarIntegral} is precisely the product of two scalar three-point structures $\mathcal{T}_{12,\mathcal{X}}(\xx_b)$ and $\mathcal{T}_{34,\widetilde{\mathcal{X}}}(\xx_b)$ of dimensions $d - D_s$ and $D_s$ glued at $\xx_b$, i.e.\ the Euclidean scalar shadow partial wave~\cite{SimmonsDuffinShadow}. Consequently, the $12$-channel Casimir acts on $\mathcal{W}_s$ with eigenvalue $D_s(D_s - d)$, and its conformal block expansion contains strictly two scalar conformal blocks, $g_{D_s,0}$ and its shadow $g_{d-D_s,0}$ (in the normalization where $g_{\delta,0} \sim u_x^{\delta/2}$ as $u_x \to 0, v_x \to 1$; see Sec.~\ref{sec:blocksAndMellin}). Defining the star--triangle factor
\begin{equation}
 \mathcal{S}(a, b, c)
 = \pi^{d/2}\,\frac{\Gamma(d/2 - a)\,\Gamma(d/2 - b)\,\Gamma(d/2 - c)}{\Gamma(a)\,\Gamma(b)\,\Gamma(c)} ,
 \label{eq:starTriangleFactor}
\end{equation}
merging $\xx_1 \to \xx_2$ in the region $D_s > d/2$ and $\xx_3 \to \xx_4$ in the complementary region $0 < D_s < d/2$ fixes both coefficients by analytic continuation:
\begin{equation}
 \frac{\mathcal{W}_s(\xx_i)}{\mathcal{P}_x(\xx_i)}
 = \mathcal{S}(b_1, b_2, D_s)\, g_{D_s, 0}
 + \mathcal{S}(d - D_s, \Delta_3, \Delta_4)\, g_{d - D_s, 0} .
 \label{eq:powerBlockDecomp}
\end{equation}

\paragraph{Channel-independent extremal and conformal-star families.}
Setting $m_s = m_t = 0$ in Eq.~\eqref{eq:powerCond1} fixes the total effective dimension to $3d$, admitting $16$ shadow branches according to how many $\eta_i$ are nonzero. Choosing three legs with $\eta_i = \Delta_i - d/2$ ($i=1,2,3$) and $\eta_4 = 0$ produces the extremal correlator family,
\begin{equation}
 \Phi_{\mathrm{ext}} = \mathcal{C}_{\mathrm{ext}} \prod_{i=1}^{3} (p_i^2)^{\Delta_i - d/2} ,
 \qquad
 \Delta_4 = \Delta_1 + \Delta_2 + \Delta_3 ,
 \label{eq:extremalFamily}
\end{equation}
whose inverse Fourier transform in ordinary position space is the elementary three-factor product
\begin{equation}
 \Phi_{\mathrm{ext}}(\xx_i) \propto \prod_{i=1}^{3} (x_{i4}^2)^{-\Delta_i} ,
 \label{eq:extremalPos}
\end{equation}
whose holographic origin as an AdS contact residue is discussed in Appendix~\ref{app:ads}. Choosing instead all four exponents nonzero ($\eta_i = \Delta_i - d/2$ for every leg) yields the general asymmetric conformal four-point star,
\begin{equation}
 \Phi_{\mathrm{star}} = \mathcal{C}_{\mathrm{star}} \prod_{i=1}^{4} (p_i^2)^{\Delta_i - d/2} ,
 \qquad
 \Delta_1 + \Delta_2 + \Delta_3 + \Delta_4 = d .
 \label{eq:asymmetricStar}
\end{equation}
In ordinary position space, this transforms into the single-vertex conformal star integral
\begin{equation}
 \Phi_{\mathrm{star}}(\xx_i) \propto \int_{\mathbb{R}^d} \frac{\dd^d\xx_0}{\prod_{i=1}^{4} (x_{i0}^2)^{\Delta_i}} ,
 \qquad
 w_i = d - \Delta_{i-1} - \Delta_i ,
 \label{eq:asymmetricStarPos}
\end{equation}
with three independently variable dimensions. Note that Eq.~\eqref{eq:asymmetricStar} is manifestly symmetric under simultaneous permutation of $(\pp_i, \Delta_i)$, and reduces at $\Delta_i = d/4$ to the identical-scalar star that reappears in Sec.~\ref{sec:fixedBose}.

\paragraph{Multi-term power solutions at fixed dual weights.}
In general, different power monomials carry different dual weights~\eqref{eq:powerDualWeights}, so at fixed dual covariance only a single monomial survives. Two distinct mechanisms allow linear combinations of power monomials to share all four dual weights simultaneously:
\begin{enumerate}
 \item \emph{Same-channel combinations at $|\nu| = d/2$:} Within a single channel, two distinct monomials share identical dual weights precisely when the diagonal imbalance satisfies $|\nu| = d/2$. For four identical scaling dimensions $\Delta_i = \Delta$ (with $\Delta$ generic, and similarly for its leg-shadowed branches $\Delta_i \in \{\Delta, d - \Delta\}$), taking $\lambda_1 = \lambda_2 = 0$, $n_s = \Delta - d/2$, and $n_t = \Delta - d$ ($\nu = d/2$) makes both $F_1 = x^{\Delta - d/2}$ and $F_2 = y^{\Delta - d/2}$ satisfy $\Theta F = n_s F$ (hence $HF = 0$) and all four radial equations~\eqref{eq:decoupledEuler}, producing the two-parameter $t$-channel DCC solution
 \begin{equation}
  \Phi = (t^2)^{-d/2}\left[
         c_1 (p_1^2 p_3^2)^{\Delta - d/2}
       + c_2 (p_2^2 p_4^2)^{\Delta - d/2}
       \right]
  \label{eq:twoTermPower}
 \end{equation}
 (together with its $s$-channel $\nu = -d/2$ partner replacing $t^2 \to s^2$), whose uniform staggered dual weights are
 \begin{equation}
  (w_1, w_2, w_3, w_4)
  = \left(\frac{d}{2} - \Delta,\ d - \Delta,\ \frac{d}{2} - \Delta,\ d - \Delta\right) .
  \label{eq:twoTermWeights}
 \end{equation}

 \item \emph{Cross-channel combinations at endpoint dimensions $\Delta_{\mathrm{opp}} \in \{0, d\}^2$:} By Eq.~\eqref{eq:powerDualWeights}, an $s$-channel monomial ($m_s \neq 0, m_t = 0$) and a $t$-channel monomial ($m_s' = 0, m_t' \neq 0$) share all four dual weights $w_i = w_i'$ if and only if
 \begin{equation}
  m_t' = -m_s , \qquad
  \eta_1' - \eta_1 = \eta_3' - \eta_3 = m_s , \qquad
  \eta_2' - \eta_2 = \eta_4' - \eta_4 = -m_s .
  \label{eq:crossWeightMatch}
 \end{equation}
 Because each binary difference $\eta_i' - \eta_i$ belongs to $\{0, \pm(\Delta_i - d/2)\}$, Eq.~\eqref{eq:crossWeightMatch} has no nonzero solution for generic external dimensions $\Delta_i \notin \{0, d\}$ (where $|\Delta_i - d/2| = |m_s|$ for all four legs together with channel balance forces one opposite pair into $\{0, d\}$). Whenever one opposite pair lies in $\{0, d\}^2$, such as $\Delta_2, \Delta_4 \in \{0, d\}$ with $\Delta_1 = \Delta_3 = \Delta_x \neq d/2$ (note that $\Delta_2 = \Delta_4 = d$ with $\Delta_x > (d - 2)/2$ is strictly unitary), Eq.~\eqref{eq:crossWeightMatch} is satisfied at continuous $\nu = \Delta_x - d/2$, yielding the cross-channel two-parameter DCC solution
 \begin{equation}
  \Phi_{\mathrm{cross}}
  = (p_2^2)^{\eta_2} (p_4^2)^{\eta_4}
    \left[
      c_1 (s^2)^{\Delta_x - d/2}
    + c_2 (p_1^2 p_3^2)^{\Delta_x - d/2} (t^2)^{d/2 - \Delta_x}
    \right] ,
  \label{eq:crossTermPower}
 \end{equation}
 with $\eta_j = 0$ for $\Delta_j = d$ and $\eta_j = -d/2$ for $\Delta_j = 0$, carrying dual weights
 \begin{equation}
  w_{\mathrm{cross}}
  = \left(\frac{d}{2} - \Delta_x - \eta_4,\ -\eta_2,\ \frac{d}{2} - \Delta_x - \eta_2,\ -\eta_4\right) ,
  \label{eq:crossTermWeights}
 \end{equation}
 together with its leg-$1$ shadow, $(1,3)\leftrightarrow(2,4)$, and $s\leftrightarrow t$ partners (which merge with Eq.~\eqref{eq:twoTermPower} into a three-term fixed-weight family when all four $\Delta_i \in \{0, d\}$ at $|\nu| = d/2$). From the Appell standpoint of Sec.~\ref{sec:appell}, Eq.~\eqref{eq:crossTermPower} arises because $\beta_0 = 0$ and $\alpha_0 + \beta_x = 0$ at $\nu = \Delta_x - d/2$, causing two of the four $F_4$ branches to terminate at degree zero and drop into $\ker H$.
\end{enumerate}

\subsection{Complete classification of radial logarithmic solutions}
\label{sec:radialLogs}

Logarithmic solutions in the $HF = 0$ sector arise exclusively when one or both pairs of radial Euler equations~\eqref{eq:decoupledEuler} acquire a repeated root, so that $\theta_x$ or $\theta_y$ acts on $\log x$ or $\log y$ by ordinary differentiation. Because a logarithm in $x$ can survive only if both the $1$-leg and $3$-leg $x$-Euler polynomials share a double root, we consider the two possible cases in turn.

\paragraph{Single-variable logarithms.}
Suppose $F(x,y) = y^b \log x$ (up to adding a pure power $y^b$). Requiring both $x$-equations in Eq.~\eqref{eq:decoupledEuler} to possess a double root at $a = 0$ forces
\begin{equation}
 \Delta_1 = \Delta_3 = \frac{d}{2} , \qquad \lambda_1 = 0 .
 \label{eq:logxDims13}
\end{equation}
On $y^b \log x$, the combined Euler operator acts as $\Theta = b + \partial_{\log x}$. For $H = (\Theta - n_s)(\Theta - n_t)$ to annihilate $y^b \log x$, which requires eliminating both the $\log x$ term and the constant term produced by $\partial_{\log x}$, both factors of $H$ must vanish at $b$:
\begin{equation}
 n_s = n_t = b .
 \label{eq:logxNsNt}
\end{equation}
Because the first-order channel action remains nonvanishing,
\begin{equation}
 (n_s - \Theta)(y^b \log x) = -y^b \neq 0 ,
 \label{eq:logxChannelCheck}
\end{equation}
the channel equations in Eq.~\eqref{eq:jointSystem} force $\ell_s = \ell_t = 0$. Substituting $\lambda_1 = 0$ and $\Delta_1 = \Delta_3 = d/2$ into Eqs.~\eqref{eq:lsDef}--\eqref{eq:ltDef} gives $\lambda_2 = (\Delta_2 - \Delta_4)/2$, after which the dilatation identity~\eqref{eq:dilatationDictionary} determines
\begin{equation}
 2b = n_s + n_t = \Delta_4 - d \qquad \Longrightarrow \qquad b = \frac{\Delta_4 - d}{2} .
 \label{eq:logxB}
\end{equation}
Comparing Eq.~\eqref{eq:logxB} with the two roots $b \in \{0, \Delta_4 - d/2\}$ of the fourth radial equation in Eq.~\eqref{eq:decoupledEuler} leaves precisely two values, $\Delta_4 = d$ (giving $b = 0$) or $\Delta_4 = 0$ (giving $b = -d/2$), while the second radial equation allows $\Delta_2 = \Delta_4$ or $\Delta_2 = d - \Delta_4$. For example, at $(d/2, d, d/2, d)$ one obtains $\Phi = \log x$, while shadowing leg $2$ to $(d/2, 0, d/2, d)$ gives $\Phi = (p_2^2)^{-d/2}\log x$, and taking $(d/2, 0, d/2, 0)$ gives $\Phi = (p_2^2 p_4^2)^{-d/2}\log x$. Exchanging legs $(1,3) \leftrightarrow (2,4)$ yields the corresponding $x^a \log y$ solutions.

\paragraph{Two-variable logarithms.}
Suppose next that both pairs of radial equations have repeated roots simultaneously. Then all four physical dimensions equal $d/2$, $\lambda_1 = \lambda_2 = 0$, and Eq.~\eqref{eq:dilatationDictionary} gives
\begin{equation}
 \Delta_1 = \Delta_2 = \Delta_3 = \Delta_4 = \frac{d}{2} , \qquad
 n_s + n_t = -\frac{d}{2} .
 \label{eq:logxyParams}
\end{equation}
The simultaneous radial kernel of Eq.~\eqref{eq:decoupledEuler} is four-dimensional, spanned by $1$, $\log x$, $\log y$, and $\log x \log y$. Because $\Theta$ lowers the polynomial degree in the two logarithms, it is nilpotent on this four-dimensional space (with $\Theta^3 = 0$). Since $n_s + n_t = -d/2 \neq 0$, at most one of $n_s$ and $n_t$ can vanish. If neither vanished, $H = (\Theta - n_s)(\Theta - n_t)$ would be invertible on the radial kernel and admit no nonzero solution. Therefore one channel exponent must vanish and the other must equal $-d/2$, reducing $HF = 0$ to $\Theta F = 0$. The kernel of $\Theta$ is spanned by $1$ and $\log(x/y)$, giving the single-channel logarithmic solutions with channel-independent logarithm argument
\begin{equation}
 \Phi = (t^2)^{-d/2}\left[c_1 + c_2 \log\!\left(\frac{p_1^2 p_3^2}{p_2^2 p_4^2}\right)\right]
 \label{eq:logRatioSol}
\end{equation}
and the $s$-channel counterpart with $t^2 \to s^2$. Physically, both logarithmic families emerge continuously as regularized $\epsilon \to 0$ collisions of our two multi-term fixed-weight power families~\eqref{eq:twoTermPower} and~\eqref{eq:crossTermPower}: setting $\Delta_x = d/2 + \epsilon$ with $c_2 = -c_1 = c/\epsilon$ in Eq.~\eqref{eq:crossTermPower} produces the single-variable logarithm, whereas setting $\Delta = d/2 + \epsilon$ with $c_2 = -c_1 = -c/\epsilon$ in Eq.~\eqref{eq:twoTermPower} produces Eq.~\eqref{eq:logRatioSol}:
\begin{align}
 \lim_{\epsilon \to 0} \frac{(p_1^2 p_3^2)^\epsilon (t^2)^{-\epsilon} - (s^2)^\epsilon}{\epsilon}
 &= \log\!\left(\frac{p_1^2 p_3^2}{s^2 t^2}\right) = \log x , \notag\\
 \lim_{\epsilon \to 0} (t^2)^{-d/2}\,\frac{(p_1^2 p_3^2)^\epsilon - (p_2^2 p_4^2)^\epsilon}{\epsilon}
 &= (t^2)^{-d/2} \log\!\left(\frac{p_1^2 p_3^2}{p_2^2 p_4^2}\right) .
 \label{eq:logCollisionLimits}
\end{align}
Because a logarithm can survive in either variable only at a repeated root of both radial equations in that variable, these cases exhaust all radial logarithmic solutions of the joint Ward system; their explicit momentum-space forms and dual weight vectors are summarized alongside the power families in Appendix~\ref{app:summary}.

\section{Global Euclidean Continuation: Triple-\texorpdfstring{$K$}{K} Integral and Collinear Regularity}
\label{sec:tripleK}

Returning to the coupled hypergeometric sector ($HF \not\equiv 0$) of Sec.~\ref{sec:appell}, we noted from Ptolemy's inequality~\eqref{eq:ptolemy} that the four Appell $F_4$ power series~\eqref{eq:generalAppellSol} do not converge in the generic Euclidean four-point region. We now construct the explicit Euclidean integral representation that continues the Appell system across the entire positive Euclidean domain, generalizing the triple-$K$ construction of Ref.~\cite{CM} to arbitrary $\nu$ and shadow assignments, and then prove why collinear regularity uniquely fixes all relative Appell coefficients up to an overall normalization.

\subsection{Auxiliary three-point reduction and the generalized triple-\texorpdfstring{$K$}{K} integral}
\label{sec:tripleKRep}

The Appell system~\eqref{eq:appellSystem} is isomorphic to the momentum-space conformal Ward identities of a scalar \emph{three}-point function~\cite{BMSthree,CM}. Define the three auxiliary positive momentum arguments
\begin{equation}
 q_1 = p_1 p_3 , \qquad q_2 = p_2 p_4 , \qquad q_3 = s t ,
 \label{eq:auxMomenta}
\end{equation}
so that the dual cross ratios take the exact three-point ratio form
\begin{equation}
 x = \frac{q_1^2}{q_3^2} , \qquad y = \frac{q_2^2}{q_3^2} .
 \label{eq:xyAs3pt}
\end{equation}
To incorporate the general dual prefactor~\eqref{eq:generalDCA} with unequal channel powers $\nu = n_s - n_t$, define the three Bessel indices
\begin{equation}
 \beta_1 = \Delta_3 - \frac{d}{2} , \qquad
 \beta_2 = \Delta_4 - \frac{d}{2} , \qquad
 \beta_3 = \beta_0 - \alpha_0 = \nu ,
 \label{eq:besselIndices}
\end{equation}
and associate with them three auxiliary three-point scaling dimensions $\widetilde{\Delta}_i = d/2 + \beta_i$. Consider the auxiliary function
\begin{equation}
 \Psi(q_1, q_2, q_3) = q_3^{-2\alpha_0} F\!\left(\frac{q_1^2}{q_3^2}, \frac{q_2^2}{q_3^2}\right) .
 \label{eq:auxPsi}
\end{equation}
Let $E_i = q_i \partial_{q_i}$ denote the three radial Euler operators in $q_i$. Conjugation by $q_3^{-2\alpha_0}$ yields the correspondences
\begin{equation}
 q_3^{2\alpha_0} E_1 \Psi = 2\theta_x F , \qquad
 q_3^{2\alpha_0} E_2 \Psi = 2\theta_y F , \qquad
 q_3^{2\alpha_0} E_3 \Psi = -2(\Theta + \alpha_0) F .
 \label{eq:auxEulerMap}
\end{equation}
From Eqs.~\eqref{eq:nsPlusNt} and~\eqref{eq:besselIndices}, the total auxiliary homogeneity degree is
\begin{equation}
 -2\alpha_0 = \widetilde{\Delta}_1 + \widetilde{\Delta}_2 + \widetilde{\Delta}_3 - 2d ,
 \label{eq:auxHom}
\end{equation}
which is precisely the scalar three-point dilatation identity. Moreover, introducing the three-point radial operators
\begin{equation}
 \widetilde{\Krad}_i \equiv \frac{1}{q_i^2}\, E_i\bigl(E_i + d - 2\widetilde{\Delta}_i\bigr) , \qquad i = 1, 2, 3 ,
 \label{eq:auxRadialOp}
\end{equation}
equating $\widetilde{\Krad}_1 \Psi = \widetilde{\Krad}_3 \Psi$ and $\widetilde{\Krad}_2 \Psi = \widetilde{\Krad}_3 \Psi$ reproduces the two Appell equations~\eqref{eq:appellSystem} identically, since
\begin{equation}
 E_3(E_3 + d - 2\widetilde{\Delta}_3) \Psi
 = 4 q_3^{-2\alpha_0} (\Theta + \alpha_0)(\Theta + \alpha_0 + \nu) F
 = 4 q_3^{-2\alpha_0} (\Theta + \alpha_0)(\Theta + \beta_0) F .
 \label{eq:auxSpecialMap}
\end{equation}

The standard triple-$K$ integral representation of the scalar three-point function~\cite{BMSthree,CM} therefore supplies an exact Euclidean representative for every member of our extended hypergeometric family. Writing
\begin{equation}
 I_{\alpha\{\beta_1, \beta_2, \beta_3\}}(q_1, q_2, q_3)
 = \int_0^\infty \dd z\, z^\alpha \prod_{i=1}^{3} q_i^{\beta_i} K_{\beta_i}(q_i z) ,
 \label{eq:tripleKDef}
\end{equation}
and restoring the momentum prefactor in the form
\begin{equation}
 P = (p_1^2)^{\lambda_1}(p_2^2)^{\lambda_2}(s^2)^{-\alpha_0}(t^2)^{-\beta_0}
   = (p_1^2)^{\lambda_1}(p_2^2)^{\lambda_2}(t^2)^{-\nu} q_3^{-2\alpha_0} ,
 \label{eq:prefactorTripleK}
\end{equation}
we obtain
\begin{equation}
 \Phi_{3K} = \mathcal{C}\, (p_1^2)^{\lambda_1} (p_2^2)^{\lambda_2} (t^2)^{-\nu}\,
             I_{d/2 - 1\{\beta_1, \beta_2, \nu\}}(p_1 p_3, p_2 p_4, st) .
 \label{eq:Phi3K}
\end{equation}
Here the third Bessel factor $K_\nu(st\,z)$ carries order $\nu = n_s - n_t$, while the first two orders follow from $\Delta_3$ and $\Delta_4$.

To connect Eq.~\eqref{eq:Phi3K} with the local Appell basis~\eqref{eq:generalAppellSol}, treat $(q_1,q_2,q_3)$ temporarily as independent positive arguments in the auxiliary domain $q_1 + q_2 < q_3$ (where $\sqrt{x} + \sqrt{y} < 1$). Expanding $q_1^{\beta_1}K_{\beta_1}(q_1 z)$ and $q_2^{\beta_2}K_{\beta_2}(q_2 z)$ at small argument generates the two powers $q_i^0$ and $q_i^{2\beta_i}$ on each leg, matching the four branch powers $x^a y^b$ of Eq.~\eqref{eq:abRoots}, and integrating term by term against $z^{d/2-1} q_3^\nu K_\nu(q_3 z)$ determines, for non-integer indices $\beta_1, \beta_2 \notin \mathbb{Z}$, the relative Appell coefficients in Eq.~\eqref{eq:generalAppellSol} up to the single normalization constant $\mathcal{C}$:
\begin{equation}
 c_{3K}(a, b)
 = \mathcal{C}\, 2^{d/2 - 4}\,
   \Gamma(\beta_1 - 2a)\, \Gamma(\beta_2 - 2b)\,
   \Gamma(\alpha_0 + a + b)\, \Gamma(\beta_0 + a + b) .
 \label{eq:c3K}
\end{equation}
The integral~\eqref{eq:tripleKDef} then provides the analytic continuation of this specific combination directly into the real Euclidean four-point domain~\eqref{eq:ptolemy}. Convergence at $z \to 0$ is ensured whenever
\begin{equation}
 \operatorname{Re}\!\left(\frac{d}{2}\right)
 > |\operatorname{Re}\beta_1| + |\operatorname{Re}\beta_2| + |\operatorname{Re}\nu| ,
 \label{eq:tripleKConv}
\end{equation}
while for $z \to \infty$ the exponential decay of all three modified Bessel functions guarantees absolute convergence uniformly in a complex neighborhood of every positive triple $(q_1, q_2, q_3)$. In particular, $\Phi_{3K}$ remains completely regular across the Euclidean collinear locus $(1 - x - y)^2 - 4xy = 0$ provided all three arguments stay strictly positive. Outside the convergence polytope~\eqref{eq:tripleKConv}, the Mellin--Barnes representation~\eqref{eq:mbIntegral} and the Appell expansion~\eqref{eq:c3K} continue $\Phi_{3K}$ meromorphically in the dimensions across $\mathbb{C}^4$, away from the UV pole-pinching loci where $\alpha_0 + a + b$ or $\beta_0 + a + b$ hits a nonpositive integer (at which renormalizing the $z \to 0$ divergence requires momentum-space counterterms and induces inhomogeneous anomalous conformal Ward identities~\cite{BMSthree,BMS,CMreview}).

\paragraph{Recovery of the equal-weight solution.}
Setting $\lambda_1 = \lambda_2 = 0$ and $\nu = 0$ (all four dual weights equal) for pairwise-equal dimensions $\Delta_1 = \Delta_3 = \Delta_x$ and $\Delta_2 = \Delta_4 = \Delta_y$ gives
\begin{equation}
 \beta_1 = \beta_x = \Delta_x - \frac{d}{2} , \qquad
 \beta_2 = \beta_y = \Delta_y - \frac{d}{2} , \qquad
 \alpha_0 = \beta_0 = A \equiv \frac{3d}{4} - \frac{\Delta_x + \Delta_y}{2} .
 \label{eq:eqWeightParams}
\end{equation}
Equations~\eqref{eq:Phi3K} and~\eqref{eq:c3K} then reduce immediately to the ordered solution of Ref.~\cite[Eqs.~(5.29)--(5.30), (5.46), (5.48)]{CM}:
\begin{align}
 \Phi_{\mathrm{eq}}
 &= \mathcal{C}_{\mathrm{eq}}\, \mathcal{I}_{\mathrm{eq}}(p_1 p_3, p_2 p_4, st) , \notag\\
 \mathcal{I}_{\mathrm{eq}}(q_1, q_2, q_3)
 &= q_1^{\beta_x} q_2^{\beta_y}
    \int_0^\infty \dd z\, z^{d/2 - 1}
    K_{\beta_x}(q_1 z)\, K_{\beta_y}(q_2 z)\, K_0(q_3 z) .
 \label{eq:eqWeightSol}
\end{align}
In the Appell expansion, $\alpha_0 = \beta_0 = A$ restores the squared factor $(A+a+b)_{m+n}^2$ and $\Gamma(A+a+b)^2$. For identical external scalars, Ref.~\cite[Eq.~(5.52)]{CM} also formed the permutation-symmetric sum over the three cyclic orderings of the dual quadrilateral,
\begin{equation}
 \mathcal{I}_{\mathrm{eq}}(p_1 p_3, p_2 p_4, st)
 + \mathcal{I}_{\mathrm{eq}}(p_2 p_3, p_1 p_4, s u_{\mathrm{M}})
 + \mathcal{I}_{\mathrm{eq}}(p_1 p_2, p_3 p_4, t u_{\mathrm{M}}) ,
 \label{eq:permSum}
\end{equation}
where $u_{\mathrm{M}}^2 = (\pp_1 + \pp_3)^2$ is the third channel invariant. We return to the position-space identity and OPE structure of both Eqs.~\eqref{eq:eqWeightSol} and~\eqref{eq:permSum} in Secs.~\ref{sec:positionSpace} and~\ref{sec:crossing}.

Across all four opposite-Casimir dimension branches of Eq.~\eqref{eq:fourDimensionCases} (the pairwise-equal family, the two single-shadow families, and the fully shadow-paired conformal box), Eq.~\eqref{eq:Phi3K} shares the exact same core Bessel integral in $(p_1 p_3, p_2 p_4, st)$, with the channel factors combining symmetrically into $(t^2)^{-\nu}(st)^\nu = (s/t)^\nu$ so that interchanging $s \leftrightarrow t$ simply reverses $\nu \mapsto -\nu$. Moreover, expanding the same integral in the inverted cross ratios~\eqref{eq:altPivotVars} of the $(p_1^2 p_3^2)$ or $(p_2^2 p_4^2)$ pivots produces four nondegenerate Appell $F_4$ branches with leading denominator $1 \mp \nu$ for every non-integer $\nu \neq 0$, resolving the $\Gamma(\pm\nu) \to \infty$ branch collision encountered at $\nu = 0$ in Sec.~6 of Ref.~\cite{CM}. The explicit momentum-space expressions for all four opposite-Casimir families and their four-branch Appell $F_4$ expansions in each pivot are collected in Appendix~\ref{app:summary}.

Before proving Euclidean uniqueness, it is instructive to record how the Lauricella $F_C^{(3)}$ and quadruple-$K$ ($4K$) integral solutions introduced in Sec.~8 of Ref.~\cite{CM} relate to this classification. If one drops the dual $\yy_i$-coordinate Ward identities~\eqref{eq:dualCWIs} and instead searches for exact channel-independent solutions $\Phi = \phi(p_1,p_2,p_3,p_4)$ obeying $\partial_s \Phi = \partial_t \Phi = 0$, the ordinary CWIs~\eqref{eq:C1explicit}--\eqref{eq:C3explicit} reduce identically to the decoupled radial system
\begin{equation}
 \Krad_{14}\phi = \Krad_{24}\phi = \Krad_{34}\phi = 0 ,
 \qquad \Krad_{ij} \equiv \Krad_i - \Krad_j ,
 \label{eq:4Ksystem}
\end{equation}
whose symmetric Euclidean solution is the $4K$ (eight-branch Lauricella $F_C^{(3)}$) integral of Ref.~\cite[Eqs.~(8.53) and~(8.57)]{CM},
\begin{align}
 \phi(p_1, p_2, p_3, p_4)
 &= \mathcal{C}_{4K}\, I_{d-1\{\Delta_1 - d/2,\, \Delta_2 - d/2,\, \Delta_3 - d/2,\, \Delta_4 - d/2\}}(p_1, p_2, p_3, p_4) \notag\\
 &= \mathcal{C}_{4K} \int_0^\infty \dd z\, z^{d-1}
    \prod_{i=1}^{4} p_i^{\Delta_i - d/2}\, K_{\Delta_i - d/2}(p_i z) ,
 \label{eq:4Ksolution}
\end{align}
converging at $z \to 0$ inside the strip
\begin{equation}
 \operatorname{Re} d > \sum_{i=1}^{4} \left|\operatorname{Re}\!\left(\Delta_i - \frac{d}{2}\right)\right|
 \label{eq:4Kconv}
\end{equation}
and corresponding to the quartic AdS contact integral of Appendix~\ref{app:ads}. Requiring dual conformal covariance in $\yy_i$ in addition to $\partial_s \Phi = \partial_t \Phi = 0$ picks out precisely the channel-free power solutions of Sec.~\ref{sec:powerFamilies}, such as the asymmetric four-point conformal star~\eqref{eq:asymmetricStar}, the extremal correlator~\eqref{eq:extremalFamily}, and their remaining scalar shadow branches.

\subsection{Uniqueness from Euclidean folded-face regularity}
\label{sec:foldedFaces}

At fixed dual weights, the Appell system~\eqref{eq:appellSystem} has a four-dimensional local solution space. It is therefore essential to ask what physical boundary condition selects the particular linear combination~\eqref{eq:c3K} out of all four solutions. Following the momentum-space three-point regularity criterion of Ref.~\cite{BMSthree} and the conformal box bootstrap of Ref.~\cite{LMM}, the answer is analyticity across the three positive \emph{folded faces}
\begin{equation}
 q_1 = q_2 + q_3 , \qquad q_2 = q_1 + q_3 , \qquad q_3 = q_1 + q_2
 \qquad (q_1, q_2, q_3 > 0) .
 \label{eq:foldedFaces}
\end{equation}
Geometrically, after performing a dual inversion centered at $\yy_4$, the three auxiliary magnitudes $(q_1, q_2, q_3)$ become proportional (up to the common factor $|y_{14}||y_{24}||y_{34}|$) to the three side lengths of the Euclidean triangle formed by the inverted images of $\yy_1, \yy_2, \yy_3$. Notice that the three folded faces~\eqref{eq:foldedFaces} are the three positive components of the Appell discriminant locus $(1 - x - y)^2 - 4xy = 0$, and are physically attained inside real Euclidean four-point momentum space whenever the four dual vertices lie on a common circle (for instance, $q_3 = q_1 + q_2$ is the convex concyclic Ptolemy-equality locus of Eq.~\eqref{eq:ptolemy}, while $q_1 = q_2 + q_3$ and $q_2 = q_1 + q_3$ arise for self-intersecting concyclic orderings). Regularity across Eq.~\eqref{eq:foldedFaces} is therefore a genuine Euclidean physical requirement rather than merely an auxiliary continuation condition.

Assume real indices satisfying the convergence bound $d/2 > |\beta_1| + |\beta_2| + |\nu|$. We construct an explicit basis of four linearly independent local solutions of the auxiliary three-point system in the open triangle $q_i < q_j + q_k$.

First, take three comparison integrals obtained from $I_{d/2-1\{\beta_1,\beta_2,\nu\}}$ by replacing $K_{\beta_i}(q_i z)$ with the modified Bessel function of the first kind, $I_{\beta_i}(q_i z)$, on leg $i \in \{1,2,3\}$ while keeping $K$ on the remaining two legs. Because $I_\beta$ and $K_\beta$ obey the same modified Bessel equation, the auxiliary radial operators of Sec.~\ref{sec:tripleKRep} still act as multiplication by $z^2$ on every factor, so all three comparison integrals solve the exact same Appell system with the same homogeneity. At large $z$, the standard modified Bessel asymptotics
\begin{equation}
 I_\beta(w) \sim \frac{e^w}{\sqrt{2\pi w}} , \qquad
 K_\beta(w) \sim \sqrt{\frac{\pi}{2w}}\, e^{-w} \qquad (w \to \infty)
 \label{eq:besselLargeW}
\end{equation}
give an integrand proportional to
\begin{equation}
 z^{d/2 - 5/2}\, e^{-\epsilon_i z} , \qquad
 \epsilon_i = q_j + q_k - q_i > 0 ,
 \label{eq:foldedAsymptotic}
\end{equation}
where $\{i,j,k\} = \{1,2,3\}$. Each comparison integral therefore converges throughout the open triangle $\epsilon_1, \epsilon_2, \epsilon_3 > 0$. As the $i$-th folded face $\epsilon_i \to 0^+$ is approached, however, the large-$z$ tail of the $i$-th integral produces a folded-face singularity scaling as
\begin{equation}
 \epsilon_i^{\,3/2 - d/2} \quad (d \neq 3) ,
 \qquad \text{or} \qquad
 -\log \epsilon_i \quad (d = 3) .
 \label{eq:foldedSingularity}
\end{equation}
For every integer dimension $d \ge 3$, Eq.~\eqref{eq:foldedSingularity} diverges at $\epsilon_i = 0$ (and for continuous $2 < d < 3$ it develops a non-analytic fractional branch point failing $C^1$ smoothness across the folded face). At the same face $\epsilon_i = 0$, the other two comparison integrals retain strictly positive exponents $\epsilon_j = 2 q_k > 0$ and $\epsilon_k = 2 q_j > 0$, so they remain analytic there. Consequently, the three forbidden folded-face singularities lie along three linearly independent directions in the four-dimensional solution space.

To construct the fourth independent solution, regular across all three folded faces, introduce the two-variable Mellin--Barnes integral
\begin{equation}
 F_{\mathrm{MB}}(x, y)
 = \int \frac{\dd r_1\, \dd r_2}{(2\pi\mathrm{i})^2}\,
   x^{r_1} y^{r_2}\, \mathcal{K}(r_1, r_2) ,
 \label{eq:mbIntegral}
\end{equation}
with Gamma kernel
\begin{equation}
 \mathcal{K}(r_1, r_2)
 = \Gamma(-r_1)\,\Gamma(\beta_1 - r_1)\,
   \Gamma(-r_2)\,\Gamma(\beta_2 - r_2)\,
   \Gamma(\alpha_0 + r_1 + r_2)\,\Gamma(\beta_0 + r_1 + r_2) .
 \label{eq:mbKernel}
\end{equation}
Vertical integration contours separating the right-moving poles in $r_1$ and $r_2$ from the left-moving poles of the final two Gamma factors in Eq.~\eqref{eq:mbKernel} exist precisely when the convergence bound~\eqref{eq:tripleKConv} holds. The functional equation $w\Gamma(w) = \Gamma(w+1)$ implies immediately that
\begin{equation}
 r_1(r_1 - \beta_1)\,\mathcal{K}(r_1, r_2)
 = (\alpha_0 + r_1 + r_2 - 1)(\beta_0 + r_1 + r_2 - 1)\,\mathcal{K}(r_1 - 1, r_2) ,
 \label{eq:mbRecurrence}
\end{equation}
together with the symmetric identity in $r_2$. For non-integer indices $\beta_1, \beta_2 \notin \mathbb{Z}$, closing both contours to the right in the Appell convergence region $\sqrt{x} + \sqrt{y} < 1$ sums the simple-pole residues at $r_1 = a + m$ and $r_2 = b + n$ ($m,n \ge 0$), reproducing the two Appell recurrences~\eqref{eq:F4recurrence} identically, with leading residue coefficients at $(r_1,r_2) = (a,b)$ matching the exact Gamma products of Eq.~\eqref{eq:c3K}. At the same time, Stirling's asymptotic formula guarantees exponential decay of $|\mathcal{K}(r_1,r_2)|$ along both vertical contours for all positive real $(x,y)$ (remaining analytic even at resonant integer values of $\beta_1, \beta_2$), proving that $F_{\mathrm{MB}}(x,y)$ is analytic at every positive $(x,y)$, including all three folded faces~\eqref{eq:foldedFaces}. Together with the three singular comparison integrals, $F_{\mathrm{MB}}$ completes a basis of the four-dimensional local solution space; imposing analyticity across all three folded faces therefore eliminates the three $I$-Bessel directions and uniquely selects the triple-$K$ representative~\eqref{eq:Phi3K} up to overall normalization.

\section{Yangian Symmetry and Lorentzian Analyticity}
\label{sec:yangianLorentzian}

Having classified all local solutions and established the unique Euclidean continuation of the hypergeometric family, we now examine two key momentum-space properties of our general $\yy_i$-coordinate framework: its algebraic unification in the conformal Yangian, and the physical role played by the dual weight imbalance $\nu = n_s - n_t$ under Lorentzian analytic continuation.

\subsection{Conformal Yangian unification of \texorpdfstring{$\yy_i$}{dual y}- and \texorpdfstring{$\pp_i$}{momentum p}-coordinate CWIs}
\label{sec:yangian}

At first sight, the two Ward systems imposed in Sec.~\ref{sec:cwis} look quite different: the dual conformal Ward identities~\eqref{eq:dualCWIs} act as first-order differential operators directly on the four dual vertices $\yy_i$ with dual weights $w_i$, whereas the ordinary special conformal Ward identity~\eqref{eq:Kp} acts as a second-order operator in the independent momenta $\pp_i$ with physical dimensions $\Delta_i$. As anticipated in Ref.~\cite{CMreview} and established systematically in studies of integrable Feynman integrals~\cite{YangianLectures,YangianMassivePRL,Massive,FeynStructure,PlanarYangian,LM}, the conformal Yangian places these two symmetries at consecutive levels of a single infinite-dimensional algebra.

At level zero, the summed four-site generators $J^A$ form the dual conformal algebra $\mathfrak{so}(1,d+1)$ acting on the four points $\yy_i$. Using $\partial_i = \partial/\partial \yy_i$, the local translation, dilatation, rotation, and special conformal generators at vertex $\yy_i$ are
\begin{align}
 P_i^\kappa &= -\mathrm{i}\,\partial_i^\kappa , &
 D_i &= -\mathrm{i}(\yy_i \cdot \partial_i + w_i) , \notag\\
 L_i^{\kappa\alpha} &= \mathrm{i}\bigl(y_i^\kappa \partial_i^\alpha - y_i^\alpha \partial_i^\kappa\bigr) , &
 K_i^\kappa &= -\mathrm{i}\bigl(2 y_i^\kappa\,\yy_i \cdot \partial_i - y_i^2 \partial_i^\kappa + 2 w_i y_i^\kappa\bigr) .
 \label{eq:yangianLevel0}
\end{align}
Invariance under the summed level-zero generators is precisely our first-order dual Ward system~\eqref{eq:dualCWIs}.

The level-one generators $\widehat{J}^A$ transform in the adjoint representation under level zero,
\begin{equation}
 [J^A, \widehat{J}^B] = f^{AB}{}_{C}\, \widehat{J}^C ,
 \label{eq:yangianAdjoint}
\end{equation}
where $f^{AB}{}_{C}$ are the $\mathfrak{so}(1,d+1)$ structure constants. On the ordered four-point scalar representation $1 < 2 < 3 < 4$, the scalar differential representation automatically obeys the Serre relations~\cite{Dolan}, and every level-one constraint is generated by commuting level zero with a single bilocal level-one momentum generator:
\begin{equation}
 \widehat{P}^\kappa
 = \frac{\mathrm{i}}{2} \sum_{1 \le i < j \le 4}
   \bigl(P_i^\kappa D_j + P_{i\alpha} L_j^{\kappa\alpha}
         - D_i P_j^\kappa - L_i^{\kappa\alpha} P_{j\alpha}\bigr)
 + \sum_{i=1}^{4} v_i P_i^\kappa ,
 \label{eq:yangianPhat}
\end{equation}
where the real constants $v_i$ are the evaluation parameters attached to the four dual vertices.

To express $\widehat{P}^\kappa$ in terms of the three independent momenta $\pp_1, \pp_2, \pp_3$, apply the chain rule to $\pp_i = \yy_i - \yy_{i+1}$ with $\nabla_i = \partial/\partial \pp_i$~\cite{Massive,FeynStructure,PlanarYangian}:
\begin{equation}
 \partial_1 = \nabla_1 , \qquad
 \partial_2 = \nabla_2 - \nabla_1 , \qquad
 \partial_3 = \nabla_3 - \nabla_2 , \qquad
 \partial_4 = -\nabla_3 .
 \label{eq:yangianChain}
\end{equation}
Substituting Eq.~\eqref{eq:yangianChain} into Eq.~\eqref{eq:yangianPhat}, all mixed second derivatives between distinct momenta $\pp_i$ and $\pp_j$ cancel identically across pairs (for instance, the $(\nabla_1,\nabla_2)$ cross term from pair $(1,3)$ cancels the sum from $(1,2)$ and $(2,3)$ because $\yy_{31} = \yy_{21} + \yy_{32}$). Each surviving second derivative comes from an adjacent pair $(i, i+1)$ carrying its difference vector $\pp_i$, leaving the exact operator identity~\cite{YangianMassivePRL,PlanarYangian}
\begin{equation}
 -2\mathrm{i}\,\widehat{P}^\kappa
 = \sum_{i=1}^{3}\left[
   p_i^\kappa \frac{\partial^2}{\partial p_i^\alpha \partial p_{i\alpha}}
   - 2 p_i^\alpha \frac{\partial^2}{\partial p_i^\alpha \partial p_{i\kappa}}
   - 2 c_i \frac{\partial}{\partial p_{i\kappa}}
   \right] ,
 \label{eq:yangianReduced}
\end{equation}
with first-derivative coefficients
\begin{equation}
 c_i = \frac{w_i + w_{i+1}}{2} + v_i - v_{i+1} , \qquad i = 1, 2, 3 .
 \label{eq:yangianCi}
\end{equation}

Comparing Eq.~\eqref{eq:yangianReduced} directly against the ordinary momentum-space special conformal Ward operator~\eqref{eq:Kp}, we see that the second-derivative terms already coincide identically. Matching the first-derivative coefficients $c_i = d - \Delta_i$ determines the three adjacent differences of the evaluation parameters uniquely:
\begin{equation}
 v_i - v_{i+1} = d - \Delta_i - \frac{w_i + w_{i+1}}{2} , \qquad i = 1, 2, 3 .
 \label{eq:yangianEvalMatch}
\end{equation}
The fourth physical dimension $\Delta_4$ enters automatically through the dilatation sum rule~\eqref{eq:dilatationDictionary}. Equation~\eqref{eq:yangianEvalMatch} fixes $(v_1,v_2,v_3,v_4)$ up to a common additive shift, which merely adds a multiple of the total dual translation operator $P^\kappa$ that annihilates any function of the differences $\pp_i = \yy_i - \yy_{i+1}$. (Cyclically shifting which momentum is eliminated to, say, $\pp_1$ shifts $v_1 \mapsto v_1 - d$ while keeping $v_2, v_3, v_4$ fixed up to a common constant, reflecting the choice of starting point in the bilocal sum.)

Two direct consequences follow from Eq.~\eqref{eq:yangianEvalMatch}. First, every local DCC solution constructed in this paper, across both the hypergeometric Appell sector of Sec.~\ref{sec:appell} and the decoupled power and logarithmic sector of Sec.~\ref{sec:powers}, is Yangian-invariant for the chosen cyclic ordering $(1,2,3,4)$, because one reads $w_i$ from the dual prefactor and assigns $v_i$ via Eq.~\eqref{eq:yangianEvalMatch}. Second, in the hypergeometric sector, substituting our universal dual-weight law~\eqref{eq:universalDualWeights} into Eq.~\eqref{eq:yangianEvalMatch} cancels the alternating $\pm\nu/2$ shifts in every adjacent sum $w_i + w_{i+1}$. Consequently, the Yangian evaluation parameters $v_i$ depend solely on the physical dimensions $\Delta_i$ and are independent of the diagonal asymmetry $\nu$. For the pairwise-equal family $\Delta_1 = \Delta_3 = \Delta_x$, $\Delta_2 = \Delta_4 = \Delta_y$ (at any $\nu$), setting $\delta_{xy} = \Delta_x - \Delta_y$, the zero-mean evaluation parameters are simply
\begin{equation}
 (v_1, v_2, v_3, v_4)
 = \frac{d}{8}(3, 1, -1, -3) - \frac{\delta_{xy}}{4}(1, -1, 1, -1) ,
 \label{eq:yangianPairwise}
\end{equation}
while on the $0$-shadow parametric box locus ($\Delta_1 = d - \Delta_x$, $\Delta_2 = d - \Delta_y$, $\Delta_3 = \Delta_x$, $\Delta_4 = \Delta_y$) they become
\begin{equation}
 (v_1, v_2, v_3, v_4)_{\mathrm{box}}
 = \frac{1}{8}\bigl(d + 2\Delta_x + 2\Delta_y,\ d - 2\Delta_x + 2\Delta_y,\ d - 2\Delta_x - 2\Delta_y,\ -3d + 2\Delta_x - 2\Delta_y\bigr) .
 \label{eq:yangianBoxParams}
\end{equation}
For the unit-power box in $d = 4$ ($\Delta_i = 2$, $w_i = 1$), Eqs.~\eqref{eq:yangianPairwise} and~\eqref{eq:yangianBoxParams} both specialize to
\begin{equation}
 (v_1, v_2, v_3, v_4) = \left(\frac{3}{2},\ \frac{1}{2},\ -\frac{1}{2},\ -\frac{3}{2}\right) ,
 \qquad c_i = 2 ,
 \label{eq:yangianUnitBox}
\end{equation}
matching Eq.~\eqref{eq:Kp} identically.

\subsection{Lorentzian channel discontinuities and threshold scaling}
\label{sec:discontinuities}

The triple-$K$ integral~\eqref{eq:Phi3K} makes the physical effect of the new parameter $\nu = n_s - n_t$ immediately visible upon continuation to Lorentzian signature~\cite{MeltzerDispersion}. Adopting the convention in which spacelike momentum squares are positive, write $S = s^2$ and $T = t^2$, keep $T > 0$ and all four external virtualities $p_i^2 > 0$ fixed and spacelike, and continue $S$ onto the timelike negative real axis, $S = -\sigma \pm \mathrm{i}0$ with $\sigma > 0$.

Under this continuation, $q_1 = p_1 p_3$ and $q_2 = p_2 p_4$ remain untouched, while only the third Bessel argument $q_3 = \sqrt{ST}$ rotates onto the imaginary axis,
\begin{equation}
 q_3 = \sqrt{ST} \longrightarrow \pm \mathrm{i} k , \qquad k = \sqrt{\sigma T} > 0 ,
 \label{eq:q3Continue}
\end{equation}
with principal branches fixed by the positive Euclidean value of $q_3$. We define the $s$-channel discontinuity as the difference between the upper and lower boundary values,
\begin{equation}
 \operatorname{Disc}_S \Phi_{3K}
 = \Phi_{3K}(-\sigma + \mathrm{i}0, T) - \Phi_{3K}(-\sigma - \mathrm{i}0, T) .
 \label{eq:discDef}
\end{equation}
To evaluate the jump of $q_3^\nu K_\nu(q_3 z)$, express $K_\nu$ for noninteger $\nu$ via
\begin{equation}
 K_\nu(w) = \frac{\pi}{2\sin(\pi\nu)}\bigl[I_{-\nu}(w) - I_\nu(w)\bigr] .
 \label{eq:KtoI}
\end{equation}
Multiplying Eq.~\eqref{eq:KtoI} by $(\pm\mathrm{i}k)^\nu$ cancels all branch phases from $I_{-\nu}(\pm\mathrm{i}kz)$ between the upper and lower limits, whereas the second term transforms as
\begin{equation}
 (\pm\mathrm{i}k)^\nu I_\nu(\pm\mathrm{i}k z)
 = e^{\pm\mathrm{i}\pi\nu}\, k^\nu J_\nu(k z) ,
 \label{eq:InuPhase}
\end{equation}
whose upper and lower phases differ by $2\mathrm{i}\sin(\pi\nu)$. Taking the difference yields
\begin{equation}
 (\mathrm{i}k)^\nu K_\nu(\mathrm{i}k z) - (-\mathrm{i}k)^\nu K_\nu(-\mathrm{i}k z)
 = -\mathrm{i}\pi\, k^\nu J_\nu(k z) ,
 \label{eq:besselJump}
\end{equation}
which extends to all integer $\nu$ by continuity. Defining the spectral cut density
\begin{equation}
 \rho_s(\sigma, T) \equiv \frac{\operatorname{Disc}_S \Phi_{3K}}{-\mathrm{i}\pi} ,
 \label{eq:rhoSDef}
\end{equation}
we obtain
\begin{equation}
 \rho_s(\sigma, T)
 = \mathcal{C}\, (p_1^2)^{\lambda_1} (p_2^2)^{\lambda_2} T^{-\nu} k^\nu
   \int_0^\infty \dd z\, z^{d/2 - 1}\,
   q_1^{\beta_1} K_{\beta_1}(q_1 z)\,
   q_2^{\beta_2} K_{\beta_2}(q_2 z)\,
   J_\nu(k z) .
 \label{eq:channelCut}
\end{equation}
Because the two uncontinued modified Bessel functions decay exponentially as $z \to \infty$, Eq.~\eqref{eq:channelCut} converges under the exact same small-$z$ bound~\eqref{eq:tripleKConv} as the Euclidean integral. To continue instead in the $t$-channel (keeping $S > 0$ spacelike), rewrite
\begin{equation}
 T^{-\nu} q_3^\nu K_\nu(q_3 z) = S^\nu q_3^{-\nu} K_{-\nu}(q_3 z) ,
 \label{eq:tChannelSwap}
\end{equation}
showing that the $t$-channel discontinuity follows directly from Eq.~\eqref{eq:channelCut} by interchanging $S \leftrightarrow T$ and reversing the sign $\nu \mapsto -\nu$.

In the threshold limit $\sigma \to 0^+$ at fixed spacelike invariants ($k \to 0^+$), for $\nu \notin -\mathbb{N}_{>0}$ the leading small-argument term of $J_\nu(kz)$ combines with the prefactor $k^\nu$ in Eq.~\eqref{eq:channelCut} to yield the generic threshold power law
\begin{equation}
 J_\nu(k z) \sim \frac{(k z / 2)^\nu}{\Gamma(1 + \nu)}
 \qquad \Longrightarrow \qquad
 \rho_s(\sigma, T) \propto \sigma^\nu \qquad (\sigma \to 0^+) .
 \label{eq:thresholdPower}
\end{equation}
Thus the dual weight asymmetry $\nu$ directly controls the threshold exponent of the momentum-space discontinuity even when all four physical dimensions $\Delta_i$ are held fixed.

For the special case of the four-dimensional unit-power box ($d = 4$, $\Delta_i = 2$, $n_s = n_t = -1$, so $\beta_1 = \beta_2 = \nu = 0$ and $\lambda_1 = \lambda_2 = 0$), Eq.~\eqref{eq:channelCut} reduces to the elementary integral
\begin{align}
 \mathcal{B}(q_1, q_2, k)
 &= \int_0^\infty \dd z\, z\, K_0(q_1 z)\, K_0(q_2 z)\, J_0(k z) \notag\\
 &= \frac{1}{2} \int_0^1 \frac{\dd \xi}{\xi q_1^2 + (1-\xi) q_2^2 + \xi(1-\xi) k^2}
  = \frac{1}{\sqrt{\mathcal{D}_{\mathcal{B}}}}\,
    \log\frac{k^2 + q_1^2 + q_2^2 + \sqrt{\mathcal{D}_{\mathcal{B}}}}{2 q_1 q_2} ,
 \label{eq:boxCut}
\end{align}
with discriminant
\begin{equation}
 \mathcal{D}_{\mathcal{B}} = (k^2 + q_1^2 + q_2^2)^2 - 4 q_1^2 q_2^2 .
 \label{eq:boxCutDisc}
\end{equation}
Indeed, in two Euclidean dimensions $K_0(qz)$ is the radial Fourier transform of a massive scalar propagator, so the product of two $K_0$ functions transforms into a two-propagator loop integral whose Feynman parametrization produces the middle equality of Eq.~\eqref{eq:boxCut}. Relabeling the spacelike diagonal as the $u$-channel and introducing the two algebraic roots defined by
\begin{equation}
 \tilde{\zeta}\bar{\tilde{\zeta}} = -\frac{q_1^2}{k^2} , \qquad
 (1 - \tilde{\zeta})(1 - \bar{\tilde{\zeta}}) = -\frac{q_2^2}{k^2} , \qquad
 \tilde{\zeta} - \bar{\tilde{\zeta}} = \frac{\sqrt{\mathcal{D}_{\mathcal{B}}}}{k^2} ,
 \label{eq:gilliozRoots}
\end{equation}
Eq.~\eqref{eq:boxCut} agrees identically with the momentum-space box discontinuity of Refs.~\cite{MinkowskiBox,Gillioz} (where Eq.~(4.5) of Ref.~\cite{Gillioz} contains minus twice the logarithm in Eq.~\eqref{eq:boxCut} after accounting for the channel sign convention).

Finally, in dimensions $d > 3$ and in the center-of-mass frame of the timelike $s$-channel where $T = T_0 + T_1 c$ is linear in the cosine $c$ of the scattering angle (choosing virtualities so the angular segment remains on the sheet of Eq.~\eqref{eq:channelCut}), the discontinuity admits a partial-wave projection onto Gegenbauer polynomials $C_\ell^\lambda(c)$ of index $\lambda = (d-3)/2 > 0$, orthogonal on $[-1,1]$ with weight $\omega_d(c) = (1-c^2)^{(d-4)/2}$ and squared norm $N_\ell$ (the corresponding $d = 3$ Chebyshev projection is given explicitly in Sec.~\ref{sec:d3Lorentzian}):
\begin{equation}
 a_\ell = \frac{1}{N_\ell} \int_{-1}^{1} \dd c\, \omega_d(c)\, C_\ell^\lambda(c)\, \rho_s(T_0 + T_1 c) .
 \label{eq:gegenbauerProj}
\end{equation}
Within the convergence strip $\sqrt{\sigma T_{\max}} < q_1 + q_2$, expanding $J_\nu(kz)$ in Eq.~\eqref{eq:channelCut} yields the convergent power series in $T$,
\begin{align}
 \rho_s(\sigma, T)
 &= \frac{\mathcal{C}\, (p_1^2)^{\lambda_1} (p_2^2)^{\lambda_2} \sigma^\nu}{2^\nu}
    \sum_{n \ge 0} \frac{(-\sigma T/4)^n M_n}{n!\,\Gamma(1 + \nu + n)} , \notag\\
 M_n
 &= \int_0^\infty \dd z\, z^{d/2 + \nu + 2n - 1} \prod_{i=1}^{2} q_i^{\beta_i} K_{\beta_i}(q_i z) ,
 \label{eq:angularSeries}
\end{align}
so only terms with $n \ge \ell$ contribute to $a_\ell$. Extracting individual conformal dimensions from a Lorentzian correlator further requires specifying the Lorentzian operator ordering and spectral decomposition as in Ref.~\cite{Gillioz}; we turn next to the exact sign of $\rho_s(\sigma, T)$ itself.

\subsection{Positivity of the unsubtracted dispersion measure}
\label{sec:dispersionPositivity}

Even though the factor $J_\nu(kz)$ in Eq.~\eqref{eq:channelCut} oscillates, the sign of the discontinuity $\rho_s(\sigma, T)$ and the existence of a positive unsubtracted dispersion relation can be determined sharply for all real indices. Define the auxiliary parameters
\begin{equation}
 \gamma_i = -|\beta_i| \quad (i = 1, 2) ,
 \qquad
 m = \frac{d}{2} - |\beta_1| - |\beta_2| ,
 \qquad
 \kappa = \frac{m - \nu}{2} .
 \label{eq:dispersionParams}
\end{equation}
Assume the Euclidean convergence condition $m > |\nu|$ (which ensures $\kappa > 0$) and positive Euclidean normalization $\mathcal{C} > 0$. Using $K_{\beta_i} = K_{\gamma_i}$ so that the Bessel order is nonpositive while retaining the original factor $q_i^{\beta_i}$, we insert the standard Schwinger integral representations on the positive Euclidean axis:
\begin{align}
 q_i^{\beta_i} K_{\beta_i}(q_i z)
 &= \frac{q_i^{\beta_i + \gamma_i}\, z^{\gamma_i}}{2^{1 + \gamma_i}}
    \int_0^\infty \dd u_i\, u_i^{-\gamma_i - 1}\,
    \exp\!\left(-u_i - \frac{q_i^2 z^2}{4 u_i}\right) ,
 \qquad i = 1, 2 ,
 \label{eq:schwinger12} \\
 q_3^\nu K_\nu(q_3 z)
 &= 2^{\nu - 1} z^{-\nu}
    \int_0^\infty \dd v\, v^{\nu - 1}\,
    \exp\!\left(-v - \frac{S T z^2}{4 v}\right) .
 \label{eq:schwinger3}
\end{align}
For $\beta_i < 0$, the combination $q_i^{\beta_i + \gamma_i} = q_i^{-2|\beta_i|}$ stays explicitly in front, and for every $z > 0$ the exponentials dampen both endpoints of the parameter integrals even when an index is zero or negative. Substituting Eqs.~\eqref{eq:schwinger12}--\eqref{eq:schwinger3} into Eq.~\eqref{eq:Phi3K}, the combined power of $z$ is $z^{2\kappa - 1}$ and the $z$-integral is an elementary Gaussian gamma integral:
\begin{equation}
 \int_0^\infty \dd z\, z^{2\kappa - 1}
 \exp\!\left[-\frac{T z^2}{4v}(S + \Lambda)\right]
 = \frac{1}{2}\,\Gamma(\kappa)\left(\frac{4v}{T}\right)^\kappa (S + \Lambda)^{-\kappa} ,
 \label{eq:zGaussian}
\end{equation}
where we defined the strictly positive mass scale
\begin{equation}
 \Lambda(u_1, u_2, v) = \frac{v}{T}\left(\frac{q_1^2}{u_1} + \frac{q_2^2}{u_2}\right) .
 \label{eq:LambdaDef}
\end{equation}
The triple-$K$ correlator therefore takes the positive-weight Schwinger form
\begin{equation}
 \Phi_{3K}(S, T)
 = C_+ \int_0^\infty \dd u_1\, \dd u_2\, \dd v\,
   \frac{e^{-u_1 - u_2 - v}\, u_1^{-\gamma_1 - 1} u_2^{-\gamma_2 - 1} v^{\nu + \kappa - 1}}
        {(S + \Lambda)^\kappa} ,
 \label{eq:schwingerPhi}
\end{equation}
with a strictly positive, $S$-independent prefactor
\begin{equation}
 C_+ = 2^{d/2 - 4}\,\Gamma(\kappa)\,\mathcal{C}\,
       (p_1^2)^{\lambda_1} (p_2^2)^{\lambda_2} T^{-\nu - \kappa}
       \prod_{i=1}^{2} q_i^{\beta_i + \gamma_i} .
 \label{eq:CplusDef}
\end{equation}
Equation~\eqref{eq:schwingerPhi} holds initially for $S > 0$ and continues analytically to the entire cut $S$-plane.

Whenever $0 < \kappa < 1$, each denominator in Eq.~\eqref{eq:schwingerPhi} admits the elementary dispersion representation (obtained by rescaling $\sigma - \Lambda$ by $S + \Lambda$ and using Euler's beta integral)
\begin{equation}
 (S + \Lambda)^{-\kappa}
 = \frac{\sin(\pi\kappa)}{\pi}
   \int_\Lambda^\infty \frac{\dd\sigma}{(\sigma - \Lambda)^\kappa (S + \sigma)} ,
 \label{eq:betaDisp}
\end{equation}
while at the boundary $\kappa = 1$ the kernel $(S + \Lambda)^{-1}$ is already a simple pole with unit spectral mass at $\sigma = \Lambda$. Because every integration weight in Eqs.~\eqref{eq:schwingerPhi} and~\eqref{eq:betaDisp} is strictly positive for $0 < \kappa \le 1$, substituting Eq.~\eqref{eq:betaDisp} into Eq.~\eqref{eq:schwingerPhi} gives a positive spectral density $\mu_s(\sigma) \ge 0$. Comparing the distributional jump of $(S + \sigma')^{-1}$ across $S = -\sigma \pm \mathrm{i}0$, namely $-2\pi\mathrm{i}\,\delta(\sigma' - \sigma)$, with our discontinuity convention~\eqref{eq:rhoSDef} fixes $\mu_s = \rho_s / 2$. Consequently, for all $0 < \kappa \le 1$,
\begin{equation}
 \rho_s(\sigma, T) \ge 0 ,
 \qquad
 \Phi_{3K}(S, T) = \frac{1}{2} \int_0^\infty \frac{\rho_s(\sigma, T)\,\dd\sigma}{S + \sigma}
 \qquad (S > 0) .
 \label{eq:positiveDisp}
\end{equation}

Conversely, the bound $\kappa \le 1$ is strictly necessary for a positive unsubtracted representation. Suppose to the contrary that $\kappa > 1$. Because $m > |\nu|$, we may pick exponents $\tilde{\beta}_i > |\beta_i|$ sufficiently close to $|\beta_i|$ that
\begin{equation}
 \kappa' \equiv \frac{d/2 - \tilde{\beta}_1 - \tilde{\beta}_2 - \nu}{2} > 1 ,
 \qquad
 \frac{d}{2} - \tilde{\beta}_1 - \tilde{\beta}_2 > |\nu| .
 \label{eq:necessityExponents}
\end{equation}
Since each function $w^{\tilde{\beta}_i} K_{\beta_i}(w)$ is uniformly bounded on $w > 0$, bounding the first two Bessel factors in Eq.~\eqref{eq:Phi3K} and rescaling $z \mapsto z/\sqrt{ST}$ in the remaining integral yields the large-$S$ decay bound
\begin{equation}
 \Phi_{3K}(S, T) = O\!\left(S^{-\kappa'}\right) \qquad (S \to \infty,\ \text{fixed } T, q_1, q_2) .
 \label{eq:largeSbound}
\end{equation}
On the other hand, if Eq.~\eqref{eq:positiveDisp} held with a nonzero positive spectral measure $2\,\dd\mu_s = \rho_s\,\dd\sigma$, monotone convergence would force
\begin{equation}
 \lim_{S \to \infty} S\,\Phi_{3K}(S, T) = \int_0^\infty \dd\mu_s > 0
 \label{eq:monotoneLimit}
\end{equation}
(allowing $+\infty$ as well), contradicting Eq.~\eqref{eq:largeSbound} because $\kappa' > 1$.

Thus, for real indices obeying $m > |\nu|$ and positive Euclidean normalization $\mathcal{C} > 0$, the $s$-channel triple-$K$ correlator admits a positive unsubtracted dispersion measure if and only if $0 < \kappa \le 1$. Because passing to the $t$-channel reverses $\nu \mapsto -\nu$, both channels simultaneously admit positive unsubtracted dispersion measures if and only if
\begin{equation}
 m + |\nu| \le 2 ,
 \qquad\text{i.e.}\qquad
 \frac{d}{2} - |\beta_1| - |\beta_2| + |\nu| \le 2 .
 \label{eq:bothChannelsPositive}
\end{equation}

The sharpness of the bound $\kappa \le 1$ is seen analytically at half-integer Bessel orders $(\beta_1,\beta_2) = (-1/2, 1/2)$ and $\nu = \pm 1/2$ ($\mu_d \equiv (d - 3)/2 > 0$, $\mathcal{C} = 1$, $\lambda_{1,2} = 0$), where Eq.~\eqref{eq:channelCut} evaluates in elementary closed form:
\begin{align}
 \rho_s(\sigma, T)
 &= \sqrt{\frac{\pi}{2}}\,\frac{\Gamma(\mu_d)\,T^{-\nu}}{q_1}\,(\sigma T)^{(\nu - 1/2)/2}\,R^{-\mu_d}
   \begin{cases}
    \sin(2\kappa\theta) , & \nu = +1/2 \ \ (\mu_d = 2\kappa) , \\[0.25em]
    \cos\bigl[(2\kappa - 1)\theta\bigr] , & \nu = -1/2 \ \ (\mu_d = 2\kappa - 1) ,
   \end{cases} \notag\\
 R &= \sqrt{(q_1 + q_2)^2 + \sigma T} ,
 \qquad
 \theta = \arctan\!\left(\frac{\sqrt{\sigma T}}{q_1 + q_2}\right) \in \left(0, \frac{\pi}{2}\right) .
 \label{eq:halfIntRhoClosed}
\end{align}
Equation~\eqref{eq:halfIntRhoClosed} exhibits the threshold $\kappa \le 1$ directly: as $\sigma$ sweeps $(0,\infty)$, $\theta$ sweeps $(0, \pi/2)$, so $\sin(2\kappa\theta)$ and $\cos[(2\kappa - 1)\theta]$ stay nonnegative everywhere if and only if $\kappa \le 1$, whereas crossing to any $\kappa > 1$ forces $\rho_s(\sigma, T)$ negative at high $\sigma$, with vanishing integrated spectral weight due to faster-than-$S^{-1}$ Euclidean decay (switching $\beta_1 = -1/2 \to +1/2$ multiplies Eq.~\eqref{eq:halfIntRhoClosed} by $q_1 = p_1 p_3$ and reproduces the spectral density of the $d = 5$ rational solution~\eqref{eq:halfIntRational}).

\section{Position-Space Geometry, Shadow Ladder, and Conformal Blocks}
\label{sec:positionSpace}

To clarify what the momentum-space hypergeometric solutions of Secs.~\ref{sec:appell} and~\ref{sec:tripleK} represent as CFT correlation functions, we now transform them back to ordinary position space $\xx_i$. All four opposite-Casimir branches of Eq.~\eqref{eq:fourDimensionCases} organize into a three-step \emph{shadow ladder} (Fig.~\ref{fig:shadowLadder}): starting from the one-loop conformal box integral, whose Fourier transform is an elementary cyclic product of four powers, one scalar shadow produces a five-factor product via the star--triangle identity, and a second adjacent shadow yields a dressed four-point conformal star that gives the position-space form of Ref.~\cite{CM} and its $\nu \neq 0$ generalization.

\subsection{The parametric conformal box and Symanzik reflection}
\label{sec:boxDuality}

Consider first the fully shadow-paired branch of Eq.~\eqref{eq:fourDimensionCases},
\begin{equation}
 \Delta_1 + \Delta_3 = d , \qquad \Delta_2 + \Delta_4 = d .
 \label{eq:boxLocus}
\end{equation}
Substituting Eq.~\eqref{eq:boxLocus} into our universal dual-weight law~\eqref{eq:universalDualWeights} gives $w_t = d$ and $\Delta_i = d - w_i - w_{i+1}$. On this locus, the Euclidean triple-$K$ representative~\eqref{eq:Phi3K} coincides up to normalization with the one-loop conformal box integral in dual coordinates with arbitrary propagator powers $h_i \equiv w_i$~\cite{BoosDavydychev,UsyukinaDavydychev,MagicIdentities,LMM}:
\begin{equation}
 B_h(\yy_i) = \int_{\mathbb{R}^d} \dd^d \yy_0\,
              \prod_{i=1}^{4} \bigl[(\yy_0 - \yy_i)^2\bigr]^{-h_i} ,
 \qquad \sum_{i=1}^{4} h_i = d ,
 \qquad 0 < h_i < \frac{d}{2} .
 \label{eq:boxIntegral}
\end{equation}
Because the four propagator powers sum to $d$, the inversion Jacobian at $\yy_0$ cancels automatically, confirming dual covariance with weights $h_i = w_i$. In the notation of Sec.~\ref{sec:appell}, the parameters map directly as
\begin{equation}
 \Delta_i = d - h_i - h_{i+1} , \qquad
 \alpha_0 = \frac{d}{2} - h_2 , \qquad
 \beta_0 = h_4 , \qquad
 \nu = h_2 + h_4 - \frac{d}{2} ,
 \label{eq:boxMap}
\end{equation}
with $h_5 \equiv h_1$. To verify the match between Eq.~\eqref{eq:boxIntegral} and Eq.~\eqref{eq:Phi3K} directly, send $\yy_4 \to \infty$ and strip the falloff $(y_4^2)^{-h_4}$. The box reduces to a massless triangle with propagator powers $(h_1, h_2, h_3)$, whose Fourier transform is a three-point function with dimensions $d - h_1 - h_2$, $d - h_2 - h_3$, and $d - h_3 - h_1$. In the exact same limit, dividing the three arguments of Eq.~\eqref{eq:Phi3K} by $|\yy_4|$ sends them to $(|y_{12}|, |y_{23}|, |y_{13}|)$ while the prefactor shifts the first two Bessel orders to $-\beta_1$ and $-\beta_2$ (using $K_{-\beta} = K_\beta$), matching all three triangle indices identically; taking a subsequent $|\yy_3| \to \infty$ two-point limit in the UV-convergent sub-domain $h_1 + h_2 > d/2$ (and extending across $0 < h_i < d/2$ by analytic continuation) fixes the exact normalization constant as well,
\begin{equation}
 B_h(\yy_i)
 = \left.\Phi_{3K}\right|_{\mathcal{C} = \mathcal{C}_{\mathrm{box}}} ,
 \qquad
 \mathcal{C}_{\mathrm{box}}
 = \frac{2^{4 - d/2}\,\pi^{d/2}}{\prod_{i=1}^{4} \Gamma(h_i)} ,
 \label{eq:box3KNormalization}
\end{equation}
and dual covariance restores $\yy_4$~\cite{LMM}.

The inverse Fourier transform of $B_h(\yy_i)$ to ordinary position space $\xx_i$ is elementary. A radial kernel $(q^2)^{-h_i}$ transforms into $(x^2)^{-\chi_i}$ with the complementary exponent
\begin{equation}
 \chi_i = \frac{d}{2} - h_i , \qquad \sum_{i=1}^{4} \chi_i = d .
 \label{eq:chiDef}
\end{equation}
Fourier-transforming the four edges of a cyclic position-space product and integrating over the four insertion coordinates imposes $\bm{k}_i - \bm{k}_{i+1} = \pp_i$ at each vertex, whose general solution is $\bm{k}_i = \yy_i - \yy_0$ with one unconstrained loop variable $\yy_0$. Normalizing the coefficient to unity, the position-space representative of the parametric box is therefore simply
\begin{equation}
 \Phi_{\mathrm{box}}(\xx_i)
 = \frac{1}{(x_{41}^2)^{\chi_1} (x_{12}^2)^{\chi_2} (x_{23}^2)^{\chi_3} (x_{34}^2)^{\chi_4}} ,
 \qquad \Delta_i = \chi_i + \chi_{i+1} .
 \label{eq:positionBox}
\end{equation}
Whenever $\chi_i \ge (d-2)/2$ in $d > 2$, Eq.~\eqref{eq:positionBox} is realized directly by four independent generalized free scalars $\varphi_i$ of dimensions $\chi_i$ through the cyclic composite insertions $:\!\varphi_i \varphi_{i+1}\!:$, each species contracting once along its corresponding edge (requiring $d \le 4$ by Eq.~\eqref{eq:chiDef}, with $\chi_i = 1$ in $d = 4$; general line powers also appear in loom fishnet graphs~\cite{Loom}).

\paragraph{Complementary-power reflection and log-convexity.}
The involution $\chi_i = d/2 - h_i$ of Eq.~\eqref{eq:chiDef} preserves both the convergence strip $0 < h_i < d/2$ and the total weight $d$, and induces Symanzik's exact four-point star reflection~\cite{Symanzik,DolanOsbornOPE} on $B_h(\yy_i)$. Write $Y_{ij} = y_{ij}^2$ and let $\overline{ij}$ denote the complementary index pair. Define the four unique positive scaling factors $\varrho_i$ satisfying
\begin{equation}
 \varrho_i \varrho_j = \frac{Y_{\overline{ij}}}{Y_{ij}} \quad (1 \le i < j \le 4) ,
 \qquad
 \prod_{i=1}^{4} \varrho_i = 1 ,
 \qquad
 \varrho_1^2 = \frac{Y_{34} Y_{24} Y_{23}}{Y_{12} Y_{13} Y_{14}} ,
 \label{eq:riDef}
\end{equation}
with $\varrho_2, \varrho_3, \varrho_4$ fixed cyclically. Defining the symmetrically normalized integral
\begin{equation}
 \mathcal{B}_h(Y) = B_h(\yy_i) \prod_{i=1}^{4} \Gamma(h_i)\, \varrho_i^{-h_i/2} ,
 \label{eq:symBoxDef}
\end{equation}
Schwinger-parametrizing Eq.~\eqref{eq:boxIntegral}, rescaling each parameter by $\sqrt{\varrho_i}$, and integrating out the overall scale yields the projective representation~\cite{LMM}
\begin{equation}
 \mathcal{B}_h(Y)
 = \pi^{d/2}\Gamma\!\left(\frac{d}{2}\right)
   \int_{(0,\infty)^3}
   \left(\prod_{i=1}^{3} \frac{\dd \sigma_i}{\sigma_i}\right)
   \frac{\prod_{i=1}^{4} \sigma_i^{h_i}}{Q(\sigma)^{d/2}} ,
 \qquad
 Q(\sigma) = \sum_{1 \le i < j \le 4} \sqrt{Y_{ij} Y_{\overline{ij}}}\, \sigma_i \sigma_j ,
 \label{eq:projBox}
\end{equation}
with $\sigma_4 = 1$. Because complementary coefficients in $Q(\sigma)$ are now equal, inverting all three integration variables ($\sigma_i \mapsto \sigma_i^{-1}$) transforms the quadratic form according to
\begin{equation}
 Q(\sigma^{-1}) = \frac{Q(\sigma)}{\sigma_1 \sigma_2 \sigma_3} ,
 \label{eq:Qinversion}
\end{equation}
leaves the logarithmic measure invariant, and replaces $h_i$ by $\chi_i = d/2 - h_i$ in the numerator. Hence $\mathcal{B}_\chi(Y) = \mathcal{B}_h(Y)$ identically. Restoring the unnormalized box integral gives the exact reflection identity
\begin{equation}
 B_\chi(\yy_i)
 = B_h(\yy_i)
   \left[\prod_{i=1}^{4} \frac{\Gamma(h_i)}{\Gamma(\chi_i)} (p_i^2)^{d/2 - \Delta_i}\right]
   \left(\frac{t^2}{s^2}\right)^\nu ,
 \qquad \nu = h_2 + h_4 - \frac{d}{2} ,
 \label{eq:boxReflection}
\end{equation}
which maps physical dimensions $\Delta_i \mapsto d - \Delta_i$ and reverses the channel asymmetry $\nu \mapsto -\nu$ (equivalently reversing all three Bessel indices in Eq.~\eqref{eq:Phi3K} using $K_{-\beta} = K_\beta$). Moreover, applying H\"older's inequality to the positive measure in Eq.~\eqref{eq:projBox} proves strict log-convexity of $\mathcal{B}_h(Y)$ in the exponents $h_i$ at fixed Euclidean kinematics: unless $h = \chi$, the midpoint of $h$ and $\chi$ is strictly smaller than either endpoint, establishing a unique global minimum at the self-dual fixed point $h_i = d/4$, where $\Delta_i = d/2$ and $\nu = 0$.

\subsection{The shadow ladder: from the box to the dressed conformal star}
\label{sec:shadowLadder}

\begin{figure}[tbp]
 \centering
\begin{tikzpicture}[x=0.83cm,y=0.92cm,font=\footnotesize,
 edge/.style={draw=dccink,line width=0.8pt},
 dress/.style={draw=dccred,line width=0.85pt,dashed},
 starline/.style={draw=dccblue,line width=0.85pt},
 pt/.style={circle,fill=dccink,inner sep=1.5pt}]

 \begin{scope}[shift={(0,0)}]
  \coordinate (a1) at (0,1.65);
  \coordinate (a2) at (2.0,1.65);
  \coordinate (a3) at (2.0,0);
  \coordinate (a4) at (0,0);
  \draw[edge] (a1) -- node[above=2pt] {$\chi_2$} (a2);
  \draw[edge] (a2) -- node[right=2pt] {$\chi_3$} (a3);
  \draw[edge] (a3) -- node[below=2pt] {$\chi_4$} (a4);
  \draw[edge] (a4) -- node[left=2pt] {$\chi_1$} (a1);
  \foreach \k/\pos in {1/above left,2/above right,3/below right,4/below left}
   {\fill[pt] (a\k) circle (1.6pt) node[\pos=1pt] {$\bm x_\k$};}
  \node[align=center,font=\footnotesize] at (1.0,-1.05)
   {(a) $0$ shadows (Box)\\$\Delta_1+\Delta_3=\Delta_2+\Delta_4=d$};
 \end{scope}

 \draw[->,thick,dccink] (2.82,0.82) -- node[above=3pt,font=\scriptsize] {shadow $\bm x_1$}
  node[below=3pt,font=\scriptsize] {(star--triangle)} (4.22,0.82);

 \begin{scope}[shift={(6.20,0)}]
  \coordinate (b1) at (0,1.65);
  \coordinate (b2) at (2.0,1.65);
  \coordinate (b3) at (2.0,0);
  \coordinate (b4) at (0,0);
  \draw[starline] (b1) -- node[above=2pt] {$\tfrac{d}{2}-\chi_1$} (b2);
  \draw[edge] (b2) -- node[right=2pt] {$\chi_3$} (b3);
  \draw[edge] (b3) -- node[below=2pt] {$\chi_4$} (b4);
  \draw[starline] (b4) -- node[left=2pt] {$\tfrac{d}{2}-\chi_2$} (b1);
  \draw[dress] (b2) -- node[pos=0.45,above,sloped,fill=white,inner sep=1pt] {$\eta_1$} (b4);
  \foreach \k/\pos in {1/above left,2/above right,3/below right,4/below left}
   {\fill[pt] (b\k) circle (1.6pt) node[\pos=1pt] {$\bm x_\k$};}
  \node[align=center,font=\footnotesize] at (1.0,-1.05)
   {(b) $1$ shadow\\$\Delta_1=\Delta_3,\ \Delta_2+\Delta_4=d$};
 \end{scope}

 \draw[->,thick,dccink] (9.02,0.82) -- node[above=3pt,font=\scriptsize] {shadow $\bm x_2$}
  node[below=3pt,font=\scriptsize] {(4-leg star)} (10.42,0.82);

 \begin{scope}[shift={(11.65,0)}]
  \coordinate (c1) at (0,1.65);
  \coordinate (c2) at (2.15,1.65);
  \coordinate (c3) at (2.15,0);
  \coordinate (c4) at (0,0);
  \coordinate (cz) at (1.08,0.86);
  \draw[starline] (c1) -- node[above=2pt,pos=0.38] {$a_1$} (cz);
  \draw[starline] (c2) -- node[above=2pt,pos=0.38] {$a_2$} (cz);
  \draw[starline] (c3) -- node[above right=-1pt,pos=0.46] {$a_3$} (cz);
  \draw[starline] (c4) -- node[above left=-1pt,pos=0.46] {$a_4$} (cz);
  \draw[dress] (c1) -- node[left=2pt] {$e$} (c4);
  \draw[dress] (c3) -- node[below=2pt] {$e-\nu$} (c4);
  \foreach \k/\pos in {1/above left,2/above right,3/below right,4/below left}
   {\fill[pt] (c\k) circle (1.6pt) node[\pos=1pt] {$\bm x_\k$};}
  \fill[dccblue] (cz) circle (1.8pt) node[above=3pt] {$\bm x_0$};
  \node[align=center,font=\footnotesize] at (1.08,-1.05)
   {(c) $2$ shadows (Ref.~\cite{CM}, $\nu\neq0$)\\$\Delta_1=\Delta_3,\ \Delta_2=\Delta_4$};
 \end{scope}
\end{tikzpicture}
 \caption{The position-space shadow ladder relating all four opposite-Casimir branches of the hypergeometric sector: (a) the bare parametric box (cyclic four-edge product~\eqref{eq:positionBox}); (b) one shadow transform on leg $1$, evaluating by the star--triangle identity to the five-factor product~\eqref{eq:oneShadowPos}; (c) a second adjacent shadow transform on leg $2$, producing the dressed four-point conformal star~\eqref{eq:twoShadowStar} that realizes the $\nu$-deformed extension of Ref.~\cite{CM}.}
 \label{fig:shadowLadder}
\end{figure}
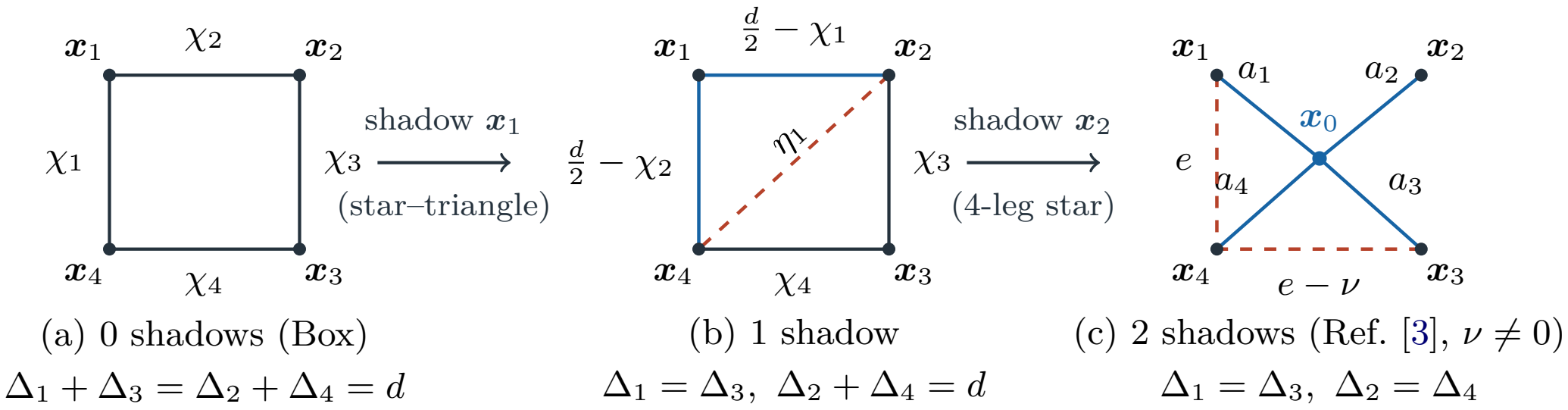

Starting from the cyclic product~\eqref{eq:positionBox} representing the parametric box, we now apply one and then two external scalar shadow transforms in position space, as summarized in Fig.~\ref{fig:shadowLadder}. This yields the explicit position-space form of every branch in Eq.~\eqref{eq:fourDimensionCases}, including the solution of Ref.~\cite{CM} and its $\nu \neq 0$ extension.

\paragraph{One shadow transform (one opposite pair equal, one adds to $d$).}
Denote the unshadowed leg-$1$ dimension of the box~\eqref{eq:positionBox} by $\Delta_1^{(0)} = \chi_1 + \chi_2$, which satisfies $\Delta_1^{(0)} = d - \Delta_3$. Applying the position-space scalar shadow~\eqref{eq:posShadowDef} to leg $1$ convolves the two edges meeting at $\xx_1$, which carry powers $\chi_1$ and $\chi_2$, against $[(\xx_1 - \xx_0)^2]^{-(d-\Delta_1^{(0)})}$. Because the three exponents meeting at $\xx_0$ sum precisely to $d$, the convolution evaluates in closed form by the star--triangle identity~\cite[Eq.~(6)]{LMM}. Setting the overall constant to unity, the one-shadow correlator is an elementary five-factor product with physical dimensions $\Delta_1 = \Delta_3$ and $\Delta_2 + \Delta_4 = d$:
\begin{equation}
 \Phi^{(1)}(\xx_i)
 = \frac{1}{(x_{41}^2)^{d/2 - \chi_2} (x_{12}^2)^{d/2 - \chi_1}
            (x_{23}^2)^{\chi_3} (x_{34}^2)^{\chi_4} (x_{24}^2)^{\eta_1}} ,
 \qquad \eta_1 = \Delta_1^{(0)} - \frac{d}{2} = \frac{d}{2} - \Delta_3 .
 \label{eq:oneShadowPos}
\end{equation}
The convolution converges absolutely at distinct points for $0 < \chi_1, \chi_2 < d/2$ and $d/2 < \Delta_1^{(0)} < d$, and Eq.~\eqref{eq:oneShadowPos} provides its analytic continuation to generic exponents. The physical scaling dimension at point $1$ flips from $\Delta_1^{(0)}$ to $d - \Delta_1^{(0)}$, so that $\Delta_1 = \Delta_3$, while the diagonal edge $(x_{24}^2)^{-\eta_1}$ compensates the weights at points $2$ and $4$ so that $\Delta_2, \Delta_3, \Delta_4$ remain unchanged. In momentum space, Eq.~\eqref{eq:momShadowDef} multiplies both $\Phi_{3K}$ and its Lorentzian discontinuity~\eqref{eq:channelCut} simply by $(p_1^2)^{\Delta_3 - d/2}$.

\paragraph{Two adjacent shadow transforms (the $\nu$-extended Ref.~\cite{CM} family).}
To reach the pairwise-equal dimension locus $\Delta_1 = \Delta_3 = \Delta_x$ and $\Delta_2 = \Delta_4 = \Delta_y$ at arbitrary diagonal asymmetry $\nu$, introduce the shorthand parameters
\begin{equation}
 \delta_{xy} = \Delta_x - \Delta_y , \qquad
 c = \frac{d/2 + \delta_{xy} - \nu}{2} , \qquad
 e = \frac{\Delta_x + \Delta_y - d/2 + \nu}{2} .
 \label{eq:twoShadowParams}
\end{equation}
Begin with the parametric box of physical dimensions $(d - \Delta_x, d - \Delta_y, \Delta_x, \Delta_y)$ and propagator powers $(c, e, d/2 - \nu - c, d/2 + \nu - e)$, whose third Bessel index is $\nu$. Applying momentum-space scalar shadows on legs $1$ and $2$ removes the two leg prefactors in Eq.~\eqref{eq:Phi3K} and reproduces Eq.~\eqref{eq:eqWeightSol} at $\nu = 0$.

In position space, applying the first shadow on leg $1$ produces Eq.~\eqref{eq:oneShadowPos}, which has three edges incident at $\xx_2$. Applying the second shadow on leg $2$ therefore joins three existing edges with the shadow kernel at a single integrated vertex $\xx_0$, yielding a \emph{dressed conformal four-point star} (normalized to unit overall prefactor):
\begin{equation}
 \Phi_{\nu}^{(2)}(\xx_i)
 = \frac{1}{(x_{14}^2)^e (x_{34}^2)^{e - \nu}}
   \int_{\mathbb{R}^d} \frac{\dd^d \xx_0}{\prod_{i=1}^{4} (x_{i0}^2)^{a_i}} ,
 \label{eq:twoShadowStar}
\end{equation}
with star exponents summing identically to $d$,
\begin{equation}
 (a_1, a_2, a_3, a_4) = \left(c,\ \Delta_y,\ c + \nu,\ \frac{d}{2} - \Delta_x\right) ,
 \qquad \sum_{i=1}^{4} a_i = d .
 \label{eq:twoShadowAi}
\end{equation}
At $\nu = 0$, both shadow integrals converge absolutely at distinct points throughout the strip $0 < \Delta_x, \Delta_y < d/2$ with $\Delta_x + \Delta_y > d/2$, and Eq.~\eqref{eq:twoShadowStar} extends analytically to a neighborhood of $\nu = 0$ and generic parameters. Thus, the momentum-space solution of Ref.~\cite{CM} (for a single cyclic ordering) and its $\nu \neq 0$ generalization coincide with a dressed four-point conformal star in ordinary position space.

\subsection{Conformal block expansions, Mellin poles, and the Checkerboard fishnet}
\label{sec:blocksAndMellin}

We now extract the $12$-channel conformal block content across the three branches of the shadow ladder and identify explicit field-theoretic realizations of the $\nu \neq 0$ dressed star.

\paragraph{Conformal block conventions.}
In the Euclidean $12$ channel, radial quantization places a sphere $S^{d-1}$ enclosing $\xx_1, \xx_2$ and separating them from $\xx_3, \xx_4$. Exchanged primaries $\mathcal{X}$ are symmetric traceless tensors of dimension $\Delta_{\mathcal{X}}$ and spin $\ell$, with three-point structures
\begin{equation}
 \langle O_i(\xx_i) O_j(\xx_j) \mathcal{X}(\xx_0,\xi) \rangle
 = \lambda_{ij\mathcal{X}}\,\mathcal{T}_{ij,\mathcal{X}}(\xx_0,\xi) ,
 \label{eq:threePtStructure}
\end{equation}
and orthogonal two-point norm $N_{\mathcal{X}}$ following Refs.~\cite{DolanOsbornOPE,DolanOsbornPartialWaves}. Factoring out the prefactor $\mathcal{P}_x$ of Eq.~\eqref{eq:posPrefactor} and writing the position-space cross ratios~\eqref{eq:posCrossRatios} in standard conformal block variables~\cite{DolanOsbornOPE},
\begin{equation}
 u_x = \zeta \bar{\zeta} , \qquad v_x = (1 - \zeta)(1 - \bar{\zeta}) ,
 \label{eq:DOvars}
\end{equation}
the $12$-channel expansion reads
\begin{equation}
 \mathcal{G}(u_x, v_x)
 = \sum_{\Delta, \ell} A_{\Delta,\ell}\, g_{\Delta,\ell}^{(\Delta_{12}, \Delta_{34})}(\zeta, \bar{\zeta}) ,
 \qquad
 \Delta_{ij} = \Delta_i - \Delta_j .
 \label{eq:blockExpansion}
\end{equation}
In the collinear limit $\zeta \to 0$ at fixed $\bar{\zeta}$, we normalize each conformal block to have positive unit leading collinear coefficient,
\begin{align}
 g_{\Delta,\ell}^{(\Delta_{12}, \Delta_{34})}(\zeta, \bar{\zeta})
 &\sim \zeta^{(\Delta - \ell)/2}\, k_{(\Delta + \ell)/2}^{(\Delta_{12}, \Delta_{34})}(\bar{\zeta}) , \notag\\
 k_h^{(\Delta_{12}, \Delta_{34})}(v)
 &= v^h\, {}_2F_1\!\left(h - \frac{\Delta_{12}}{2},\ h + \frac{\Delta_{34}}{2};\, 2h;\, v\right) .
 \label{eq:collinearBlockNorm}
\end{align}
Because Eq.~\eqref{eq:collinearBlockNorm} differs from the normalization of Ref.~\cite[Eq.~(1.9)]{DolanOsbornPartialWaves} by $(-1/2)^\ell$, the block coefficients are related to the dynamical OPE data by
\begin{equation}
 A_{\Delta,\ell}
 = \frac{(-1)^\ell}{2^\ell}
   \sum_{\mathcal{X}:\,\Delta_{\mathcal{X}}=\Delta,\,\ell_{\mathcal{X}}=\ell}
   \frac{\lambda_{12\mathcal{X}}\,\lambda_{34\mathcal{X}}}{N_{\mathcal{X}}} .
 \label{eq:ADeltaEll}
\end{equation}
In $d = 4$, the full two-variable block separates cleanly into an antisymmetric product of two one-variable kernels~\cite{DolanOsborn},
\begin{equation}
 g_{\tau + 2n + \ell, \ell}^{(\Delta_{12}, \Delta_{34})}(\zeta, \bar{\zeta})
 = \frac{\zeta \bar{\zeta}}{\bar{\zeta} - \zeta}
   \Bigl[
     k_{h_* + n - 1}(\zeta)\, k_{h_* + n + \ell}(\bar{\zeta})
   - k_{h_* + n - 1}(\bar{\zeta})\, k_{h_* + n + \ell}(\zeta)
   \Bigr] ,
 \label{eq:d4SeparatedBlock}
\end{equation}
where $h_* = \tau/2$ for a twist tower $\tau + 2n$ and we suppress the superscripts on $k_h$.

\paragraph{Blocks of the bare box and the one-shadow box.}
Dividing Eq.~\eqref{eq:positionBox} by $\mathcal{P}_x$ collapses the reduced four-point function of the bare parametric box to a single product of cross-ratio powers:
\begin{equation}
 \mathcal{G}_{\mathrm{box}}(\zeta, \bar{\zeta}) = u_x^{\tau/2}\, v_x^{-\chi_3} ,
 \qquad
 \tau = \chi_1 + \chi_3 = \frac{d}{2} + \nu .
 \label{eq:boxReducedG}
\end{equation}
The exact same reduced function $u_x^{\tau/2} v_x^{-\chi_3}$ is produced by the crossed Wick contraction of the ordered generalized-free correlator $\langle A(\xx_1) B(\xx_2) B(\xx_3) A(\xx_4) \rangle$ of distinct scalars $A, B$ of dimensions $\chi_1, \chi_3$, so the ordered box shares the exact mixed double-twist mean-field expansion of Refs.~\cite{KKSMFT,FitzpatrickKaplan,HPPS}. Notice also that under the Symanzik reflection~\eqref{eq:boxReflection}, $\tau = d/2 + \nu$ maps to $d - \tau = d/2 - \nu$, reversing the threshold exponent $\nu$ simultaneously.

Setting $h_* = \tau/2$ and defining the collinear kernel of the bare box by
\begin{equation}
 k_h(v) = v^h\, {}_2F_1(h + r_\chi,\ h + r_\chi;\, 2h;\, v) ,
 \qquad
 r_\chi = \frac{\chi_3 - \chi_1}{2} ,
 \label{eq:boxCollinearKernel}
\end{equation}
the collinear Casimir residue pairing with measure $v^{-2}(1-v)^{2 r_\chi}\dd v$ (which pairs $k_{h+\ell}$ with $k_{1-h-\ell}$ at $v=0$ with unit residue) expands $v^{h_*}(1-v)^{-\chi_3}$ in $k_{h_*+\ell}(v)$ and reduces by the Chu--Vandermonde identity to the exact leading-twist coefficients in \emph{any} dimension $d$:
\begin{equation}
 A_{0,\ell} = \frac{(\chi_1)_\ell\, (\chi_3)_\ell}{\ell!\, (\tau + \ell - 1)_\ell} ,
 \qquad \Delta_{\mathrm{exch}} = \tau + \ell .
 \label{eq:boxLeadingBlocks}
\end{equation}
In $d = 4$, stripping the common factor $\zeta\bar{\zeta}/(\bar{\zeta}-\zeta)$ from Eq.~\eqref{eq:boxReducedG} gives the antisymmetric product of $f_{h_*-1}$ and $f_{h_*}$, where $f_h(v) = v^h (1-v)^{-\chi_3}$. For non-even-integer $\tau$ (and by analytic continuation across even integers $\tau \ge 2$), expanding each one-variable factor separately yields
\begin{align}
 P_m &= A_{0,m} \quad (P_{-1} = 0) , \notag\\
 Q_m &= [v^m]\,(1 - v)^{-\chi_1}\,
        {}_2F_1(2 - h_* - m + r_\chi,\ 2 - h_* - m + r_\chi;\, 4 - 2h_* - 2m;\, v) ,
 \label{eq:boxPQ}
\end{align}
where $[v^m]$ extracts the coefficient of $v^m$ ($Q_0 = 1$), and antisymmetrization gives all higher-twist coefficients as a $2\times 2$ determinant:
\begin{equation}
 A_{n,\ell} = P_{n+\ell} Q_n - P_{n-1} Q_{n+\ell+1} ,
 \qquad n, \ell \ge 0 ,
 \qquad \Delta_{\mathrm{exch}} = \tau + 2n + \ell .
 \label{eq:boxDetBlocks}
\end{equation}
In $d = 4$, this determinant agrees identically with the closed mixed mean-field formula of Ref.~\cite[Eq.~(2.32)]{FitzpatrickKaplan},
\begin{equation}
 A_{n,\ell}
 = \frac{(\chi_1 - 1)_n\, (\chi_3 - 1)_n\, (\chi_1)_{n+\ell}\, (\chi_3)_{n+\ell}}
        {n!\,\ell!\,(\ell + 2)_n\,(\tau + n - 3)_n\,(\tau + 2n + \ell - 1)_\ell\,(\tau + n + \ell - 2)_n} .
 \label{eq:boxClosedMFT}
\end{equation}
For the unit-power box in $d = 4$ ($\chi_i = 1$, $\tau = 2$), every tower with $n \ge 2$ vanishes directly through $(\chi_1 - 1)_n(\chi_3 - 1)_n$, while at $n = 1$ this double zero in the numerator overwhelms the single denominator zero of $(\tau - 2)_1$ (whereas for $\tau = 2$ with $\chi_1 \neq \chi_3$, the $n = 1$ pole cancels the longitudinal-descendant pole of $k_0$, just as in Eq.~\eqref{eq:starAllBlocks} below). The unit-power box therefore leaves strictly twist-two exchange with
\begin{equation}
 A_{0,\ell} = \frac{(\ell!)^2}{(2\ell)!} ,
 \label{eq:unitBoxTwistTwo}
\end{equation}
in agreement with Ref.~\cite[Eq.~(4.22)]{Gillioz}, whereas for generic propagator powers ($\chi_1, \chi_3 \neq 1$) the higher-twist towers $n \ge 1$ in Eq.~\eqref{eq:boxClosedMFT} are nonvanishing and can take either sign according to $(\chi_1 - 1)_n(\chi_3 - 1)_n$.

For the one-shadow product~\eqref{eq:oneShadowPos}, factoring out $\mathcal{P}_x$ with the shadowed physical dimension $\Delta_1 = \Delta_3$ leaves the \emph{exact same} reduced function $u_x^{\tau/2} v_x^{-\chi_3}$, so the lowest twist $\tau = \chi_1 + \chi_3$ is preserved, while the pair difference shifts only the first upper parameter of the collinear kernel:
\begin{align}
 \tilde{e} &= \frac{d}{2} - \chi_2 = \chi_1 - \eta_1 , \qquad
 \tilde{a} = r_\chi + \eta_1 , \qquad
 \tilde{b} = r_\chi , \notag\\
 k_h^{(1)}(v) &= v^h\, {}_2F_1(h + \tilde{a},\ h + \tilde{b};\, 2h;\, v) .
 \label{eq:oneShadowKernels}
\end{align}
Repeating the residue pairing with measure $v^{-2}(1-v)^{\tilde{a}+\tilde{b}}\dd v$ replaces $(\chi_1)_\ell$ by $(\tilde{e})_\ell$,
\begin{equation}
 A_{0,\ell}^{(1)} = \frac{(\tilde{e})_\ell\, (\chi_3)_\ell}{\ell!\, (\tau + \ell - 1)_\ell} ,
 \label{eq:oneShadowLeading}
\end{equation}
and for non-even-integer $\tau$ (continued analytically across even $\tau \ge 2$) the $d = 4$ determinant~\eqref{eq:boxDetBlocks} continues to hold with $P_m^{(1)} = A_{0,m}^{(1)}$ and
\begin{equation}
 Q_m^{(1)} = [v^m]\, (1 - v)^{-\tilde{e}}\,
             {}_2F_1(2 - h_* - m + \tilde{a},\ 2 - h_* - m + \tilde{b};\, 4 - 2h_* - 2m;\, v) .
 \label{eq:oneShadowQ}
\end{equation}

\paragraph{Blocks and Mellin poles of the two-shadow dressed star (Ref.~\cite{CM} at general $\nu$).}
For the dressed conformal star~\eqref{eq:twoShadowStar}, the four star exponents $a_i$ sum to $d$, so the bare four-leg star integral
\begin{equation}
 \mathcal{J}_a^{(d)}(\xx_i)
 = \int_{\mathbb{R}^d} \frac{\dd^d \xx_0}{\prod_{i=1}^{4} (x_{i0}^2)^{a_i}}
 \label{eq:bareStarDef}
\end{equation}
is itself an auxiliary scalar shadow partial wave of exchanged dimensions $\rho \in \{\delta, d - \delta\}$, where $\delta = a_3 + a_4$. By the same star--triangle reduction as Eq.~\eqref{eq:powerBlockDecomp}, its two auxiliary scalar block coefficients are
\begin{equation}
 C_\delta = \mathcal{S}(a_1, a_2, \delta) , \qquad
 C_{d-\delta} = \mathcal{S}(d - \delta, a_3, a_4) .
 \label{eq:starAuxCoeffs}
\end{equation}
Dividing Eq.~\eqref{eq:twoShadowStar} by the physical prefactor $\mathcal{P}_x$ with dimensions $(\Delta_x, \Delta_y, \Delta_x, \Delta_y)$ shows that the external dressing factors $(x_{14}^2)^{-e}(x_{34}^2)^{-(e-\nu)}$ convert the auxiliary partial wave into
\begin{equation}
 \mathcal{G}_{\nu}^{(2)}(u_x, v_x)
 = u_x^{e/2}\Bigl(C_\delta\, g_{\delta, 0}^{(a)} + C_{d-\delta}\, g_{d-\delta, 0}^{(a)}\Bigr) ,
 \label{eq:starReducedG}
\end{equation}
where the superscript $(a)$ indicates auxiliary external dimensions $a_i$ (whose pair differences are $\delta_{xy} - e$ and $\delta_{xy} + e$, whereas both physical pair differences equal $\delta_{xy}$). Multiplication by $u_x^{e/2}$ shifts the two starting twists to
\begin{equation}
 \tau_1 = \delta + e = \frac{d}{2} + \nu , \qquad
 \tau_2 = d - \delta + e = \Delta_x + \Delta_y .
 \label{eq:twoTwistFamilies}
\end{equation}
Converting the auxiliary collinear kernel $k_h^{(a)}(v)$ to the physical kernel
\begin{equation}
 k_h(v) = v^h\, {}_2F_1\!\left(h - \frac{\delta_{xy}}{2},\ h + \frac{\delta_{xy}}{2};\, 2h;\, v\right)
 \label{eq:physCollinearKernel}
\end{equation}
via the Chu--Vandermonde residue pairing with measure $v^{-2}\dd v$ gives the exact kernel expansion
\begin{align}
 v^{e/2} k_h^{(a)}(v)
 &= \sum_{m \ge 0} L_m(h)\, k_{h + e/2 + m}(v) , \notag\\
 L_m(h)
 &= \frac{(h + e/2 - \delta_{xy}/2)_m\, (h + e/2 + \delta_{xy}/2)_m\, (e)_m}
         {m!\, (2h)_m\, (2h + e + m - 1)_m} .
 \label{eq:kernelConversion}
\end{align}
In arbitrary dimension $d$, the leading-twist spin-$\ell$ coefficient in family $\rho \in \{\delta, d-\delta\}$ is $C_\rho L_\ell(\rho/2)$ (with $\Delta_{\mathrm{exch}} = \rho + e + \ell$). In $d = 4$, acting with $u_x^{e/2}$ on both kernels in Eq.~\eqref{eq:d4SeparatedBlock} produces every higher-twist coefficient:
\begin{equation}
 A_{n,\ell}^{[\rho]}
 = C_\rho \Bigl[
     L_{n+\ell}\!\left(\frac{\rho}{2}\right) L_n\!\left(\frac{\rho}{2} - 1\right)
   - L_{n-1}\!\left(\frac{\rho}{2}\right) L_{n+\ell+1}\!\left(\frac{\rho}{2} - 1\right)
   \Bigr] ,
 \label{eq:starAllBlocks}
\end{equation}
with $\Delta_{\mathrm{exch}} = \rho + e + 2n + \ell$ and $L_{-1} = 0$ (away from the auxiliary shadow resonance $\delta = d/2$). At $\nu \to 0$ in $d = 4$, the first family approaches twist two ($\tau_1 \to 2$); when $\Delta_x \neq \Delta_y$ (nonresonant $\delta$) and $\ell \ge 1$, the longitudinal-descendant pole of $k_{\tau_1/2 - 1}$ cancels against the corresponding $n = 1$ pole in Eq.~\eqref{eq:starAllBlocks} before taking the limit, whereas for equal dimensions $\Delta_x = \Delta_y = \Delta$ ($1 < \Delta < 2$, with $L_1(\delta/2 - 1) = O(\nu) \to 0$ likewise evaluated via the $\nu \to 0$ limit) the pole vanishes and the first family contains only twist two, with normalized spin-two coefficient
\begin{equation}
 \frac{A_{0,2}^{[\delta]}}{C_\delta}
 = \frac{e(e + 1)}{6(2 - e)(3 - e)} ,
 \qquad e = \Delta - 1 .
 \label{eq:starSpinTwo}
\end{equation}

Symanzik's Mellin representation~\cite{Symanzik,PenedonesMellin,FitzpatrickKaplan} accounts directly for these two twist families and clarifies the origin of the logarithms analyzed in Sec.~\ref{sec:crossing}. Writing $X_{ij} = x_{ij}^2$, any conformal star $\mathcal{J}_a^{(d)}$ dressed by external edge factors carries physical weights
\begin{equation}
 \Delta_i = a_i + \sum_{j \neq i} b_{ij} ,
 \qquad \sum_{i=1}^{4} a_i = d ,
 \label{eq:dressedWeights}
\end{equation}
and admits the exact Mellin amplitude representation
\begin{align}
 \left(\prod_{1 \le i < j \le 4} X_{ij}^{-b_{ij}}\right) \mathcal{J}_a^{(d)}
 &= \int [\dd\delta]\, \mathcal{M}_b(\delta)
    \prod_{1 \le i < j \le 4} \Gamma(\delta_{ij})\, X_{ij}^{-\delta_{ij}} ,
 \qquad \sum_{j \neq i} \delta_{ij} = \Delta_i , \notag\\
 \mathcal{M}_b(\delta)
 &= \frac{\pi^{d/2}}{\prod_{i=1}^4 \Gamma(a_i)}
    \prod_{1 \le i < j \le 4} \frac{\Gamma(\delta_{ij} - b_{ij})}{\Gamma(\delta_{ij})} .
 \label{eq:symanzikMellin}
\end{align}
Here the contour measure is
\begin{equation}
 [\dd\delta] = \frac{\dd\delta_{12}\,\dd\delta_{13}}{(2\pi\mathrm{i})^2} ,
 \qquad \operatorname{Re}(\delta_{ij} - b_{ij}) > 0 ,
 \label{eq:mellinMeasure}
\end{equation}
with the remaining four entries determined by the row sums. For the dressed star~\eqref{eq:twoShadowStar}, the only nonzero dressings are $b_{14} = e$ and $b_{34} = e - \nu$. Defining the $12$-channel Mellin variable
\begin{equation}
 \mathfrak{s} = \Delta_1 + \Delta_2 - 2\delta_{12} = \Delta_3 + \Delta_4 - 2\delta_{34} ,
 \qquad \Sigma = \Delta_x + \Delta_y ,
 \label{eq:mellinChannelVar}
\end{equation}
the two Gamma factors in the full Mellin integrand~\eqref{eq:symanzikMellin} controlling the $12$-channel powers of $u_x$ are simply
\begin{equation}
 \Gamma\!\left(\frac{\Sigma - \mathfrak{s}}{2}\right)
 \Gamma\!\left(\frac{d/2 + \nu - \mathfrak{s}}{2}\right) .
 \label{eq:mellinTwoSequences}
\end{equation}
Their two right-hand sequences of simple poles generate precisely the two twist towers $u_x^{(\Sigma + 2n)/2}$ and $u_x^{(d/2 + \nu + 2n)/2}$ of Eq.~\eqref{eq:twoTwistFamilies} (while the $23$ channel yields $\Sigma$ and $d/2 - \nu$).

\paragraph{First-order generalized-free and Checkerboard fishnet realizations.}
The dressed conformal star~\eqref{eq:twoShadowStar} with $\nu \neq 0$ arises directly at first order in two explicit field-theoretic settings.

In a product of generalized free theories, introduce four independent scalars $\varphi_i$ of dimensions $a_i$ summing to $d$ and two spectator fields $B_{14}, B_{34}$ of dimensions $e$ and $e - \nu$, perturbed by the classically marginal interaction
\begin{equation}
 S_{\mathrm{int}} = g \int_{\mathbb{R}^d} \dd^d\xx_0\, :\!\varphi_1 \varphi_2 \varphi_3 \varphi_4\!:(\xx_0) .
 \label{eq:gftInteraction}
\end{equation}
For the four composite insertions $:\!\varphi_1 B_{14}\!:$, $\varphi_2$, $:\!\varphi_3 B_{34}\!:$, and $:\!\varphi_4 B_{14} B_{34}\!:$, the first-order correlator reproduces Eq.~\eqref{eq:twoShadowStar} directly. Notice from Eqs.~\eqref{eq:twoShadowParams} and~\eqref{eq:twoShadowAi} that the field exponents obey the exact sum rules
\begin{equation}
 (e - \nu) + a_1 + a_4 = \frac{d}{2} - \nu ,
 \qquad
 e + a_3 + a_4 = \frac{d}{2} + \nu .
 \label{eq:gftExponentSum}
\end{equation}
Requiring all six generalized-free scalars to lie at or above the scalar unitarity bound $(d - 2)/2$ therefore enforces $|\nu| \le 3 - d$: in continuous dimension $2 < d < 3$ all six factors can be chosen strictly above $(d - 2)/2$ for $|\nu| < 3 - d$, at $d = 3$ and $\nu = 0$ (with $\Delta_x = \Delta_y = 1$) all six fields saturate the canonical free-scalar dimension $1/2$, and for every integer dimension $d \ge 3$ at $\nu \neq 0$ (as well as all $d \ge 4$) at least one factor is necessarily a nonunitary generalized-free scalar.

One can also eliminate external spectators altogether by realizing Eq.~\eqref{eq:twoShadowStar} within the nonunitary Checkerboard fishnet CFT~\cite{Checkerboard}. Let $Z_j, \bar{Z}_j$ ($j = 1,\dots,4$) be the four complex $N\times N$ adjoint matrix fields of the Checkerboard model, retaining the single chiral marginal interaction
\begin{equation}
 \mathcal{L}_{\mathrm{int}} = -N g\,\operatorname{tr}(Z_1 Z_2 \bar{Z}_3 \bar{Z}_4) ,
 \label{eq:checkerVertex}
\end{equation}
with $g = \xi_2^2$ and $\xi_1 = 0$ in the conventions of Ref.~\cite{Checkerboard}, and assign propagator dimensions $(a_3, a_4, a_1, a_2)$ to $(Z_1, Z_2, Z_3, Z_4)$. On the one-parameter locus
\begin{equation}
 0 < \nu < \frac{d}{4} , \qquad
 \Delta_x = \frac{d + 2\nu}{3} , \qquad
 \Delta_y = \frac{d}{2} - \nu ,
 \label{eq:checkerLocus}
\end{equation}
the star exponents and dressing weights align identically:
\begin{align}
 (a_1, a_2, a_3, a_4)
 &= \left(\frac{d/2 + \nu}{3},\ \frac{d}{2} - \nu,\ \frac{d/2 + 4\nu}{3},\ \frac{d/2 - 2\nu}{3}\right) , \notag\\
 e &= a_1 , \qquad e - \nu = a_4 ,
 \label{eq:checkerExponents}
\end{align}
with every $a_i \in (0, d/2)$ and all cyclic adjacent propagator sums $a_i + a_{i+1} \neq d/2$ (specifically $a_3 + a_4 = (d + 2\nu)/3 < d/2$ on $0 < \nu < d/4$), avoiding double-trace resonances~\cite[Eq.~(2.3)]{Checkerboard} (a concrete $d = 4$ example is $(\Delta_x,\Delta_y;\nu) = (3/2, 7/4; 1/4)$). Now evaluate the normalized single trace of four grouped matrix insertions at separated points~\cite[Eq.~(5.1)]{Checkerboard},
\begin{equation}
 \mathcal{C}_{\mathrm{CB}}
 = \frac{1}{N}\left\langle\operatorname{tr}\!\left[
     \bigl(Z_3^2\bigr)(\xx_1)\,
     \bigl(\bar{Z}_3 \bar{Z}_2^2\bigr)(\xx_4)\,
     \bigl(Z_2 \bar{Z}_1\bigr)(\xx_3)\,
     Z_4(\xx_2)
   \right]\right\rangle .
 \label{eq:checkerTrace}
\end{equation}
Because the trace contains one more $\bar{Z}_1$ than $Z_1$ while the chiral vertex contains one $Z_1$ and no $\bar{Z}_1$ (with the Hermitian-conjugate vertex omitted), exact $U(1)^4$ species-number conservation fixes the interaction count to \emph{strictly one} vertex to all loop orders ($V = 1$, forbidding self-energy and ladder corrections alike). Of the $2\times 2 = 4$ Wick pairings among identical letters, tracking the 't~Hooft double-line matrix indices in the $U(N)$ basis (agreeing identically with traceless $SU(N)$ at leading planar order $N \to \infty$, up to subleading $1/N^2$ trace subtractions) shows that one contraction forms $L = 6$ closed color-index loops (planar genus zero, $O(N^0)$), whereas two singly crossed contractions have $L = 4$ ($O(N^{-2})$) and one doubly crossed contraction has $L = 2$ ($O(N^{-4})$). The unique planar diagram contracts adjacent pairs $Z_3(\xx_1)$--$\bar{Z}_3(\xx_4)$ and $\bar{Z}_2(\xx_4)$--$Z_2(\xx_3)$, supplying $(x_{14}^2)^{-a_1}(x_{34}^2)^{-a_4}$, while connecting the remaining four letters to $\xx_0$ in reverse cyclic order. With propagator normalizations $\mathcal{D}_j$~\cite[Eq.~(2.5)]{Checkerboard}, the exact all-loop planar value of Eq.~\eqref{eq:checkerTrace} is
\begin{equation}
 \mathcal{C}_{\mathrm{CB}}^{\mathrm{planar}}
 = g\,\mathcal{D}_1 \mathcal{D}_2^2 \mathcal{D}_3^2 \mathcal{D}_4\,\Phi_{\nu}^{(2)} ,
 \label{eq:checkerValue}
\end{equation}
providing a single-diagram realization of an unequal-channel ($\nu \neq 0$) DCC solution.

Having established both the momentum-space classification of Secs.~\ref{sec:appell}--\ref{sec:tripleK} and the position-space shadow ladder of the present section, we summarize all six local parity-even DCC solution families in Table~\ref{tab:classification} before turning to their crossing and unitary OPE properties.

\begin{table}[t]
\centering
\small
\caption{Summary of local parity-even DCC four-point solution families at fixed cyclic ordering $(1,2,3,4)$ and definite dual scaling weights in $d > 2$, organized by the mixed channel operator $H = (\Theta - n_s)(\Theta - n_t)$ of Eq.~\eqref{eq:mixedChannel} and the position-space shadow ladder (explicit momentum-space formulas are collected in Appendix~\ref{app:summary}).}
\label{tab:classification}
\vspace{0.35em}
\begin{tabular}{@{}>{\raggedright\arraybackslash}p{2.4cm}>{\raggedright\arraybackslash}p{2.8cm}>{\raggedright\arraybackslash}p{3.0cm}>{\raggedright\arraybackslash}p{2.65cm}>{\raggedright\arraybackslash}p{2.15cm}@{}}
\toprule
\textbf{Sector / Family} & \textbf{Dimension Constraint} & \textbf{Momentum Space} & \textbf{Position Space} & \textbf{Free Params} \\
\midrule
Appell / Triple-$K$ ($0$ shadows, $HF\neq 0$) &
$\Delta_1+\Delta_3=d$, $\Delta_2+\Delta_4=d$ &
Conformal box $B_h(\yy_i)$, triple-$K$ with index $\nu$ &
Cyclic $4$-edge product (mixed double-twist MFT) &
$\Delta_3,\Delta_4,\nu$ (3 dims/deform.) \\[0.35em]
Appell / Triple-$K$ ($1$ shadow, $HF\neq 0$) &
One opposite pair equal, one adds to $d$ &
$(p_1^2)^{\Delta_3-d/2}\times$ box, triple-$K$ with index $\nu$ &
$5$-factor product via star--triangle &
$\Delta_3,\Delta_4,\nu$ \\[0.35em]
Appell / Triple-$K$ ($2$ shadows, $HF\neq 0$) &
$\Delta_1=\Delta_3=\Delta_x$, $\Delta_2=\Delta_4=\Delta_y$ &
Ref.~\cite{CM} extended to $\nu\neq 0$ ($(s/t)^\nu K_\nu$ replaces $K_0$) &
Dressed $4$-point star; Checkerboard diagram &
$\Delta_x,\Delta_y,\nu$ (Ref.~\cite{CM}: $\nu=0$) \\[0.35em]
Channel power ($HF=0$, $m_s$ or $m_t\neq 0$) &
$\widehat\Delta_1+\widehat\Delta_2=\widehat\Delta_3+\widehat\Delta_4$ (plus $|\nu|=d/2$ or $\Delta_{\mathrm{opp}}\in\{0,d\}$ pairs) &
$\prod_i(p_i^2)^{\eta_i}(s^2)^{m_s}$ (or $t$-channel / $2$-term) &
Scalar shadow partial wave ($g_{D_s,0}$ and $g_{d-D_s,0}$) &
$3$ independent $\Delta_i$ \\[0.35em]
Channel-free powers ($HF=0$, $m_s=m_t=0$) &
$\sum_i\widehat\Delta_i = 3d$ (extremal; asym.\ star) &
$\prod_{i=1}^3(p_i^2)^{\Delta_i-d/2}$ or $\prod_{i=1}^4(p_i^2)^{\Delta_i-d/2}$ &
$\prod_{i=1}^3(x_{i4}^2)^{-\Delta_i}$ or $4$-leg conformal star &
$3$ independent $\Delta_i$ \\[0.35em]
Radial logarithms ($HF=0$, repeated roots) &
$\Delta_{1,3}=d/2$, $\Delta_{2,4}\in\{0,d\}$ (or $13\leftrightarrow 24$); or all $\Delta_i=d/2$ &
$F = y^b\log x$, $x^a\log y$; or $\Phi \propto (t^2)^{-d/2}\log(x/y)$ &
Logarithmic limits of $2$-term power families &
Discrete loci \\
\bottomrule
\end{tabular}
\end{table}

\section{Crossing Symmetry and Unitary OPE Obstructions}
\label{sec:crossing}

The dual conformal Ward identities~\eqref{eq:dualCWIs} are formulated at a fixed cyclic ordering $(1,2,3,4)$ of the four external momenta. When the four external primaries are identical scalars of dimension $\Delta$, a physical four-point function must also be completely Bose symmetric under all permutations $S_4$ of the external labels, and in a unitary CFT with a discrete spectrum its OPE must admit a convergent radial expansion in pure powers of the cross ratios~\cite{OPEConvergence}. We now establish three sharp obstructions showing why neither a single fixed dual action, nor an isolated ordered triple-$K$ kernel, nor permutation sums and their superpositions over $\nu$ can by themselves furnish an exact correlator of a discrete unitary CFT.

\subsection{Bose symmetry under a single fixed dual action}
\label{sec:fixedBose}

Suppose first that a smooth parity-even reduced four-point amplitude $\Phi$ of four identical scalars in $d > 2$ possesses full $S_4$ Bose symmetry while transforming covariantly under \emph{one single fixed} dual conformal action~\eqref{eq:dualInversion}. We show that this requirement collapses the entire solution space to just two elementary expressions: a constant contact term and a symmetric conformal star.

Let $R$ denote the cyclic shift acting on the ordered dual tuple $Y = (\yy_1, \yy_2, \yy_3, \yy_4)$ by
\begin{equation}
 R(\yy_1, \yy_2, \yy_3, \yy_4) = (\yy_2, \yy_3, \yy_4, \yy_1) .
 \label{eq:cyclicShift}
\end{equation}
Because $R$ induces the corresponding cyclic permutation of the momenta $\pp_i = \yy_i - \yy_{i+1}$, Bose symmetry gives $\Phi(RY) = \Phi(Y)$. Let $I$ denote coordinatewise dual inversion, $I(\yy_i) = \yy_i / y_i^2$, which commutes with $R$. Pick a generic tuple $Y$ where $\Phi(Y) \neq 0$, and shift all four vertices by a common translation $\bm{a} \in \mathbb{R}^d$, setting $\bm{Y}_i = \yy_i + \bm{a}$. Translation leaves every momentum difference unchanged, so $\Phi(\bm{Y}_i) = \Phi(Y) \neq 0$. Applying the dual inversion law~\eqref{eq:dualInversion} to both $Y + \bm{a}$ and $R(Y + \bm{a})$ yields
\begin{align}
 \Phi\bigl(I(Y + \bm{a})\bigr)
 &= \left[\prod_{i=1}^{4} |\bm{Y}_i|^{2 w_i}\right] \Phi(Y) , \notag\\
 \Phi\bigl(I R(Y + \bm{a})\bigr)
 &= \left[\prod_{i=1}^{4} |\bm{Y}_{i+1}|^{2 w_i}\right] \Phi(RY)
  = \left[\prod_{i=1}^{4} |\bm{Y}_i|^{2 w_{i-1}}\right] \Phi(Y) .
 \label{eq:inversionCyclic}
\end{align}
Since $I R = R I$ and $\Phi$ is cyclically invariant, the two left-hand sides agree identically. Canceling the nonzero factor $\Phi(Y)$ forces the ratio of the two products to equal unity for all generic translations $\bm{a}$:
\begin{equation}
 \prod_{i=1}^{4} |\yy_i + \bm{a}|^{2(w_i - w_{i-1})} = 1 .
 \label{eq:weightEqualityRatio}
\end{equation}
Fixing any index $j$ and letting $\bm{a} = -\yy_j + \epsilon\,\bm{e}$ approach $-\yy_j$ along a generic unit vector $\bm{e}$ ($\epsilon \to 0^+$), every factor with $i \neq j$ tends to a finite nonzero limit while the $j$-th factor behaves as $\epsilon^{2(w_j - w_{j-1})}$. This can remain finite and nonzero only if $w_j = w_{j-1}$. Repeating the argument for each $j$ forces all four dual weights to coincide, $w_1 = w_2 = w_3 = w_4$. By the dictionary~\eqref{eq:exponentsFromW} and Eq.~\eqref{eq:dilatationDictionary}, this immediately enforces
\begin{equation}
 \lambda_1 = \lambda_2 = 0 , \qquad
 n_s = n_t = n \equiv \Delta - \frac{3d}{4} .
 \label{eq:fixedBoseExponents}
\end{equation}

Now introduce the squared invariants
\begin{equation}
 A_i = p_i^2 , \qquad
 Q = \sum_{i=1}^{4} A_i , \qquad
 S = s^2 , \qquad
 T = t^2 , \qquad
 U = (\pp_1 + \pp_3)^2 = Q - S - T .
 \label{eq:boseInvariants}
\end{equation}
With Eq.~\eqref{eq:fixedBoseExponents}, at fixed external squares $A_i$ the ansatz depends on the channel variables solely through the product $ST$:
\begin{equation}
 \Phi = (ST)^n\, F\!\left(\frac{A_1 A_3}{ST},\ \frac{A_2 A_4}{ST}\right) .
 \label{eq:boseSTansatz}
\end{equation}
Consider the transposition $1 \leftrightarrow 2$, which preserves $S$, exchanges $A_1 \leftrightarrow A_2$, and exchanges $T \leftrightarrow U$. Bose symmetry therefore equates a function of $ST$ to a function of $SU$ (with $A_1, A_2$ swapped). Computing the Jacobian of the pair $(ST, SU)$ with respect to $(S, T)$ at fixed $A_i$ gives
\begin{equation}
 \frac{\partial(ST, SU)}{\partial(S, T)}
 = \det\begin{pmatrix} T & S \\ Q - 2S - T & -S \end{pmatrix}
 = S(2S - Q) .
 \label{eq:channelJacobian}
\end{equation}
In $d > 2$, $(S, T)$ vary independently across the convex, connected fixed-$A_i$ slice of the positive-definite Euclidean Gram domain (within which the locus $S(2S - Q) = 0$ is nowhere dense), so $ST$ and $SU$ vary independently and $\Phi$ must be completely independent of the channels $S$ and $T$.

Channel independence implies $\Theta F = n F$, so $\Phi$ must take the form
\begin{equation}
 \Phi = (A_1 A_2 A_3 A_4)^{n/2}\, f\!\left(\frac{A_1 A_3}{A_2 A_4}\right) .
 \label{eq:channelIndepPhi}
\end{equation}
Under the same transposition $1 \leftrightarrow 2$, the ratio $A_1 A_3/(A_2 A_4)$ maps to $A_2 A_3/(A_1 A_4)$, which varies independently as $A_1$ and $A_2$ vary; hence $f$ must be constant. Setting $\eta = n/2$, the radial Ward equations~\eqref{eq:jointSystem} reduce to $\eta(\eta + d/2 - \Delta) = 0$, leaving strictly two nonzero solutions up to overall normalization:
\begin{equation}
 \Phi = 1 \qquad \left(\Delta = \frac{3d}{4}\right) ,
 \qquad\qquad
 \Phi = \prod_{i=1}^{4} (p_i^2)^{-d/4} \qquad \left(\Delta = \frac{d}{4}\right) .
 \label{eq:fixedActionCollapse}
\end{equation}

The first solution in Eq.~\eqref{eq:fixedActionCollapse} is an ultralocal contact term in ordinary position space. The second Fourier-transforms to the symmetric conformal star,
\begin{equation}
 \Phi_{\mathrm{sym}}(\xx_i)
 = \int_{\mathbb{R}^d} \frac{\dd^d \xx_0}{\prod_{i=1}^{4} (x_{i0}^2)^{d/4}} ,
 \label{eq:symStarPos}
\end{equation}
which converges absolutely at distinct Euclidean points. In the short-distance limit $\xx_1 \to \xx_2$, however, inside the spherical annulus
\begin{equation}
 |x_{12}| \ll |\xx_0 - \xx_2| \ll \min(|x_{23}|, |x_{24}|) ,
 \label{eq:annulusRegion}
\end{equation}
the two near-leg kernels merge into $|\xx_0 - \xx_2|^{-d}$. Integrating over solid angles and the radial coordinate yields a leading logarithm $-\log|x_{12}|$, which translates into $-(\log u_x)/2$ and produces in the reduced four-point function (unit star normalization) the exact logarithmic singularity
\begin{equation}
 \mathcal{G}_{\mathrm{star}}(u_x, v_x)
 \sim -\frac{\pi^{d/2}}{\Gamma(d/2)}\, u_x^{d/4} \log u_x
 \qquad (u_x \to 0,\ v_x \to 1) .
 \label{eq:starAnnulusLog}
\end{equation}
Because an exact discrete unitary OPE in radial quantization expands convergently in pure radial powers $u_x^{\Delta_{\mathcal{X}}/2}$ of eigenstates of the self-adjoint dilatation operator~\cite{OPEConvergence}, and the standard disconnected Wick contractions contribute only pure powers of $(u_x, v_x)$, no nonzero conformal-star coefficient can be reconciled with a discrete unitary OPE for the regular connected sector (distributional terms supported at exceptional momenta beyond standard disconnected pairings lie outside this smooth-amplitude analysis).

\subsection{Twist bounds and the permutation-sum logarithm}
\label{sec:twistAndPermLog}

Even before imposing full Bose symmetry, the ordered dressed-star OPE of Sec.~\ref{sec:blocksAndMellin} provides an immediate unitarity test on any isolated ordered triple-$K$ solution. Cyclically relabeling the external legs exchanges the $12$ and $23$ channels while reversing $\nu \mapsto -\nu$. According to Eqs.~\eqref{eq:twoTwistFamilies} and~\eqref{eq:kernelConversion}, the first exchanged family starts at twist $d/2 + \nu$ in the $12$ channel and $d/2 - \nu$ in the $23$ channel, with nonzero coefficients at arbitrarily high spin $\ell$ at generic parameters. In a unitary CFT, every primary of spin $\ell \ge 1$ must satisfy the unitarity bound $\Delta_{\mathrm{exch}} \ge d - 2 + \ell$, i.e.\ twist at least $d - 2$. Demanding this bound simultaneously in both adjacent channels requires
\begin{equation}
 \frac{d}{2} - |\nu| \ge d - 2
 \qquad \Longleftrightarrow \qquad
 |\nu| \le 2 - \frac{d}{2} .
 \label{eq:twistUnitarityBound}
\end{equation}
Equation~\eqref{eq:twistUnitarityBound} immediately excludes generic isolated ordered solutions for all $d > 4$, as well as every generic $\nu \neq 0$ branch in $d = 4$. At $d = 4$ and $\nu = 0$, the spinful operators of the first family saturate the unitarity bound ($\tau_1 = 2$) and must be conserved higher-spin currents; conservation of their separated-point three-point structures then enforces $\Delta_x = \Delta_y$ whenever their OPE coefficients are nonzero~\cite{Gillioz}.

Consider next the Bose-symmetric permutation sum~\eqref{eq:permSum} of Ref.~\cite{CM} for four identical external scalars of dimension $\Delta$, in which each summand carries the dual coordinates of its own cyclic ordering. Expanding all three terms of Eq.~\eqref{eq:permSum} in the same $12$ channel, one sees that in two of the three cyclic orderings points $1$ and $2$ sit adjacent along an edge of the dual quadrilateral; those two contributions differ solely by exchanging legs $1 \leftrightarrow 2$, so their sum multiplies the adjacent-order block coefficients by $1 + (-1)^\ell$, retaining only even spins.

In the third, \emph{opposite} ordering, points $1$ and $2$ sit across a diagonal of the dual quadrilateral. Permuting the dressed star~\eqref{eq:twoShadowStar} at $\nu = 0$ accordingly gives auxiliary star exponents and dressing weight
\begin{equation}
 a' = \left(\frac{d}{4},\ \frac{d}{4},\ \Delta,\ \frac{d}{2} - \Delta\right) ,
 \qquad
 e = \Delta - \frac{d}{4} ,
 \qquad
 b_{14} = b_{24} = e ,
 \label{eq:oppOrderParams}
\end{equation}
shifting the reduced partial wave by $u_x^e$. Because both auxiliary pair sums now equal $d/2$ ($a_1' + a_2' = a_3' + a_4' = d/2$), the auxiliary scalar block $g_{\delta,0}^{(a')}$ and its shadow $g_{d-\delta,0}^{(a')}$ \emph{coalesce} at $\rho = d/2$. In the Mellin integrand~\eqref{eq:symanzikMellin}, the two $12$-channel Gamma factors~\eqref{eq:mellinTwoSequences} both become $\Gamma(\Delta - \mathfrak{s}/2)$, colliding into a \emph{double pole} $\Gamma(\delta_{12})^2$ at $\delta_{12} = \delta_{34} = 0$.

To evaluate the coalesced combination explicitly, split the auxiliary dimensions by adding $\epsilon/2$ to $a_1', a_2'$ and subtracting $\epsilon/2$ from $a_3', a_4'$ (preserving the pair differences), whereupon the two star--triangle coefficients~\eqref{eq:starAuxCoeffs} develop opposite simple poles in $\epsilon$. Taking $\epsilon \to 0$ yields the finite reduced contribution
\begin{equation}
 \mathcal{G}_{\mathrm{opp}}(u_x, v_x)
 = \frac{\pi^{d/2}}{\Gamma(d/2)}\, u_x^e
   \left[
     L_*\, g_{d/2, 0}^{(a')}
     - 2 \left.\frac{\partial}{\partial\rho}\, g_{\rho, 0}^{(a')}\right|_{\rho = d/2}
   \right] ,
 \label{eq:GoppExact}
\end{equation}
where $L_*$ is expressed in terms of the digamma function $\psi$,
\begin{equation}
 L_* = 2\psi(1) + 2\psi\!\left(\frac{d}{2}\right)
       - 2\psi\!\left(\frac{d}{4}\right)
       - \psi(\Delta) - \psi\!\left(\frac{d}{2} - \Delta\right) .
 \label{eq:LstarDef}
\end{equation}
Differentiating the leading radial power of the auxiliary block brings down a logarithm of $u_x$, so in the OPE limit $u_x \to 0$, $v_x \to 1$ we obtain an uncancelled logarithmic term throughout the generic strip $d/4 < \Delta < d/2$:
\begin{equation}
 \mathcal{G}_{\mathrm{opp}}(u_x, v_x)
 \sim -\frac{\pi^{d/2}}{\Gamma(d/2)}\, u_x^\Delta \log u_x
 \qquad (u_x \to 0,\ v_x \to 1) .
 \label{eq:GoppLeadingLog}
\end{equation}
This coefficient is verified both directly from the annulus integral (where the two near-leg kernels combine as $|\xx_0 - \xx_2|^{-d}$) and from the first Barnes lemma applied to the Mellin double pole of Eq.~\eqref{eq:symanzikMellin} at $v_x = 1$:
\begin{align}
 &\int \frac{\dd\delta_{13}}{2\pi\mathrm{i}}\,
  \Gamma(\delta_{13})\,\Gamma\!\left(\delta_{13} + \frac{d}{4} - \Delta\right)
  \Gamma\!\left(\frac{d}{4} - \delta_{13}\right)
  \Gamma(\Delta - \delta_{13}) \notag\\
 &\hspace{4em}
  = \frac{\Gamma(d/4)^2\,\Gamma(\Delta)\,\Gamma(d/2 - \Delta)}{\Gamma(d/2)} .
 \label{eq:firstBarnesCheck}
\end{align}
Multiplying Eq.~\eqref{eq:firstBarnesCheck} by the Mellin prefactor of Eq.~\eqref{eq:symanzikMellin} reproduces $-\pi^{d/2}/\Gamma(d/2)$ identically, and setting $\Delta = d/4$ removes the dressing and reproduces Eq.~\eqref{eq:starAnnulusLog} as well, unifying both logarithms as a single Mellin pole-collision mechanism. As an explicit closed-form example, in $d = 4$ at $\Delta = 3/2$ one has $L_* = 4\log 2$, and Gauss's quadratic transformation evaluates Eq.~\eqref{eq:GoppExact} along the Euclidean diagonal $\bar{\zeta} = \zeta$ ($u_x = \zeta^2$) in elementary form:
\begin{equation}
 \mathcal{G}_{\mathrm{opp}}\!\bigl(\zeta^2, (1 - \zeta)^2\bigr)
 = -\frac{\pi^2 \zeta^3}{(1 - \zeta)^{3/2}}
   \Bigl[2\log\zeta - 4\log\!\bigl(1 + \sqrt{1 - \zeta}\bigr)\Bigr] ,
 \label{eq:GoppDiagonalClosed}
\end{equation}
whose small-$\zeta$ expansion directly reproduces $-\pi^2 u_x^{3/2}(\log u_x - 4\log 2)$.

In $d = 4$ physical blocks, converting $u_x^e g_{\rho,0}^{(a')}$ replaces $L_m(h)$ in Eq.~\eqref{eq:starAllBlocks} (with shifted exchanged dimension $\Delta_{\mathrm{exch}} = \rho + 2e + 2n + \ell$, reflecting the full $u_x^e$ prefactor in Eq.~\eqref{eq:oppOrderParams}) by
\begin{align}
 R_m(h)
 &= [v^m]\Bigl[
      {}_2F_1(h, h + e; 2h; v) \notag\\
 &\hspace{3.6em} \times
      {}_2F_1(1 - h - e - m, 1 - h - e - m; 2 - 2h - 2e - 2m; v)
    \Bigr] ,
 \label{eq:RmOpp}
\end{align}
with $R_{-1} = 0$, and with $\partial_\rho$ in Eq.~\eqref{eq:GoppExact} acting on both the coefficients and the physical blocks. For generic nonresonant $\Delta$, the two adjacent-order terms in Eq.~\eqref{eq:permSum} possess purely power-law OPEs at exponent $\Delta$ and cannot cancel the $u_x^\Delta \log u_x$ term from $\mathcal{G}_{\mathrm{opp}}$. Thus the permutation sum alone cannot represent an exact four-point function of a discrete unitary CFT. Rather, derivatives of conformal blocks and logarithmic terms are the standard signatures of perturbative anomalous dimensions~\cite{HPPS,FitzpatrickKaplan},
\begin{equation}
 u_x^{\Delta + \gamma/2} = u_x^\Delta\left(1 + \frac{\gamma}{2}\log u_x + \cdots\right) ,
 \label{eq:anomDimLog}
\end{equation}
or of a logarithmic CFT with nondiagonalizable dilatation operator, whose full interacting completion lies beyond the homogeneous Ward identities alone.

\subsection{Impossibility of log-free superpositions over \texorpdfstring{$\nu$}{nu}}
\label{sec:superpositions}

Because our extended $\yy_i$-coordinate analysis introduces a continuous family of solutions indexed by $\nu = n_s - n_t$, one may also ask whether a linear combination or continuous integral superposition of Bose-averaged dressed stars across different values of $\nu$ can cancel the opposite-ordering logarithm. We show that within a broad natural window of $(\Delta, \nu)$, no nonzero finite or compactly supported signed superposition can achieve cancellation.

Let $\mathcal{G}_\nu^{\mathrm{B}}(u_x, v_x)$ denote the reduced four-point function obtained by averaging Eq.~\eqref{eq:twoShadowStar} over all $24$ permutations of its four identical external dimensions $\Delta$. Set $E = \Delta - d/4$ and $b_\pm = E \pm \nu/2$, and work in the open window
\begin{equation}
 \frac{d}{4} < \Delta < \frac{d}{2} , \qquad
 |\nu| < \min\!\left(2E,\ \frac{d}{2} - \Delta\right) , \qquad
 b_\pm \notin \mathbb{Z} .
 \label{eq:superpositionWindow}
\end{equation}
In the $12$ channel, the $16$ permutations in which the dressing edges $b_{14}, b_{34}$ include a $12$ or $34$ edge yield $\Gamma(\delta_{12})\Gamma(\delta_{12} - b_\pm)$ and therefore possess only simple poles at $\delta_{12} = 0$ inside the window~\eqref{eq:superpositionWindow}. In the remaining $8$ opposite pairings, neither dressing lies on $(1,2)$ or $(3,4)$, so both $12$-channel Gamma factors equal $\Gamma(\delta_{12})$ and all $8$ permutations contribute to the double pole at $\delta_{12} = \delta_{34} = 0$. One dressing shifts $\delta_{13} = \delta_{24}$ while the other shifts $\Delta - \delta_{12} - \delta_{13}$, with $4$ permutations of each assignment. Taking the residue of the double pole gives the exact $v_x$-dependent coefficient $L_\nu(v_x)$ multiplying $u_x^\Delta \log u_x$ in $\mathcal{G}_\nu^{\mathrm{B}}$:
\begin{equation}
 L_\nu(v_x)
 = -\int \frac{\dd\delta_{13}}{2\pi\mathrm{i}}\,
   v_x^{\delta_{13} - \Delta}\, \mathcal{R}_\nu(\delta_{13}) ,
 \qquad
 E + \frac{|\nu|}{2} < \operatorname{Re}\delta_{13} < \frac{d}{4} - \frac{|\nu|}{2} ,
 \label{eq:LnuIntegral}
\end{equation}
with Mellin kernel
\begin{align}
 \mathcal{R}_\nu(\delta_{13})
 &= \frac{\pi^{d/2}\,\Gamma(\delta_{13})\,\Gamma(\Delta - \delta_{13})}
         {6\,\Gamma(d/4 - \nu/2)\,\Gamma(d/4 + \nu/2)\,\Gamma(\Delta)\,\Gamma(d/2 - \Delta)} \notag\\
 &\quad \times \sum_{\epsilon = \pm 1}
    \Gamma(\delta_{13} - b_\epsilon)\,
    \Gamma(\Delta - \delta_{13} - b_{-\epsilon}) ,
 \label{eq:RnuKernel}
\end{align}
where the vertical contour in Eq.~\eqref{eq:LnuIntegral} separates the left- and right-moving pole sequences.

At the single point $v_x = 1$, applying the first Barnes lemma to Eq.~\eqref{eq:LnuIntegral} produces the $\nu$-independent value $-\pi^{d/2}/[3\Gamma(d/2)]$, so a difference of two permutation sums with distinct $\nu_1, \nu_2$ does cancel the logarithm at $v_x = 1$. Away from $v_x = 1$, however, cancellation fails completely. For any finite combination over distinct $|\nu|$, the rightmost left-moving pole at $\delta_{13} = E + |\nu|_{\max}/2$ belongs uniquely to the term of largest $|\nu|$ and cannot be cancelled by smaller $|\nu|$.

To rule out continuous superpositions as well, note that $\mathcal{G}_\nu^{\mathrm{B}}$ is even in $\nu$ and let $\mu$ be any finite signed Borel measure supported on a compact subset of $[0, \min(2E, d/2 - \Delta))$ strictly within the open window~\eqref{eq:superpositionWindow} (hence also bounded uniformly away from integer values of $b_\pm$). Compact support provides a common vertical $\delta_{13}$-contour uniformly separated from all poles, and Stirling's formula justifies differentiating under the integral sign and interchanging the $\nu$- and $\delta_{13}$-integrals. Setting $\vartheta = \log v_x$ and introducing the sequence of differential operators
\begin{equation}
 \widehat{\mathcal{D}}_m = \prod_{j=0}^{m-1} (\partial_\vartheta + \Delta + j)
 \qquad (\widehat{\mathcal{D}}_0 = 1) ,
 \label{eq:DmOperator}
\end{equation}
acting with $\widehat{\mathcal{D}}_m$ on the exponential kernel $e^{(\delta_{13} - \Delta)\vartheta}$ multiplies the Mellin integrand by the rising factorial $(\delta_{13})_m$, shifting $\Gamma(\delta_{13})$ to $\Gamma(\delta_{13} + m)$. A second application of the first Barnes lemma at $\vartheta = 0$ ($v_x = 1$) evaluates every derivative explicitly:
\begin{equation}
 \left.\widehat{\mathcal{D}}_m L_\nu(e^\vartheta)\right|_{\vartheta = 0}
 = -\frac{\pi^{d/2}}{3\Gamma(d/2)}\,
   \frac{(\Delta)_m}{(d/2)_m}\,
   \frac{(d/4 + \nu/2)_m + (d/4 - \nu/2)_m}{2} .
 \label{eq:momentIdentity}
\end{equation}
For even orders $m = 2k$ ($k = 0, 1, 2, \dots$), the final factor in Eq.~\eqref{eq:momentIdentity} is a polynomial in $\nu^2$ of exact degree $k$ with nonzero leading coefficient $2^{-2k}$. If the superposed logarithmic coefficient vanished on any open interval in $v_x$, analyticity near $v_x = 1$ would force all integrated moments
\begin{equation}
 \int \left.\widehat{\mathcal{D}}_{2k} L_\nu(e^\vartheta)\right|_{\vartheta = 0}\dd\mu(\nu) = 0 \qquad (k = 0, 1, 2, \dots)
 \label{eq:integratedMoments}
\end{equation}
to vanish. Because this triangular linear system annihilates every even power moment,
\begin{equation}
 \int \nu^{2k}\,\dd\mu(\nu) = 0 \qquad \forall\, k \ge 0 ,
 \label{eq:vanishingMoments}
\end{equation}
and polynomials in $\nu^2$ are uniformly dense among continuous functions on any compact subset of $\nu \ge 0$, the measure $\mu$ must vanish identically. Hence no nonzero compactly supported signed superposition of $\nu$-deformed permutation sums inside the window~\eqref{eq:superpositionWindow} can eliminate the logarithm.

\section{Explicit Solutions and Kinematics in Three Dimensions (\texorpdfstring{$d = 3$}{d = 3})}
\label{sec:d3Explicit}

Three-dimensional Euclidean CFT occupies a distinguished place within our $d > 2$ classification, both for condensed-matter critical points and through holographic $\mathrm{AdS}_4/\mathrm{CFT}_3$ and cosmological four-point correlators~\cite{BMSthree,BMSholographic,CMreview}. At $d = 3$, three independent kinematic and analytical features come together: the three independent external momenta span the entire ambient space $\mathbb{R}^3$, the master triple-$K$ power $z^{d/2 - 1}$ becomes $z^{1/2}$ so that every integer physical scaling dimension $\Delta_i \in \mathbb{Z}_{>0}$ produces half-integer Bessel orders $K_{m+1/2}$, and the scalar unitarity bound $(d-2)/2 = 1/2$ lies strictly below $d/4 = 3/4$. In this section we examine the three-dimensional kinematics carefully and write out the resulting closed-form hypergeometric, logarithmic, Lorentzian, and decoupled solutions explicitly.

\subsection{Tetrahedral kinematics, chiral \texorpdfstring{$SO(3)$}{SO(3)} orbits, and parity projection}
\label{sec:d3Kinematics}

For a four-point function in $d = 3$, momentum conservation leaves three independent vectors $(\pp_1, \pp_2, \pp_3) \in (\mathbb{R}^3)^3$, equivalently defining the four vertices $(\yy_1, \yy_2, \yy_3, \yy_4)$ of a Euclidean tetrahedron in dual space. Unlike the excluded planar case $d = 2$, the $3 \times 3$ symmetric Gram matrix $G_{ab} = \pp_a \cdot \pp_b$ ($a, b \in \{1,2,3\}$) is nondegenerate on generic three-dimensional configurations, with determinant equal to the squared signed volume of the parallelepiped spanned by $(\pp_1, \pp_2, \pp_3)$:
\begin{equation}
 \det G(\pp_1, \pp_2, \pp_3)
 = \bigl(\varepsilon_{ijk}\, p_1^i p_2^j p_3^k\bigr)^2 > 0 .
 \label{eq:d3GramVolume}
\end{equation}
Counting degrees of freedom gives $3 \times 3 - \dim SO(3) = 6$, so the six scalar magnitudes $(p_1, p_2, p_3, p_4, s, t)$ remain independent local coordinates throughout the open domain~\eqref{eq:d3GramVolume}; a Gram-determinant relation among scalar invariants in $d = 3$ appears only starting at five-point functions.

At the same time, Eq.~\eqref{eq:d3GramVolume} highlights an important geometric distinction between $d = 3$ and $d \ge 4$. When $d \ge 4$, any three vectors $(\pp_1, \pp_2, \pp_3)$ leave at least one orthogonal direction in $\mathbb{R}^d$, so reflecting along that orthogonal axis lies in $O(d) \setminus SO(d)$ while holding all three momenta fixed; rotational $SO(d)$ invariance therefore implies parity invariance automatically, and the fiber of fixed $(p_1, p_2, p_3, p_4, s, t)$ inside $(\mathbb{R}^d)^3$ forms a single connected $SO(d)$ orbit. In $d = 3$, by contrast, three linearly independent vectors saturate the Levi-Civita tensor $\varepsilon_{ijk}$, splitting the preimage of each generic six-tuple $(p_1, p_2, p_3, p_4, s, t)$ into two disconnected chiral $SO(3)$ orbits distinguished by the sign of the pseudoscalar $\varepsilon_{ijk} p_1^i p_2^j p_3^k$ (which can enter parity-violating three-dimensional theories such as Chern--Simons--matter CFTs). Restricting to parity-even ($O(3)$-invariant) scalar correlators identifies these two chiral tetrahedra, eliminates any pseudoscalar dependence, and ensures that the chain-rule decomposition~\eqref{eq:vectorDecomp} separates directly into the six scalar Ward equations~\eqref{eq:jointSystem}. Furthermore, across the coplanar boundary $\det G = 0$ (which includes the concyclic folded faces $q_i = q_j + q_k$ of Sec.~\ref{sec:foldedFaces}), the three comparison Bessel integrals diverge logarithmically as $-\log\epsilon_i$ by Eq.~\eqref{eq:foldedSingularity}, selecting the triple-$K$ combination uniquely.

\subsection{Conical-Legendre, complete-elliptic, and total-energy logarithmic solutions (\texorpdfstring{$HF \not\equiv 0$}{HF != 0})}
\label{sec:d3Hyper}

In the coupled hypergeometric sector at $d = 3$, every integer scaling dimension $\Delta \in \mathbb{Z}_{>0}$ shifts by $d/2 = 3/2$ to a half-integer Bessel index $\beta = \Delta - 3/2$, where the modified Bessel function truncates to a finite elementary sum,
\begin{equation}
 K_{m + 1/2}(w) = K_{-(m + 1/2)}(w)
 = \sqrt{\frac{\pi}{2w}}\, e^{-w}
   \sum_{j=0}^{m} \frac{(m + j)!}{j!\,(m - j)!\,(2w)^j}
 \qquad (m \in \mathbb{Z}_{\ge 0}) .
 \label{eq:d3BesselHalfInt}
\end{equation}
Combined with the three-dimensional integration measure $z^{d/2 - 1} = z^{1/2}$ in Eq.~\eqref{eq:Phi3K}, this collapses the two-variable Appell $F_4$ system to single-variable Legendre and complete elliptic functions.

\paragraph{Unified conical-Legendre solution for all $16$ conformally coupled tuples $\Delta_i \in \{1, 2\}$.}
In three dimensions, the scaling dimensions $\Delta = 1$ ($\beta = -1/2$, corresponding to a free-field mass bilinear or Neumann conformally coupled $\mathrm{AdS}_4$ scalar) and $\Delta = 2$ ($\beta = +1/2$, its Dirichlet shadow partner) sum to $d = 3$. Consequently, \emph{every} one of the $16$ dimension assignments $\Delta_i \in \{1, 2\}$ ($i = 1, 2, 3, 4$) automatically obeys opposite-leg Casimir equality~\eqref{eq:casimirConditions}: each opposite pair either agrees ($1 = 1$ or $2 = 2$) or sums to $3$ ($1 + 2 = 3$). Specializing Eq.~\eqref{eq:d3BesselHalfInt} to $m = 0$,
\begin{equation}
 K_{-1/2}(w) = K_{1/2}(w) = \sqrt{\frac{\pi}{2w}}\, e^{-w} ,
 \label{eq:d3Khalf}
\end{equation}
the leg prefactors of Eq.~\eqref{eq:Phi3K} combine across all $16$ assignments into the symmetric product
\begin{equation}
 (p_1^2)^{\lambda_1} (p_2^2)^{\lambda_2}
 (p_1 p_3)^{\Delta_3 - 2} (p_2 p_4)^{\Delta_4 - 2}
 = \prod_{i=1}^{4} p_i^{\Delta_i - 2} ,
 \label{eq:d3ConfCoupledLeg}
\end{equation}
while the two half-integer Bessel factors cancel $z^{1/2}$ down to $z^{-1/2} e^{-(p_1 p_3 + p_2 p_4)z}$. Evaluating the remaining Laplace--Bessel integral against $K_\nu(st\,z)$ for $|\operatorname{Re}\nu| < 1/2$ and continuing meromorphically across all $\nu \in \mathbb{C} \setminus (\mathbb{Z} + 1/2)$ yields a single closed formula valid for all $16$ tuples $(\Delta_1, \Delta_2, \Delta_3, \Delta_4) \in \{1, 2\}^4$:
\begin{equation}
 \Phi_{3K}^{(d=3)}\big|_{\Delta_i \in \{1,2\}}
 = \mathcal{C}\,\frac{\pi^{5/2}}{2\sqrt{2}\,\cos(\pi\nu)}
   \left(\prod_{i=1}^{4} p_i^{\Delta_i - 2}\right)
   \frac{1}{\sqrt{s t}}\left(\frac{s}{t}\right)^\nu
   P_{\nu - 1/2}(\xi) ,
 \label{eq:d3LegendreMaster}
\end{equation}
where $P_{\nu - 1/2}(\xi) = P_{-\nu - 1/2}(\xi)$ is the conical (Mehler--Fock) Legendre function of the first kind, evaluated at the Euclidean Ptolemy ratio
\begin{equation}
 \xi \equiv \frac{p_1 p_3 + p_2 p_4}{s t} = \sqrt{x} + \sqrt{y} \ge 1 .
 \label{eq:d3PtolemyRatio}
\end{equation}
In particular, when all four dimensions equal $2$, the canonical prefactor in Eq.~\eqref{eq:generalDCA} reduces to
\begin{equation}
 P = \frac{1}{\sqrt{s t}}\left(\frac{s}{t}\right)^\nu ,
 \qquad
 F(x, y) \propto P_{\nu - 1/2}\bigl(\sqrt{x} + \sqrt{y}\bigr) ,
 \label{eq:d3ReducedLegendre}
\end{equation}
so the entire two-variable Appell $F_4$ reduced function depends only on $\sqrt{x} + \sqrt{y}$. Setting any external dimension $\Delta_i$ from $2$ to $1$ simply divides Eq.~\eqref{eq:d3LegendreMaster} by $p_i$.

\paragraph{Equal-weight ($\nu = 0$) collapse to the complete elliptic integral $\mathbf{K}(k)$.}
At the equal-weight point $\nu = 0$ of Ref.~\cite{CM}, the conical function $P_{-1/2}(\xi)$ reduces directly to the complete elliptic integral of the first kind. Defining the Legendre complete elliptic integrals of the first and second kinds in terms of the modulus $k \in [0, 1)$ by
\begin{equation}
 \mathbf{K}(k) = \int_0^{\pi/2} \frac{\dd\vartheta}{\sqrt{1 - k^2 \sin^2\vartheta}} ,
 \qquad
 \mathbf{E}(k) = \int_0^{\pi/2} \sqrt{1 - k^2 \sin^2\vartheta}\,\dd\vartheta ,
 \label{eq:d3EllipticDefs}
\end{equation}
Eq.~\eqref{eq:d3LegendreMaster} at $\nu = 0$ ($\mathcal{C} = \mathcal{C}_{\mathrm{eq}}$) simplifies for all $16$ assignments $(\Delta_1, \Delta_2, \Delta_3, \Delta_4) \in \{1, 2\}^4$ to
\begin{align}
 \Phi_{\mathrm{eq}}^{(d=3)}\big|_{\Delta_i \in \{1,2\}}
 &= \mathcal{C}_{\mathrm{eq}}\,\pi^{3/2}
    \left(\prod_{i=1}^{4} p_i^{\Delta_i - 2}\right)
    \frac{\mathbf{K}(k)}{\sqrt{p_1 p_3 + p_2 p_4 + s t}} , \notag\\
 k^2 &= \frac{p_1 p_3 + p_2 p_4 - s t}{p_1 p_3 + p_2 p_4 + s t} \in [0, 1) .
 \label{eq:d3EllipticMaster}
\end{align}
Equation~\eqref{eq:d3EllipticMaster} makes the global Euclidean analytic structure completely transparent. By Ptolemy's inequality~\eqref{eq:ptolemy}, $k^2$ lies strictly inside $[0, 1)$ for all nondegenerate Euclidean configurations and vanishes ($k^2 = 0$, $\mathbf{K}(0) = \pi/2$) precisely on the convex concyclic folded face $p_1 p_3 + p_2 p_4 = s t$, exhibiting folded-face regularity by inspection. Conversely, in the soft-channel limit $s t \to 0^+$ at fixed $p_i > 0$, the modulus approaches unity ($k^2 \to 1^-$) and $\mathbf{K}(k)$ develops the logarithmic asymptotic
\begin{equation}
 \mathbf{K}(k)
 \sim \frac{1}{2}\log\!\left(\frac{8(p_1 p_3 + p_2 p_4)}{s t}\right)
 \qquad (s t \to 0^+) ,
 \label{eq:d3SoftChannelLog}
\end{equation}
directly reflecting the $\tilde{\gamma} = 1$ Frobenius resonance of the inverted $(p_1^2 p_3^2)$ pivot at $\nu = 0$ discussed in Sec.~\ref{sec:appellSeries}.

\paragraph{Higher integer dimensions and marginal $\Delta = 3$ scalars.}
For general integer scaling dimensions $\Delta_3, \Delta_4 \in \mathbb{Z}_{>0}$, expanding $K_{m_x + 1/2}(q_1 z)$ and $K_{m_y + 1/2}(q_2 z)$ via Eq.~\eqref{eq:d3BesselHalfInt} expresses Eq.~\eqref{eq:Phi3K} as a finite linear combination of the meromorphically continued Laplace--Bessel family, evaluated at $A = q_1 + q_2$ (which equals $p_1 p_3 + p_2 p_4$) and $B = st$:
\begin{equation}
 \mathcal{J}_{\mathrm{reg}}(\mu; A, B, \nu)
 = \frac{\sqrt{\pi}\,(2B)^\nu\,\Gamma(\mu + \nu)\,\Gamma(\mu - \nu)}{(A + B)^{\mu + \nu}}
   \sum_{m=0}^{\infty}
   \frac{(\mu + \nu)_m\,(\nu + 1/2)_m}{\Gamma(\mu + 1/2 + m)\, m!}
   \left(\frac{A - B}{A + B}\right)^m ,
 \label{eq:d3JregDef}
\end{equation}
at half-integer arguments $\mu = 1/2 - k$ ($k \in \mathbb{Z}_{\ge 0}$), where the reciprocal Gamma factor is entire and vanishes at nonpositive integers. Integrating the modified Bessel differential equation for $K_\nu(Bz)$ by parts yields the exact three-term recurrence
\begin{align}
 &\bigl[(\mu - 1)^2 - \nu^2\bigr]\,\mathcal{J}_{\mathrm{reg}}(\mu - 1; A, B, \nu)
  - A(2\mu - 1)\,\mathcal{J}_{\mathrm{reg}}(\mu; A, B, \nu) \notag\\
 &\quad + (A^2 - B^2)\,\mathcal{J}_{\mathrm{reg}}(\mu + 1; A, B, \nu) = 0 .
 \label{eq:d3JregRecurrence}
\end{align}
Because the middle coefficient vanishes at $\mu = 1/2$ while differentiating with respect to $A$ shifts $\mu$ up by one unit,
\begin{equation}
 \mathcal{J}_{\mathrm{reg}}\!\left(\frac{3}{2}; A, B, \nu\right)
 = -\frac{\partial}{\partial A}\,\mathcal{J}_{\mathrm{reg}}\!\left(\frac{1}{2}; A, B, \nu\right) ,
 \label{eq:d3JshiftDeriv}
\end{equation}
Eq.~\eqref{eq:d3JregRecurrence} generates every $\mathcal{J}_{\mathrm{reg}}(1/2 - k)$ algebraically from $P_{\nu - 1/2}(\xi)$ and $P_{\nu + 1/2}(\xi)$. Explicitly, for $k = 1, 2$ and $\nu \notin \mathbb{Z} + 1/2$,
\begin{align}
 \mathcal{J}_{\mathrm{reg}}\!\left(-\frac{1}{2}; A, B, \nu\right)
 &= \frac{\pi^{3/2}\sqrt{B}}{\sqrt{2}\,(1/2 - \nu)\cos(\pi\nu)}\,
    \bigl[P_{\nu + 1/2}(\xi) - \xi\, P_{\nu - 1/2}(\xi)\bigr] , \notag\\
 \mathcal{J}_{\mathrm{reg}}\!\left(-\frac{3}{2}; A, B, \nu\right)
 &= -\frac{2 A\,\mathcal{J}_{\mathrm{reg}}(-1/2; A, B, \nu)
           + (A^2 - B^2)\,\mathcal{J}_{\mathrm{reg}}(1/2; A, B, \nu)}{9/4 - \nu^2} .
 \label{eq:d3JmHalf}
\end{align}
At $\nu = 0$, $P_{1/2}(\xi)$ reduces to complete elliptic integrals via
\begin{equation}
 P_{1/2}(\xi)
 = \frac{2}{\pi}\left[
     \sqrt{\frac{2(A + B)}{B}}\,\mathbf{E}(k)
     - \sqrt{\frac{2 B}{A + B}}\,\mathbf{K}(k)
   \right] .
 \label{eq:d3PplusHalfElliptic}
\end{equation}
Introducing the three-dimensional total-energy combination
\begin{equation}
 E_{\mathrm{tot}} \equiv q_1 + q_2 + q_3 = p_1 p_3 + p_2 p_4 + s t ,
 \label{eq:d3EtotDef}
\end{equation}
every integer-dimension equal-weight correlator in $d = 3$ is UV-finite (since $\alpha_0 + a + b$ takes quarter-integer values and avoids nonpositive integers) and reduces to a rational linear combination of $\mathbf{K}(k)$ and $\mathbf{E}(k)$. In particular, for mixed dimensions $(3, 2, 3, 2)$ and for four marginal three-dimensional scalars $(3, 3, 3, 3)$, we obtain
\begin{align}
 \Phi_{\mathrm{eq}}^{(3,2,3,2)}\big|_{d=3}
 &= \frac{\mathcal{C}_{\mathrm{eq}}\,\pi^{3/2}}{\sqrt{E_{\mathrm{tot}}}}
    \Bigl[2 E_{\mathrm{tot}}\,\mathbf{E}(k)
          - (p_1 p_3 + 2 p_2 p_4 + 2 st)\,\mathbf{K}(k)\Bigr] ,
 \label{eq:d3Elliptic3232} \\[0.35em]
 \Phi_{\mathrm{eq}}^{(3,3,3,3)}\big|_{d=3}
 &= \frac{\mathcal{C}_{\mathrm{eq}}\,\pi^{3/2}}{9\sqrt{E_{\mathrm{tot}}}}
    \Bigl[2(q_1 + q_2) E_{\mathrm{tot}}\,\mathbf{E}(k) \notag\\
 &\qquad\qquad\quad
          - \bigl(6(q_1 + q_2)^2 - 9 q_1 q_2 + 2(q_1 + q_2) q_3 - 4 q_3^2\bigr)\mathbf{K}(k)\Bigr] ,
 \label{eq:d3Elliptic3333}
\end{align}
with their shadow partners at $\Delta = 0$ or $\Delta = 1$ obtained directly by multiplying by $(p_i^2)^{-3/2}$ or $p_i^{-1}$ on the shadowed legs (and similarly at any nonzero integer $\nu = m \in \mathbb{Z}$, where $P_{m - 1/2}(\xi)$ remains a rational combination of $\mathbf{K}(k)$ and $\mathbf{E}(k)$).

\paragraph{Half-integer $\nu = \pm 1/2$ poles and the three-dimensional total-energy logarithm.}
For integer scaling dimensions in $d = 3$, the factor $1/\cos(\pi\nu)$ in Eqs.~\eqref{eq:d3LegendreMaster} and~\eqref{eq:d3JmHalf} develops simple poles precisely at half-integer channel asymmetries $\nu \in \mathbb{Z} + 1/2$. These poles are in exact correspondence with the UV $z \to 0$ pole-pinching loci of Sec.~\ref{sec:tripleKRep}: for $\Delta_i \in \{1, 2\}$ at $\nu = +1/2$, all three Bessel factors carry index $\pm 1/2$ and the triple-$K$ integrand behaves near $z = 0$ as $z^{-1} e^{-E_{\mathrm{tot}} z}$ ($\alpha_0 = 0$). Setting $\nu = 1/2 + \epsilon$ ($\epsilon \to 0$) in Eq.~\eqref{eq:d3LegendreMaster} and using the degree-derivative identity
\begin{equation}
 \left.\frac{\partial}{\partial\lambda}\, P_\lambda(\xi)\right|_{\lambda = 0}
 = \log\!\left(\frac{\xi + 1}{2}\right) ,
 \label{eq:d3LegendreDegDeriv}
\end{equation}
we obtain the Laurent expansion
\begin{equation}
 \Phi_{3K}^{(d=3)}\big|_{\Delta_i \in \{1,2\},\,\nu = 1/2 + \epsilon}
 = -\mathcal{C}\,\frac{\pi^{3/2}}{2\sqrt{2}}
   \left(\prod_{i=1}^{4} p_i^{\Delta_i - 2}\right)\frac{1}{t}
   \left[
     \frac{1}{\epsilon}
     + \log\!\left(\frac{p_1 p_3 + p_2 p_4 + s t}{2 t^2}\right)
     + O(\epsilon)
   \right] ,
 \label{eq:d3LaurentPole}
\end{equation}
with $t \leftrightarrow s$ at $\nu = -1/2 - \epsilon$. Notice that the divergent $1/\epsilon$ residue is proportional to an exact decoupled $t$-channel power solution of Sec.~\ref{sec:powerFamilies}. Subtracting this local single-channel pole leaves an elementary rational-logarithmic four-point amplitude controlled by $E_{\mathrm{tot}}$ of Eq.~\eqref{eq:d3EtotDef}, while the scale-invariant cross-ratio core
\begin{equation}
 F_{\mathrm{ren}}(x, y)
 = \log\!\left(\frac{\sqrt{x} + \sqrt{y} + 1}{2}\right)
 = \log\!\left(\frac{p_1 p_3 + p_2 p_4 + s t}{2 s t}\right)
 \label{eq:d3Fren}
\end{equation}
satisfies the exact inhomogeneous anomalous Ward equations (shown for $\Delta_i = 2$, $\nu = 1/2$, where $n_s = 0$ and $n_t = -1/2$)
\begin{equation}
 \E_3 F_{\mathrm{ren}} = -\frac{x}{4} ,
 \qquad
 \E_4 F_{\mathrm{ren}} = -\frac{y}{4} .
 \label{eq:d3AnomalousWard}
\end{equation}

\subsection{Three-dimensional Lorentzian discontinuities and Chebyshev partial waves}
\label{sec:d3Lorentzian}

Passing to the timelike $s$-channel $S = -\sigma \pm \mathrm{i}0$ ($\sigma, T > 0$) replaces $K_\nu(st\,z)$ by $J_\nu(\sqrt{\sigma T}\,z)$ in Eq.~\eqref{eq:channelCut}. Because $J_\nu(w)$ scales as $w^\nu$ at small $w$, the three-dimensional discontinuity integral for $\Delta_i \in \{1, 2\}$ converges absolutely for all $\operatorname{Re}\nu > -1/2$ without any UV divergence at $\nu \ge 1/2$ (since the decoupled $t$-channel counterterm in Eq.~\eqref{eq:d3LaurentPole} has no $s$-channel branch cut). Evaluating Eq.~\eqref{eq:channelCut} at $d = 3$ with $A = p_1 p_3 + p_2 p_4$ and $R = \sqrt{A^2 + \sigma T}$ gives
\begin{equation}
 \rho_s^{(d=3)}(\sigma, T)\big|_{\Delta_i \in \{1,2\}}
 = \mathcal{C}\,\frac{\pi\,\Gamma(\nu + 1/2)}{2}
   \left(\prod_{i=1}^{4} p_i^{\Delta_i - 2}\right)
   \left(\frac{\sigma}{T}\right)^{\nu/2}
   \frac{1}{\sqrt{R}}\,
   P_{-1/2}^{-\nu}\!\left(\frac{A}{R}\right) .
 \label{eq:d3RhoMaster}
\end{equation}
Writing $\cos\theta = A / R$ with $\theta \in (0, \pi/2)$, Mehler's integral representation for the associated Legendre function at degree $-1/2$ simplifies to
\begin{equation}
 P_{-1/2}^{-\nu}(\cos\theta)
 = \sqrt{\frac{2}{\pi}}\,\frac{(\sin\theta)^{-\nu}}{\Gamma(\nu + 1/2)}
   \int_0^\theta \bigl(\cos\phi - \cos\theta\bigr)^{\nu - 1/2}\,\dd\phi > 0
 \qquad (\nu > -1/2) ,
 \label{eq:d3MehlerPositivity}
\end{equation}
so the $s$-channel spectral density~\eqref{eq:d3RhoMaster} is strictly positive (for $\mathcal{C} > 0$) across all $\nu > -1/2$, satisfying an unsubtracted dispersion relation inside the decay window $-1/2 < \nu < 1/2$ (where $\kappa = (1/2 - \nu)/2$ lies inside $(0, 1]$ in Eq.~\eqref{eq:positiveDisp}) and a subtracted positive dispersion relation for $\nu \ge 1/2$. At $\nu = 0$ and $\nu = +1/2$, Eq.~\eqref{eq:d3RhoMaster} reduces to the closed elliptic and elementary arctangent forms
\begin{align}
 \rho_s^{(d=3)}(\sigma, T)\big|_{\Delta_i \in \{1,2\},\,\nu = 0}
 &= \mathcal{C}\,\sqrt{\frac{\pi}{R}}
    \left(\prod_{i=1}^{4} p_i^{\Delta_i - 2}\right)
    \mathbf{K}(k_L) ,
 \qquad
 k_L^2 = \frac{R - A}{2 R} \in \left(0, \frac{1}{2}\right) ,
 \label{eq:d3RhoNu0} \\[0.35em]
 \rho_s^{(d=3)}(\sigma, T)\big|_{\Delta_i \in \{1,2\},\,\nu = 1/2}
 &= \mathcal{C}\,\sqrt{\frac{\pi}{2}}
    \left(\prod_{i=1}^{4} p_i^{\Delta_i - 2}\right)
    \frac{1}{\sqrt{T}}\,
    \arctan\!\left(\frac{\sqrt{\sigma T}}{p_1 p_3 + p_2 p_4}\right) .
 \label{eq:d3RhoNuHalf}
\end{align}

In the three-dimensional center-of-mass frame, scattering occurs in a spatial plane with polar angle $\vartheta \in [0, \pi]$ ($c = \cos\vartheta$). Whereas the Gegenbauer index $\lambda = (d - 3)/2$ of Eq.~\eqref{eq:gegenbauerProj} vanishes at $d = 3$ ($C_\ell^0(c) \equiv 0$ for $\ell \ge 1$), the three-dimensional angular expansion projects directly onto Chebyshev polynomials of the first kind, $T_\ell(\cos\vartheta) = \cos(\ell\vartheta)$:
\begin{align}
 \rho_s(T_0 + T_1 c)
 &= \sum_{\ell = 0}^{\infty} a_\ell^{(d=3)}\, T_\ell(c) , \notag\\
 a_0^{(d=3)}
 &= \frac{1}{\pi}\int_{-1}^{1} \frac{\dd c}{\sqrt{1 - c^2}}\,\rho_s(T_0 + T_1 c) , \notag\\
 a_\ell^{(d=3)}
 &= \frac{2}{\pi}\int_{-1}^{1} \frac{\dd c}{\sqrt{1 - c^2}}\, T_\ell(c)\,\rho_s(T_0 + T_1 c)
 \qquad (\ell \ge 1) .
 \label{eq:d3ChebyshevProj}
\end{align}

\subsection{Explicit three-dimensional decoupled solutions and unitary conformal stars (\texorpdfstring{$HF = 0$}{HF = 0})}
\label{sec:d3Decoupled}

In the decoupled sector $HF = 0$, setting $d = 3$ places the scalar unitarity bound at $1/2$ and the repeated-root dimension at $3/2$. Because four unitary three-dimensional scalars can have total dimension $\Delta_t$ as small as $2$, which lies strictly below $d = 3$, three dimensions admit a full three-parameter continuum of \emph{strictly unitary} asymmetric four-point conformal stars ($\Delta_i \ge 1/2$ with $\Delta_t = 3$), whereas in $d = 4$ unitarity ($\Delta_i \ge 1$) pins $\Delta_t = 4$ to the single free-scalar point $\Delta_i = 1$, and for $d > 4$ no four-point conformal star satisfies the scalar unitarity bound. Writing out representative closed-form three-dimensional solutions across the decoupled classes of Sec.~\ref{sec:powers} gives:
\begin{enumerate}
 \item \emph{Canonical free-scalar ($\Delta = 1/2$) single-channel and extremal powers:} For four canonical three-dimensional free-scalar dimensions $\Delta_i = 1/2$ ($\eta_i \in \{0, -1\}$), Eq.~\eqref{eq:sChannelPower} gives the $s$-channel solutions $s^{-7}$ ($\eta_i = 0$), $(p_1^2 p_3^2)^{-1} s^{-3}$ ($\eta_{1,3} = -1$, $\eta_{2,4} = 0$), and $s\,(p_1 p_2 p_3 p_4)^{-2}$ ($\eta_i = -1$), while three free scalars paired with a self-dual scalar $(1/2, 1/2, 1/2, 3/2)$ give the extremal solution
 \begin{equation}
  \Phi_{\mathrm{ext}}^{(d=3)}
  = \frac{\mathcal{C}_{\mathrm{ext}}}{(p_1 p_2 p_3)^2} ,
  \qquad
  w_{\mathrm{ext}} = (1, 2, 2, 1) .
  \label{eq:d3FreeExtremal}
 \end{equation}

 \item \emph{Unitary three-dimensional conformal stars ($\Delta_i \ge 1/2$, $\Delta_t = 3$):} Equation~\eqref{eq:asymmetricStar} gives
 \begin{align}
  \Phi_{\mathrm{star}}^{(d=3)}
  &= \mathcal{C}_{\mathrm{star}} \prod_{i=1}^{4} p_i^{2\Delta_i - 3} , \notag\\
  w_{\mathrm{star}}
  &= (3 - \Delta_4 - \Delta_1,\ 3 - \Delta_1 - \Delta_2,\
      3 - \Delta_2 - \Delta_3,\ 3 - \Delta_3 - \Delta_4) ,
  \label{eq:d3UnitaryStar}
 \end{align}
 including the mixed free and conformally coupled star $(1/2, 1/2, 1, 1)$ and the Bose-symmetric star $\Delta_i = 3/4$ of Eq.~\eqref{eq:fixedActionCollapse},
 \begin{equation}
  \Phi_{\mathrm{star}}^{(1/2,1/2,1,1)}\big|_{d=3}
  = \frac{\mathcal{C}_{\mathrm{star}}}{p_1^2\, p_2^2\, p_3\, p_4} ,
  \qquad
  \Phi_{\mathrm{sym}}^{(d=3)}
  = \frac{1}{(p_1 p_2 p_3 p_4)^{3/2}} ,
  \label{eq:d3ExplicitStars}
 \end{equation}
 where the latter is excluded from a discrete unitary OPE solely by the short-distance logarithm $-2\pi u_x^{3/4}\log u_x$ of Eq.~\eqref{eq:starAnnulusLog}.

 \item \emph{Three-dimensional multi-term powers and radial logarithms:} At $|\nu| = 3/2$ (shown for $\nu = +3/2$, $\Delta_i = \Delta \neq 3/2$) and at the unitary cross-channel locus $\Delta_{1,3} = \Delta_x > 1/2$ ($\Delta_x \neq 3/2$) with marginal opposite primaries $\Delta_{2,4} = 3$ ($\nu = \Delta_x - 3/2$), Eqs.~\eqref{eq:twoTermPower} and~\eqref{eq:crossTermPower} read
 \begin{align}
  \Phi_{\mathrm{same}}^{(d=3)}
  &= \frac{1}{t^3}\Bigl[c_1 (p_1 p_3)^{2\Delta - 3} + c_2 (p_2 p_4)^{2\Delta - 3}\Bigr] ,
  \label{eq:d3SameTwoTerm} \\
  \Phi_{\mathrm{cross}}^{(d=3)}
  &= c_1 (p_1 p_3)^{2\Delta_x - 3}\, t^{-2\Delta_x}
     + c_2\, s^{2\Delta_x - 3}\, t^{-3} ,
  \label{eq:d3CrossTwoTerm}
 \end{align}
 whose $\Delta, \Delta_x \to 3/2$ collision limits yield the three-dimensional logarithmic solutions
 \begin{equation}
  \Phi_{\log(x/y)}^{(d=3)}
  = \frac{1}{t^3}\left[c_1 + c_2 \log\!\left(\frac{p_1^2 p_3^2}{p_2^2 p_4^2}\right)\right] ,
  \qquad
  \Phi_{\log x}^{(d=3)}
  = \frac{1}{t^3}\left[c_1 + c_2 \log\!\left(\frac{p_1^2 p_3^2}{s^2 t^2}\right)\right] .
  \label{eq:d3RadialLogs}
 \end{equation}
\end{enumerate}

\section{Conclusions}
\label{sec:conclusions}

By formulating the dual conformal Ward identities in region coordinates $\yy_i$ in exact parallel with the ordinary position-space Ward identities in $\xx_i$, carrying four general definite dual scaling weights $(w_1,w_2,w_3,w_4)$, we have extended the framework of Ref.~\cite{CM} to a complete local classification of parity-even scalar four-point solutions in $d > 2$ Euclidean dimensions.

The local classification splits according to the mixed channel derivative $\partial_s \partial_t \Phi \propto HF$. In the coupled sector ($HF \not\equiv 0$), the joint Ward identities enforce opposite-leg Casimir equality ($\Delta_1 = \Delta_3$ or $\Delta_1 + \Delta_3 = d$, and independently for legs $2$ and $4$), fix all four dual weights through the universal staggered relation~\eqref{eq:universalDualWeights}, and reduce to a rank-four Appell $F_4$ system parameterized by the continuous diagonal asymmetry $\nu = n_s - n_t$. Momentum-space scalar shadow transforms explain all four opposite-Casimir cases geometrically, while allowing non-integer $\nu \neq 0$ lifts the logarithmic degeneracy encountered in alternative DCA pivots in Ref.~\cite{CM} and promotes the Euclidean triple-$K$ representative from $K_0(stz)$ to $K_\nu(stz)$. Imposing analyticity across the three Euclidean folded faces $q_i = q_j + q_k$ selects the triple-$K$ combination uniquely up to normalization. In the decoupled sector ($HF = 0$), the opposite-Casimir constraint disappears and exact DCC solutions exist with up to three independently variable scaling dimensions, including single-channel scalar shadow partial waves~\eqref{eq:sChannelPower}, extremal correlators~\eqref{eq:extremalFamily}, asymmetric four-point conformal stars~\eqref{eq:asymmetricStar}, multi-term fixed-weight combinations (both same-channel~\eqref{eq:twoTermPower} at $|\nu| = d/2$ and cross-channel~\eqref{eq:crossTermPower} at $\Delta_{\mathrm{opp}} \in \{0,d\}$), and an exhaustive set of radial logarithmic solutions at the repeated-root loci ($\Delta_{1,3} = d/2$ with $\Delta_{2,4} \in \{0,d\}$, its $13 \leftrightarrow 24$ counterpart, or all $\Delta_i = d/2$).

Both sectors share conformal Yangian invariance at fixed cyclic ordering, with the dual $\yy_i$-coordinate CWIs supplying level zero, the ordinary momentum-space special conformal identity supplying level one, and evaluation parameters independent of $\nu$ in the hypergeometric sector. Under Lorentzian continuation of one channel invariant $S \to -\sigma \pm \mathrm{i}0$, the parameter $\nu$ governs the threshold behavior $\rho_s \propto \sigma^\nu$, and for real convergent indices ($m > |\nu|$) with positive Euclidean normalization ($\mathcal{C} > 0$) the Schwinger representation proves that the triple-$K$ integral admits a positive unsubtracted $s$-channel dispersion measure if and only if $0 < \kappa = (m - \nu)/2 \le 1$ (and simultaneously in both channels if and only if $m + |\nu| \le 2$).

Returning to ordinary position space unifies the entire hypergeometric family along a three-step shadow ladder: the unshadowed branch is the one-loop parametric conformal box (dual to an elementary cyclic four-edge product), one shadow produces a five-factor product via the star--triangle identity, and two adjacent shadows produce a dressed conformal four-point star that furnishes the exact position-space form of Ref.~\cite{CM} and its $\nu \neq 0$ deformation. This dressed star admits a concrete first-order diagrammatic realization both in perturbed generalized-free theories and as a single exact planar graph in the Checkerboard fishnet CFT. At the same time, unitarity twist bounds ($|\nu| \le 2 - d/2$), the collapse of fixed-action Bose-symmetric amplitudes in $d > 2$ to a contact term or the $\Delta = d/4$ conformal star, and the colliding Mellin double pole producing uncancelled $u_x^\Delta \log u_x$ terms in permutation sums, as well as in any compactly supported signed Borel superposition over $\nu$ within the window~\eqref{eq:superpositionWindow}, establish why these exact DCC correlators belong to perturbative, fishnet, or logarithmic CFT constructions rather than standalone nonperturbative four-point functions of a discrete unitary CFT.

In particular, in three dimensions ($d = 3$, Sec.~\ref{sec:d3Explicit}), parity projection onto $O(3)$ invariants eliminates the tetrahedral volume pseudoscalar while every conformally coupled and integer-dimension hypergeometric correlator collapses in closed form to conical Legendre functions and complete elliptic integrals $\mathbf{K}(k)$ and $\mathbf{E}(k)$, degenerating at half-integer $\nu$ into renormalized total-energy logarithms $\log(p_1 p_3 + p_2 p_4 + st)$ alongside closed arctangent and elliptic Lorentzian discontinuities, Chebyshev partial waves, and a three-parameter continuum of strictly unitary asymmetric conformal stars.

\section*{Acknowledgements}

This work is partially supported by INFN, Iniziativa Specifica QGSKY.

\appendix

\section{Cartesian Momentum Derivatives in the Special Conformal Identity}
\label{app:wardDerivatives}

In this appendix we derive the explicit scalar decomposition~\eqref{eq:vectorDecomp} and~\eqref{eq:C1explicit}--\eqref{eq:C3explicit} by differentiating $\Phi(p_1^2, p_2^2, p_3^2, p_4^2, s^2, t^2)$ directly with respect to the Cartesian components of $\pp_1, \pp_2, \pp_3$. Throughout this appendix, subscripts $i \in \{1,2,3,4\}$, $s$, and $t$ on $\Phi$ denote partial derivatives with respect to the squared invariants $p_i^2$, $s^2$, and $t^2$, respectively, with all other squared invariants held fixed; thus $\Phi_{st} = \partial_{s^2}\partial_{t^2}\Phi$. We denote the two channel momentum vectors by
\begin{equation}
 \bm{P}_s = \pp_1 + \pp_2 , \qquad \bm{P}_t = \pp_2 + \pp_3 ,
 \label{eq:appPsPt}
\end{equation}
so that $\bm{P}_s^2 = s^2$, $\bm{P}_t^2 = t^2$, and $\pp_4 = -\pp_1 - \pp_2 - \pp_3$.

By the chain rule, the three first-order Cartesian derivatives are
\begin{align}
 \frac{1}{2}\frac{\partial \Phi}{\partial p_1^\kappa}
 &= p_1^\kappa \Phi_1 - p_4^\kappa \Phi_4 + P_s^\kappa \Phi_s , \notag\\
 \frac{1}{2}\frac{\partial \Phi}{\partial p_2^\kappa}
 &= p_2^\kappa \Phi_2 - p_4^\kappa \Phi_4 + P_s^\kappa \Phi_s + P_t^\kappa \Phi_t , \notag\\
 \frac{1}{2}\frac{\partial \Phi}{\partial p_3^\kappa}
 &= p_3^\kappa \Phi_3 - p_4^\kappa \Phi_4 + P_t^\kappa \Phi_t .
 \label{eq:appFirstDerivs}
\end{align}
Differentiating each line of Eq.~\eqref{eq:appFirstDerivs} a second time yields the three Hessian tensors:
\begin{align}
 \frac{1}{4}\frac{\partial^2 \Phi}{\partial p_1^\alpha \partial p_1^\kappa}
 &= \frac{1}{2}\delta_{\alpha\kappa}(\Phi_1 + \Phi_4 + \Phi_s)
    + p_1^\alpha p_1^\kappa \Phi_{11}
    + p_4^\alpha p_4^\kappa \Phi_{44}
    + P_s^\alpha P_s^\kappa \Phi_{ss} \notag\\
 &\quad - (p_1^\alpha p_4^\kappa + p_4^\alpha p_1^\kappa)\Phi_{14}
        + (p_1^\alpha P_s^\kappa + P_s^\alpha p_1^\kappa)\Phi_{1s}
        - (p_4^\alpha P_s^\kappa + P_s^\alpha p_4^\kappa)\Phi_{4s} ,
 \label{eq:appHess1} \\
 \frac{1}{4}\frac{\partial^2 \Phi}{\partial p_2^\alpha \partial p_2^\kappa}
 &= \frac{1}{2}\delta_{\alpha\kappa}(\Phi_2 + \Phi_4 + \Phi_s + \Phi_t)
    + p_2^\alpha p_2^\kappa \Phi_{22}
    + p_4^\alpha p_4^\kappa \Phi_{44}
    + P_s^\alpha P_s^\kappa \Phi_{ss}
    + P_t^\alpha P_t^\kappa \Phi_{tt} \notag\\
 &\quad - (p_2^\alpha p_4^\kappa + p_4^\alpha p_2^\kappa)\Phi_{24}
        + (p_2^\alpha P_s^\kappa + P_s^\alpha p_2^\kappa)\Phi_{2s}
        + (p_2^\alpha P_t^\kappa + P_t^\alpha p_2^\kappa)\Phi_{2t} \notag\\
 &\quad - (p_4^\alpha P_s^\kappa + P_s^\alpha p_4^\kappa)\Phi_{4s}
        - (p_4^\alpha P_t^\kappa + P_t^\alpha p_4^\kappa)\Phi_{4t}
        + (P_s^\alpha P_t^\kappa + P_t^\alpha P_s^\kappa)\Phi_{st} ,
 \label{eq:appHess2} \\
 \frac{1}{4}\frac{\partial^2 \Phi}{\partial p_3^\alpha \partial p_3^\kappa}
 &= \frac{1}{2}\delta_{\alpha\kappa}(\Phi_3 + \Phi_4 + \Phi_t)
    + p_3^\alpha p_3^\kappa \Phi_{33}
    + p_4^\alpha p_4^\kappa \Phi_{44}
    + P_t^\alpha P_t^\kappa \Phi_{tt} \notag\\
 &\quad - (p_3^\alpha p_4^\kappa + p_4^\alpha p_3^\kappa)\Phi_{34}
        + (p_3^\alpha P_t^\kappa + P_t^\alpha p_3^\kappa)\Phi_{3t}
        - (p_4^\alpha P_t^\kappa + P_t^\alpha p_4^\kappa)\Phi_{4t} .
 \label{eq:appHess3}
\end{align}

We now substitute Eqs.~\eqref{eq:appFirstDerivs}--\eqref{eq:appHess3} into the special conformal operator~\eqref{eq:Kp}, written as
\begin{equation}
 -\frac{K^\kappa(p_i)\Phi}{4}
 = \sum_{i=1}^{3}\left[
     (d - \Delta_i)\frac{1}{2}\frac{\partial\Phi}{\partial p_{i\kappa}}
     + 2 p_i^\alpha \left(\frac{1}{4}\frac{\partial^2\Phi}{\partial p_i^\alpha \partial p_{i\kappa}}\right)
     - p_i^\kappa \left(\frac{1}{4}\frac{\partial^2\Phi}{\partial p_i^\alpha \partial p_{i\alpha}}\right)
   \right] .
 \label{eq:appKsplit}
\end{equation}
We collect the resulting terms group by group.

\paragraph{Radial terms for legs $1, 2, 3$.}
For each $i \in \{1, 2, 3\}$, the trace and vector contractions of the $\Phi_{ii}$ and $\Phi_i$ terms together with the first derivative combine directly into the radial Bessel operator~\eqref{eq:KradDef}:
\begin{equation}
 \pp_i \left[ p_i^2 \Phi_{ii} + \left(\frac{d}{2} + 1 - \Delta_i\right)\Phi_i \right]
 = \frac{1}{4}\,\pp_i \Krad_i \Phi ,
 \label{eq:appRad123}
\end{equation}
using the standard change of radial variable
\begin{equation}
 4 p_i^2 \frac{\partial^2}{\partial (p_i^2)^2} + 4 \frac{\partial}{\partial p_i^2}
 = \frac{\partial^2}{\partial p_i^2} + \frac{1}{p_i}\frac{\partial}{\partial p_i} .
 \label{eq:appRadVar}
\end{equation}

\paragraph{Fourth radial term for leg $4$.}
Summing all contributions containing at least one derivative with respect to $p_4^2$ across $i = 1, 2, 3$ and applying momentum conservation gives
\begin{align}
 \sum_{i=1}^{3} \bigl[-p_4^2 \pp_i + 2(\pp_i \cdot \pp_4)\pp_4\bigr]\Phi_{44}
 &= -p_4^2 \pp_4 \Phi_{44} , \notag\\
 \sum_{i=1}^{3} \bigl[2(\pp_i \cdot \pp_4)\pp_i - 2(\pp_i \cdot \pp_4)\pp_i - 2 p_i^2 \pp_4\bigr]\Phi_{i4}
 &= -2\pp_4 \sum_{i=1}^{3} p_i^2 \Phi_{i4} , \notag\\
 \sum_{i=1}^{2}\bigl[2(\bm{P}_s \cdot \pp_4)\pp_i - 2(\pp_i \cdot \pp_4)\bm{P}_s - 2(\pp_i \cdot \bm{P}_s)\pp_4\bigr]\Phi_{4s}
 &= -2 s^2 \pp_4 \Phi_{4s} , \notag\\
 \sum_{i=2}^{3}\bigl[2(\bm{P}_t \cdot \pp_4)\pp_i - 2(\pp_i \cdot \pp_4)\bm{P}_t - 2(\pp_i \cdot \bm{P}_t)\pp_4\bigr]\Phi_{4t}
 &= -2 t^2 \pp_4 \Phi_{4t} .
 \label{eq:appPhi4Parts}
\end{align}
Combining Eq.~\eqref{eq:appPhi4Parts} with the first-derivative and trace contributions to $\Phi_4$ yields
\begin{align}
 -\pp_4 \Bigl[
    & p_4^2 \Phi_{44}
      + \left(\frac{5d}{2} + 1 - \Delta_1 - \Delta_2 - \Delta_3\right)\Phi_4 \notag\\
    & + 2\bigl(p_1^2 \Phi_{14} + p_2^2 \Phi_{24} + p_3^2 \Phi_{34}
               + s^2 \Phi_{4s} + t^2 \Phi_{4t}\bigr)
  \Bigr] .
 \label{eq:appFourthBefore}
\end{align}
By the dilatation identity~\eqref{eq:dilatationScalar}, $\Phi$ is homogeneous of degree $(\Delta_t - 3d)/2$ in the six squared invariants. Differentiating that Euler identity with respect to $p_4^2$ gives
\begin{equation}
 p_1^2 \Phi_{14} + p_2^2 \Phi_{24} + p_3^2 \Phi_{34} + s^2 \Phi_{4s} + t^2 \Phi_{4t}
 = \left(\frac{\Delta_t - 3d}{2} - 1\right)\Phi_4 - p_4^2 \Phi_{44} .
 \label{eq:appDilDeriv4}
\end{equation}
Substituting Eq.~\eqref{eq:appDilDeriv4} into Eq.~\eqref{eq:appFourthBefore} simplifies the entire group directly to the fourth radial term,
\begin{equation}
 \pp_4 \left[ p_4^2 \Phi_{44} + \left(\frac{d}{2} + 1 - \Delta_4\right)\Phi_4 \right]
 = \frac{1}{4}\,\pp_4 \Krad_4 \Phi .
 \label{eq:appRad4}
\end{equation}

\paragraph{Channel terms and mixed derivative $\Phi_{st}$.}
Collecting the pure $s$-channel derivatives (from $i = 1, 2$) and the pure $t$-channel derivatives (from $i = 2, 3$) yields the two channel vectors
\begin{align}
 \bm{W}_s &= \bm{P}_s \left[
   s^2 \Phi_{ss} + 2 p_1^2 \Phi_{1s} + 2 p_2^2 \Phi_{2s}
   + \left(\frac{3d}{2} + 1 - \Delta_1 - \Delta_2\right)\Phi_s
 \right] , \notag\\
 \bm{W}_t &= \bm{P}_t \left[
   t^2 \Phi_{tt} + 2 p_2^2 \Phi_{2t} + 2 p_3^2 \Phi_{3t}
   + \left(\frac{3d}{2} + 1 - \Delta_2 - \Delta_3\right)\Phi_t
 \right] .
 \label{eq:appPureChannels}
\end{align}

Only the $i = 2$ Hessian~\eqref{eq:appHess2} contains $\Phi_{st}$. Contracting its last term in Eq.~\eqref{eq:appKsplit} produces the vector coefficient
\begin{equation}
 \bm{V}_{st} = -2(\bm{P}_s \cdot \bm{P}_t)\pp_2
               + 2(\pp_2 \cdot \bm{P}_t)\bm{P}_s
               + 2(\pp_2 \cdot \bm{P}_s)\bm{P}_t .
 \label{eq:appVst}
\end{equation}
Using the three elementary scalar-product identities (obtained by squaring $\bm{P}_s - \pp_2 = \pp_1$, $\bm{P}_t - \pp_2 = \pp_3$, and $\bm{P}_s + \bm{P}_t - \pp_2 = -\pp_4$)
\begin{align}
 2\pp_2 \cdot \bm{P}_s &= s^2 + p_2^2 - p_1^2 , \notag\\
 2\pp_2 \cdot \bm{P}_t &= t^2 + p_2^2 - p_3^2 , \notag\\
 2\bm{P}_s \cdot \bm{P}_t &= p_4^2 + p_2^2 - p_1^2 - p_3^2 ,
 \label{eq:appDots}
\end{align}
the vector~\eqref{eq:appVst} rearranges cleanly into
\begin{equation}
 \bm{V}_{st}
 = t^2 \bm{P}_s + s^2 \bm{P}_t
   + \pp_1(p_2^2 - p_3^2) + \pp_2(p_2^2 - p_4^2) + \pp_3(p_2^2 - p_1^2) .
 \label{eq:appVstSplit}
\end{equation}
Absorbing $t^2 \bm{P}_s \Phi_{st}$ and $s^2 \bm{P}_t \Phi_{st}$ into the $\bm{P}_s$ and $\bm{P}_t$ brackets, we collect every term of Eq.~\eqref{eq:appKsplit}:
\begin{align}
 -\frac{\bm{K}(p_i)\Phi}{4}
 &= \frac{1}{4}\sum_{i=1}^{4} \pp_i \Krad_i \Phi \notag\\
 &\quad + \bm{P}_s \left[
      s^2 \Phi_{ss} + 2 p_1^2 \Phi_{1s} + 2 p_2^2 \Phi_{2s} + t^2 \Phi_{st}
      + \left(\frac{3d}{2} + 1 - \Delta_1 - \Delta_2\right)\Phi_s
    \right] \notag\\
 &\quad + \bm{P}_t \left[
      t^2 \Phi_{tt} + 2 p_2^2 \Phi_{2t} + 2 p_3^2 \Phi_{3t} + s^2 \Phi_{st}
      + \left(\frac{3d}{2} + 1 - \Delta_2 - \Delta_3\right)\Phi_t
    \right] \notag\\
 &\quad + \bigl[\pp_1(p_2^2 - p_3^2) + \pp_2(p_2^2 - p_4^2) + \pp_3(p_2^2 - p_1^2)\bigr]\Phi_{st} .
 \label{eq:appCollected}
\end{align}

Finally, the bracket multiplying $\bm{P}_s$ in Eq.~\eqref{eq:appCollected} is a total $\partial_{s^2}$ derivative:
\begin{equation}
 \partial_{s^2}\left[
   s^2 \Phi_s + t^2 \Phi_t + 2 p_1^2 \Phi_1 + 2 p_2^2 \Phi_2
   + \left(\frac{3d}{2} - \Delta_1 - \Delta_2\right)\Phi
 \right] .
 \label{eq:appPsTotalDeriv}
\end{equation}
Eliminating $s^2 \Phi_s + t^2 \Phi_t$ via the dilatation identity,
\begin{equation}
 s^2 \Phi_s + t^2 \Phi_t
 = \frac{\Delta_t - 3d}{2}\,\Phi - \sum_{i=1}^{4} p_i^2 \Phi_i ,
 \label{eq:appDilSub}
\end{equation}
and substituting Eq.~\eqref{eq:appDilSub} into Eq.~\eqref{eq:appPsTotalDeriv} before converting to magnitude derivatives via
\begin{equation}
 2 p_i^2 \frac{\partial}{\partial p_i^2} = p_i \frac{\partial}{\partial p_i} , \qquad
 2 \frac{\partial}{\partial s^2} = \frac{1}{s}\frac{\partial}{\partial s} , \qquad
 4 \Phi_{st} = \frac{1}{st}\frac{\partial^2 \Phi}{\partial s\,\partial t} ,
 \label{eq:appMagConvert}
\end{equation}
identifies the $\bm{P}_s$ coefficient as $\mathcal{J}_s / 4$ of Eq.~\eqref{eq:JsDef}, and identically the $\bm{P}_t$ coefficient as $\mathcal{J}_t / 4$ of Eq.~\eqref{eq:JtDef}. Eliminating $\pp_4 = -\pp_1 - \pp_2 - \pp_3$ in Eq.~\eqref{eq:appCollected} then reproduces Eqs.~\eqref{eq:vectorDecomp} and~\eqref{eq:C1explicit}--\eqref{eq:C3explicit} directly.

\section{Appell Resonances at Generic Momenta}
\label{app:resonance}

When one or more of the indicial differences in Eq.~\eqref{eq:abRoots} is an integer, including the repeated-root case $\Delta_i = d/2$, individual Frobenius series in Eq.~\eqref{eq:generalAppellSol} either coincide or develop poles in their coefficients. The Appell system~\eqref{eq:appellSystem} nonetheless possesses a four-dimensional space of analytic local solutions around any nonsingular base point $(x_0, y_0)$ obeying
\begin{equation}
 x_0 y_0 \neq 0 , \qquad
 L_0 \equiv 1 - x_0 - y_0 \neq 0 , \qquad
 L_0^2 - 4 x_0 y_0 \neq 0 .
 \label{eq:appBasePoint}
\end{equation}

To make this explicit, write $L = 1 - x - y$ and introduce the four-component state vector
\begin{equation}
 \bm{f} = \bigl(F,\ \theta_x F,\ \theta_y F,\ f_{xy}\bigr)^{\mathsf{T}} ,
 \qquad f_{xy} \equiv \theta_x \theta_y F .
 \label{eq:appPfaffVec}
\end{equation}
Expanding the two second-order Appell equations~\eqref{eq:appellSystem} separates the pure second derivatives $\theta_x^2 F$ and $\theta_y^2 F$ into a $2\times 2$ linear system with coefficient matrix
\begin{equation}
 \begin{pmatrix} 1 - x & -x \\ -y & 1 - y \end{pmatrix} ,
 \qquad \det = 1 - x - y = L .
 \label{eq:appFirstDet}
\end{equation}
Inverting this matrix expresses $\theta_x^2 F$ and $\theta_y^2 F$ linearly in terms of $\bm{f}$, with $f_{xy}$ entering with coefficients $2x/L$ and $2y/L$, respectively. Differentiating the first solved relation by $\theta_y$ and the second by $\theta_x$ then produces a $2\times 2$ linear system for $(\theta_x f_{xy}, \theta_y f_{xy})$ whose determinant is
\begin{equation}
 1 - \frac{4 x y}{L^2} = \frac{L^2 - 4 x y}{L^2} \neq 0 .
 \label{eq:appSecondDet}
\end{equation}
Inverting this second matrix turns Eq.~\eqref{eq:appellSystem} into an equivalent first-order Pfaffian system for $\bm{f}$ whose coefficient matrices are rational in $(x,y)$ and entire (analytic) in all Appell parameters $(\alpha_0, \beta_0, \Delta_3, \Delta_4, d)$ (with $L = 0$ acting only as an apparent singularity of the chosen basis $\bm{f}$, whereas $L^2 - 4xy = 0$ is the true singular locus outside $xy = 0$).

At nonresonant parameters, the four independent Frobenius branches~\eqref{eq:generalAppellSol} (evaluated directly inside their convergence diamond, or analytically continued across the Euclidean domain via the alternative pivots of Sec.~\ref{sec:appellSeries} or the four-integral Bessel/Mellin--Barnes basis of Sec.~\ref{sec:foldedFaces}) form a nonsingular fundamental matrix $M(x,y)$ for this Pfaffian system, verifying its integrability (Frobenius compatibility) conditions identically. Because those compatibility conditions depend analytically on the parameters, they hold automatically at all resonant values as well. To compute the unique local solution matching any prescribed initial vector $\bm{f}_0$ at $(x_0, y_0)$ even at simultaneous resonances, form the nonresonant fundamental matrix $M(x,y)$, normalize it by its inverse at the base point, and take the resonant limit at fixed $\bm{f}_0$:
\begin{equation}
 \bm{f}(x, y) = \lim_{\text{res}} \Bigl[ M(x, y)\, M(x_0, y_0)^{-1}\, \bm{f}_0 \Bigr] .
 \label{eq:appNormalizedLimit}
\end{equation}
For example, as $\beta_1 = \epsilon \to 0$ ($\Delta_3 \to d/2$) at generic remaining parameters, the two branches with the same $b$ and exponents $a = \epsilon$ and $a = 0$ coalesce, and their normalized difference
\begin{equation}
 \lim_{\epsilon \to 0}
 \frac{y^b\bigl[x^\epsilon F_4^{(\epsilon)}(x, y) - F_4^{(0)}(x, y)\bigr]}{\epsilon}
 \label{eq:appResonantDiff}
\end{equation}
yields a finite logarithmic branch beginning with $y^b \log x$. Singular or coincident momenta and distributional contact terms require separate boundary prescriptions.

\section{AdS Contact Integrals and Extremal Residues}
\label{app:ads}

The auxiliary triple-$K$ integral~\eqref{eq:tripleKDef} admits a direct holographic interpretation as the radial bulk integral of an AdS cubic contact diagram with boundary edge lengths $q_i$ and bulk-to-boundary scaling dimensions $d/2 + \beta_i$~\cite{BMSthree,BMSholographic}. From this perspective, the scalar shadow reflection $d/2 + \beta_i \mapsto d/2 - \beta_i$ leaves the AdS mass-squared relation invariant~\cite{KlebanovWitten}:
\begin{equation}
 m_i^2 L_{\mathrm{AdS}}^2 = \beta_i^2 - \frac{d^2}{4} .
 \label{eq:adsMassSquared}
\end{equation}

For a quartic $\mathrm{AdS}_{d+1}$ contact integral ($L_{\mathrm{AdS}} = 1$) built from four unnormalized bulk-to-boundary propagators in Poincar\'e coordinates $(Z, \xx_0)$,
\begin{align}
 \mathcal{K}_a(Z, \xx_0; \xx_i)
 &= \left(\frac{Z}{Z^2 + (\xx_0 - \xx_i)^2}\right)^a ,
 \label{eq:appAdSKernel} \\
 D_a^{\mathrm{AdS}}(\xx_i)
 &= \int_0^\infty \frac{\dd Z}{Z^{d + 1}}
    \int_{\mathbb{R}^d} \dd^d\xx_0
    \prod_{i=1}^{4} \mathcal{K}_{a_i}(Z, \xx_0; \xx_i) ,
 \label{eq:appAdSBulkDef}
\end{align}
the Schwinger representation yields the exact relation~\cite{BMS}
\begin{equation}
 D_a^{\mathrm{AdS}}(\xx_i)
 = \frac{\pi^{(d - A)/2}}{2}\,\Gamma\!\left(\frac{A - d}{2}\right)\mathcal{J}_a^{(A)}(\xx_i) ,
 \qquad A = \sum_{i=1}^{4} a_i > d ,
 \qquad 0 < a_i < \frac{A}{2} ,
 \label{eq:appAdSStar}
\end{equation}
where $\mathcal{J}_a^{(A)}$ denotes the four-point conformal star integrated in dimension $A$ (defined via Schwinger parameters when $A$ is noninteger). As $A \to d^+$, the Gamma pole in Eq.~\eqref{eq:appAdSStar} has exact extremal residue equal to the $d$-dimensional conformal star for distinct points and limiting powers $0 < a_i < d/2$:
\begin{equation}
 \lim_{A \to d^+} (A - d)\, D_a^{\mathrm{AdS}}(\xx_i) = \mathcal{J}_a^{(d)}(\xx_i) .
 \label{eq:appAdSResidue}
\end{equation}

Evaluated on the dual vertices $\yy_i$, this residue is precisely the parametric one-loop conformal box $B_h(\yy_i)$ of Eq.~\eqref{eq:boxIntegral}. Evaluated instead on ordinary position-space insertions $\xx_i$, its Fourier transform is proportional to the asymmetric four-point star~\eqref{eq:asymmetricStar} with $\Delta_i = a_i$. Applying a momentum-space scalar shadow transform to the fourth leg cancels $(p_4^2)^{a_4 - d/2}$ and sends the fourth external dimension to the extremal sum $d - a_4 = a_1 + a_2 + a_3$~\cite{BMSholographic,ExtremalAdS}, recovering directly the extremal power solution~\eqref{eq:extremalFamily} of Sec.~\ref{sec:powerFamilies}.

\section{Summary of Momentum-Space DCC Solutions}
\label{app:summary}

We summarize in compact closed form all local parity-even DCC four-point solutions carrying definite dual scaling weights $w = (w_1, w_2, w_3, w_4)$ at fixed cyclic ordering $(1,2,3,4)$ in $d > 2$ Euclidean dimensions, written in terms of $p_i = |\pp_i|$, $s = |\pp_1 + \pp_2|$, and $t = |\pp_2 + \pp_3|$.

\subsection{Coupled hypergeometric sector (\texorpdfstring{$HF \not\equiv 0$}{HF != 0})}
\label{app:sumHyper}

Set $\Delta_3 = \Delta_x$, $\Delta_4 = \Delta_y$, $\beta_x = \Delta_x - d/2$, $\beta_y = \Delta_y - d/2$, and diagonal asymmetry $\nu = n_s - n_t \in \mathbb{C}$. Opposite-leg Casimir equality requires $\Delta_1 \in \{\Delta_x, d - \Delta_x\}$ and $\Delta_2 \in \{\Delta_y, d - \Delta_y\}$, with universal staggered dual weights given by Eq.~\eqref{eq:universalDualWeights}. Inside the convergence polytope~\eqref{eq:tripleKConv} (and by meromorphic continuation outside it away from UV pole-pinching loci), all four opposite-Casimir families take the unified triple-$K$ form
\begin{align}
 \Phi_{3K}
 &= \mathcal{C} \left(\frac{s}{t}\right)^\nu
    (p_1^2)^{\lambda_1} (p_2^2)^{\lambda_2}
    (p_1 p_3)^{\beta_x} (p_2 p_4)^{\beta_y} \notag\\
 &\quad \times \int_0^\infty \dd z\, z^{d/2 - 1}\,
    K_{\beta_x}(p_1 p_3 z)\, K_{\beta_y}(p_2 p_4 z)\, K_\nu(st\, z) ,
 \label{eq:sumMaster3K}
\end{align}
with the four shadow-related families selected by $(\lambda_1, \lambda_2)$ as follows:
\begin{center}
\small
\begin{tabular}{@{}>{\raggedright\arraybackslash}p{4.35cm}>{\raggedright\arraybackslash}p{3.95cm}>{\raggedright\arraybackslash}p{1.85cm}>{\raggedright\arraybackslash}p{3.35cm}@{}}
\toprule
\textbf{Family} & \textbf{Dimensions} $(\Delta_1,\dots,\Delta_4)$ & $(\lambda_1, \lambda_2)$ & \textbf{Leg Prefactor} \\
\midrule
I ($2$ shadows; Ref.~\cite{CM}, $\nu = 0$) & $(\Delta_x, \Delta_y, \Delta_x, \Delta_y)$ & $(0, 0)$ & $(p_1 p_3)^{\beta_x}(p_2 p_4)^{\beta_y}$ \\
II ($1$ shadow on leg $2$ of box) & $(d - \Delta_x, \Delta_y, \Delta_x, \Delta_y)$ & $(-\beta_x, 0)$ & $(p_3 / p_1)^{\beta_x}(p_2 p_4)^{\beta_y}$ \\
III ($1$ shadow on leg $1$ of box) & $(\Delta_x, d - \Delta_y, \Delta_x, \Delta_y)$ & $(0, -\beta_y)$ & $(p_1 p_3)^{\beta_x}(p_4 / p_2)^{\beta_y}$ \\
IV ($0$ shadows; box $B_h$) & $(d - \Delta_x, d - \Delta_y, \Delta_x, \Delta_y)$ & $(-\beta_x, -\beta_y)$ & $(p_3 / p_1)^{\beta_x}(p_4 / p_2)^{\beta_y}$ \\
\bottomrule
\end{tabular}
\end{center}
(Exchanging $p_1 \leftrightarrow p_3$ in Family~II or $p_2 \leftrightarrow p_4$ in Family~III moves the shadow to leg~$3$ or leg~$4$; on Family~IV, setting $\mathcal{C} = \mathcal{C}_{\mathrm{box}}$ of Eq.~\eqref{eq:box3KNormalization} yields $B_h(\yy_i)$.) At half-integer Bessel orders $(\beta_x, \beta_y, \nu)$, Eq.~\eqref{eq:sumMaster3K} reduces to elementary functions (e.g.\ in $d = 5$ at $\Delta_i = 3$, $\nu = 1/2$), while in $d = 3$ every conformally coupled assignment $(\Delta_1,\Delta_2,\Delta_3,\Delta_4) \in \{1, 2\}^4$ reduces for $\nu \notin \mathbb{Z} + 1/2$ to a conical Legendre function, and at $\nu = 0$ to the complete elliptic integral $\mathbf{K}(k)$ (Sec.~\ref{sec:d3Hyper}):
\begin{align}
 \Phi_{\mathrm{I}}^{(\Delta=3)}\big|_{d=5,\,\nu=1/2}
 &= \mathcal{C}\,\left(\frac{\pi}{2}\right)^{3/2}
    \frac{1}{t\,(p_1 p_3 + p_2 p_4 + st)} ,
 \label{eq:halfIntRational} \\[0.3em]
 \Phi_{3K}^{(d=3)}\big|_{\Delta_i \in \{1,2\}}
 &= \mathcal{C}\,\frac{\pi^{5/2}}{2\sqrt{2}\,\cos(\pi\nu)}
    \left(\prod_{i=1}^{4} p_i^{\Delta_i - 2}\right)
    \frac{1}{\sqrt{s t}}\left(\frac{s}{t}\right)^\nu
    P_{\nu - 1/2}\!\left(\frac{p_1 p_3 + p_2 p_4}{s t}\right) ,
 \label{eq:sumD3Legendre} \\[0.3em]
 \Phi_{\mathrm{eq}}^{(d=3)}\big|_{\Delta_i \in \{1,2\}}
 &= \mathcal{C}_{\mathrm{eq}}\,\pi^{3/2}
    \left(\prod_{i=1}^{4} p_i^{\Delta_i - 2}\right)
    \frac{\mathbf{K}(k)}{\sqrt{p_1 p_3 + p_2 p_4 + s t}} ,
 \qquad
 k^2 = \frac{p_1 p_3 + p_2 p_4 - s t}{p_1 p_3 + p_2 p_4 + s t} .
 \label{eq:sumD3Elliptic}
\end{align}

With the parameters $(\alpha_0, \beta_0)$ of Eq.~\eqref{eq:alpha0beta0},
\begin{equation}
 \alpha_0 = \frac{3d}{4} - \frac{\Delta_x + \Delta_y}{2} - \frac{\nu}{2} , \qquad
 \beta_0 = \alpha_0 + \nu ,
 \label{eq:explicitF4Params}
\end{equation}
the four-branch Appell $F_4$ expansion in the $(s^2, t^2)$-pivoted convergence diamond of $(x, y)$ in Eq.~\eqref{eq:dualCrossRatios} (for $\beta_x, \beta_y \notin \mathbb{Z}$) reads compactly
\begin{align}
 \Phi_{3K}
 &= \mathcal{C}\, 2^{d/2 - 4}\, (p_1^2)^{\lambda_1} (p_2^2)^{\lambda_2}
    (s^2)^{-\alpha_0} (t^2)^{-\beta_0}
    \sum_{\substack{r_x \in \{0,\,\beta_x\} \\ r_y \in \{0,\,\beta_y\}}}
    \Gamma(\beta_x - 2 r_x)\,\Gamma(\beta_y - 2 r_y) \notag\\
 &\quad \times
    \Gamma(\alpha_0 + r_x + r_y)\,\Gamma(\beta_0 + r_x + r_y)\,
    x^{r_x} y^{r_y} \notag\\
 &\quad \times
    F_4\!\bigl(\alpha_0 + r_x + r_y,\, \beta_0 + r_x + r_y;\,
               1 - \beta_x + 2 r_x,\, 1 - \beta_y + 2 r_y;\, x, y\bigr) ,
 \label{eq:explicitFourBranchF4}
\end{align}
while in the $(p_1^2 p_3^2)$-pivoted diamond of $(\tilde{x}, \tilde{y})$ in Eq.~\eqref{eq:altPivotVars}, setting $\tilde{\alpha} = \alpha_0$ and $\tilde{\beta} = \alpha_0 + \beta_x$ gives (for $\nu, \beta_y \notin \mathbb{Z}$)
\begin{align}
 \Phi_{3K}
 &= \mathcal{C}\, 2^{d/2 - 4}\, (p_1^2)^{\lambda_1} (p_2^2)^{\lambda_2}
    (t^2)^{-\nu} (p_1^2 p_3^2)^{-\alpha_0}
    \sum_{\substack{\tilde{r}_1 \in \{0,\,\nu\} \\ \tilde{r}_2 \in \{0,\,\beta_y\}}}
    \Gamma(\nu - 2\tilde{r}_1)\,\Gamma(\beta_y - 2\tilde{r}_2) \notag\\
 &\quad \times
    \Gamma(\tilde{\alpha} + \tilde{r}_1 + \tilde{r}_2)\,
    \Gamma(\tilde{\beta} + \tilde{r}_1 + \tilde{r}_2)\,
    \tilde{x}^{\tilde{r}_1} \tilde{y}^{\tilde{r}_2} \notag\\
 &\quad \times
    F_4\!\bigl(\tilde{\alpha} + \tilde{r}_1 + \tilde{r}_2,\,
               \tilde{\beta} + \tilde{r}_1 + \tilde{r}_2;\,
               1 - \nu + 2\tilde{r}_1,\, 1 - \beta_y + 2\tilde{r}_2;\,
               \tilde{x}, \tilde{y}\bigr) ,
 \label{eq:explicitAltPivotF4}
\end{align}
and holding both $(p_1^2)^{\lambda_1}(p_2^2)^{\lambda_2}$ and $(s, t, \nu)$ fixed while swapping $(p_1, p_3, \beta_x) \leftrightarrow (p_2, p_4, \beta_y)$ in the remaining factors ($\tilde{\beta} \mapsto \alpha_0 + \beta_y$) produces the $(p_2^2 p_4^2)$-pivoted expansion.

\subsection{Decoupled power and logarithmic sector (\texorpdfstring{$HF = 0$}{HF = 0})}
\label{app:sumDecoupled}

With independent binary exponents $\eta_i \in \{0, \Delta_i - d/2\}$ and effective dimensions $\widehat{\Delta}_i = \Delta_i - 2\eta_i$ via Eqs.~\eqref{eq:etaChoices}--\eqref{eq:hatDelta}, the decoupled solutions organize into four closed classes:
\begin{enumerate}
 \item \emph{Single-channel powers} (writing $\widehat{D}_s = \widehat{\Delta}_1 + \widehat{\Delta}_2$ on the locus $\widehat{\Delta}_1 + \widehat{\Delta}_2 = \widehat{\Delta}_3 + \widehat{\Delta}_4$; cyclic shift $s^2 \mapsto t^2$ gives the $t$-channel family):
 \begin{align}
  \Phi_s^{(\eta)}
  &= \mathcal{C}_s \left[\prod_{i=1}^{4} (p_i^2)^{\eta_i}\right]
     (s^2)^{\widehat{D}_s - 3d/2} , \notag\\
  w &= \Bigl(-\eta_1 - \eta_4 - \widehat{D}_s + \frac{3d}{2},\
             -\eta_1 - \eta_2,\
             -\eta_2 - \eta_3 - \widehat{D}_s + \frac{3d}{2},\
             -\eta_3 - \eta_4\Bigr) .
  \label{eq:sumSingleChannel}
 \end{align}

 \item \emph{Channel-free powers} ($m_s = m_t = 0$, effective dimensions summing to $3d$; representative extremal branch $\Delta_4 = \Delta_1 + \Delta_2 + \Delta_3$ and conformal-star branch $\Delta_t = d$, plus remaining $\eta_i$ shadow choices):
 \begin{align}
  \Phi_{\mathrm{ext}}
  &= \mathcal{C}_{\mathrm{ext}} \prod_{i=1}^{3} (p_i^2)^{\Delta_i - d/2} , \notag\\
  w_{\mathrm{ext}}
  &= \left(\frac{d}{2} - \Delta_1,\ d - \Delta_1 - \Delta_2,\ d - \Delta_2 - \Delta_3,\ \frac{d}{2} - \Delta_3\right) ,
  \label{eq:sumExtremal} \\[0.25em]
  \Phi_{\mathrm{star}}
  &= \mathcal{C}_{\mathrm{star}} \prod_{i=1}^{4} (p_i^2)^{\Delta_i - d/2} , \notag\\
  w_{\mathrm{star}}
  &= \bigl(d - \Delta_4 - \Delta_1,\ d - \Delta_1 - \Delta_2,\ d - \Delta_2 - \Delta_3,\ d - \Delta_3 - \Delta_4\bigr) .
  \label{eq:sumStar}
 \end{align}

 \item \emph{Multi-term fixed-weight powers} (same-channel at $|\nu| = d/2$, shown at $\Delta_i = \Delta, \nu = +d/2$ with $t^2 \to s^2$ for $\nu = -d/2$; and cross-channel at $\nu = \Delta_x - d/2$ for $\Delta_{1,3} = \Delta_x \neq d/2$, $\Delta_{2,4} \in \{0, d\}$ with $\eta_j = 0$ for $\Delta_j = d$ and $\eta_j = -d/2$ for $\Delta_j = 0$, plus shadow and $13\leftrightarrow 24$ partners):
 \begin{align}
  \Phi_{\mathrm{same}}
  &= (t^2)^{-d/2}\left[c_1 (p_1^2 p_3^2)^{\Delta - d/2} + c_2 (p_2^2 p_4^2)^{\Delta - d/2}\right] , \notag\\
  w_{\mathrm{same}} &= \left(\frac{d}{2} - \Delta,\ d - \Delta,\ \frac{d}{2} - \Delta,\ d - \Delta\right) ,
  \label{eq:sumTwoTerm} \\[0.25em]
  \Phi_{\mathrm{cross}}
  &= (p_2^2)^{\eta_2} (p_4^2)^{\eta_4}
     \left[c_1 (s^2)^{\Delta_x - d/2} + c_2 (p_1^2 p_3^2)^{\Delta_x - d/2} (t^2)^{d/2 - \Delta_x}\right] , \notag\\
  w_{\mathrm{cross}} &= \left(\frac{d}{2} - \Delta_x - \eta_4,\ -\eta_2,\ \frac{d}{2} - \Delta_x - \eta_2,\ -\eta_4\right) .
  \label{eq:sumCrossTerm}
 \end{align}

 \item \emph{Radial logarithms} (single-variable at $\Delta_{1,3} = d/2, \Delta_{2,4} \in \{0, d\}$ with $\eta_{2,4}$ as above and $13 \leftrightarrow 24$ partner $\Phi_{\log y}$; ratio logarithm when all $\Delta_i = d/2$, plus $s$-channel $t^2 \to s^2$ partner):
 \begin{align}
  \Phi_{\log x}
  &= (p_2^2)^{\eta_2} (p_4^2)^{\eta_4}
     \left[c_1 + c_2 \log\!\left(\frac{p_1^2 p_3^2}{s^2 t^2}\right)\right] , &
  w &= \bigl(-\eta_4,\ -\eta_2,\ -\eta_2,\ -\eta_4\bigr) ,
  \label{eq:sumLogX} \\
  \Phi_{\log(x/y)}^{(t)}
  &= (t^2)^{-d/2}\left[c_1 + c_2 \log\!\left(\frac{p_1^2 p_3^2}{p_2^2 p_4^2}\right)\right] , &
  w &= \left(0,\ \frac{d}{2},\ 0,\ \frac{d}{2}\right) .
  \label{eq:sumLogRatio}
 \end{align}
\end{enumerate}

\end{document}